\documentclass[11pt,a4paper]{article}
\usepackage[T1]{fontenc}
\usepackage[utf8]{inputenc}
\usepackage{lmodern}
\usepackage[protrusion=true,expansion=true,stretch=15,shrink=15,step=1]{microtype}
\usepackage[a4paper,textwidth=174mm,top=22mm,bottom=21mm,headheight=14pt,headsep=7mm]{geometry}
\usepackage{amsmath,amssymb,amsthm,bm,mathtools}
\usepackage{graphicx,booktabs,longtable,array,tabularx}
\usepackage{tikz,pgfplots}
\pgfplotsset{compat=1.18}
\usepgfplotslibrary{groupplots}
\usetikzlibrary{arrows.meta,calc,shapes.geometric,plotmarks,patterns,patterns.meta}
\usepackage{xcolor,enumitem,caption,placeins,float,fancyhdr,needspace}
\usepackage[numbers,square,sort&compress]{natbib}
\usepackage{titlesec}
\definecolor{jspink}{RGB}{26,56,79}
\usepackage[unicode,colorlinks=true,linkcolor=jspink,citecolor=jspink,urlcolor=jspink,breaklinks=true]{hyperref}
\usepackage{bookmark}
\makeatletter
\g@addto@macro{\UrlBreaks}{\do\/\do\-\do\.\do\(\do\)}
\makeatother
\newcommand{\PaperTitle}{Intermediate chemical order and defect energies in an anisotropic elastic lattice}
\newcommand{\FirstAuthor}{Aleksey N. Prots}
\newcommand{\SecondAuthor}{Nikolay M. Bogatov}
\newcommand{\AuthorEmail}{BWPSM.lab@gmail.com}
\newcommand{\BogatovEmail}{bogatov@phys.kubsu.ru}
\newcommand{\ProtsORCID}{0009-0001-1629-132X}
\newcommand{\BogatovORCID}{0000-0002-9301-4545}
\newcommand{\FirstDepartment}{Department of Theoretical Physics and Computer Technology}
\newcommand{\SecondDepartment}{Department of Physics and Information Systems}
\newcommand{\Institute}{Kuban State University, Krasnodar, Russian Federation}
\hypersetup{pdftitle={\PaperTitle},pdfauthor={\FirstAuthor\space and \SecondAuthor},pdfsubject={Journal of Statistical Physics, research article},pdfkeywords={Chemical ordering, eigenstrain, elastic anisotropy, electron-strain coupling, antiphase boundaries}}
\renewcommand{\headrulewidth}{.3pt}
\fancypagestyle{plain}{\fancyhf{}\fancyfoot[C]{\small\thepage}\renewcommand{\headrulewidth}{0pt}}
\titleformat{\section}{\normalfont\large\bfseries}{\thesection}{.8em}{}
\titleformat{\subsection}{\normalfont\normalsize\bfseries}{\thesubsection}{.7em}{}
\titlespacing*{\section}{0pt}{15pt plus 3pt minus 1pt}{7pt}
\titlespacing*{\subsection}{0pt}{12pt plus 3pt minus 1pt}{5pt}
\newtheorem{theorem}{Theorem}
\newtheorem{proposition}{Proposition}[section]
\newtheorem{lemma}{Lemma}[section]
\newtheorem{corollary}{Corollary}[section]
\theoremstyle{remark}
\setlist{itemsep=2pt,topsep=4pt,leftmargin=1.6em}
\allowdisplaybreaks[2]
\renewcommand{\floatpagefraction}{.72}
\renewcommand{\topfraction}{.92}
\renewcommand{\bottomfraction}{.88}
\renewcommand{\textfraction}{.07}
\numberwithin{equation}{section}
\newcommand{\R}{\mathbb R}
\newcommand{\C}{\mathbb C}
\newcommand{\Z}{\mathbb Z}
\newcommand{\Ezero}{\mathcal E_0}
\newcommand{\Uzero}{\mathcal U_0}
\newcommand{\Sigmazero}{\Sigma_{L,0}}
\newcommand{\BL}{\mathcal B_L}
\newcommand{\Pperp}{P_\perp}
\newcommand{\Ddef}{\mathcal D}
\newcommand{\Bbad}{B_{\mathrm{bad}}}
\newcommand{\Emin}{E_{\min}}
\newcommand{\Smax}{S_{\max}}
\newcommand{\Smin}{S_{\min}}
\newcommand{\tE}{\tau_E}
\newcommand{\own}{\mathrm{own}}
\newcommand{\mec}{\mathrm{mec}}
\newcommand{\tr}{\operatorname{tr}}
\newcommand{\diag}{\operatorname{diag}}
\newcommand{\rank}{\operatorname{rank}}
\newcommand{\norm}[1]{\left\lVert#1\right\rVert}
\newcommand{\ip}[2]{\left\langle#1,#2\right\rangle}
\newcommand{\ee}{\mathbf e}
\newcommand{\one}{\mathbf 1}
\newcommand{\ArticleSchematicStyles}{%
\tikzset{
 atomA/.style={circle,draw=black,fill=black,inner sep=0pt,minimum size=3.4pt,line width=.4pt},
 atomB/.style={circle,draw=black,fill=white,inner sep=0pt,minimum size=3.4pt,line width=.4pt},
 centerpoint/.style={circle,draw=black,fill=black,inner sep=0pt,minimum size=3.5pt},
 facepoint/.style={rectangle,draw=black,fill=white,inner sep=0pt,minimum size=4pt,line width=.55pt},
 edgepoint/.style={diamond,draw=black,fill=white,inner sep=0pt,minimum size=5.1pt,line width=.55pt},
 orbital/.style={circle,draw=black,fill=white,inner sep=0pt,minimum size=8pt,line width=.6pt},
 direction/.style={-{Latex[length=3pt,width=2.5pt]},line width=.45pt},
 bond/.style={black!48,line width=.4pt},
 badbond/.style={black,line width=1.25pt},
 boundary/.style={black,line width=.55pt,dash pattern=on 2.5pt off 2pt},
 every node/.style={font=\small}}
}
\newcommand{\mean}{\mathop{\rm av}}
\newcommand{\E}{\mathbb E}
\newcommand{\bads}{B_{\mathrm{bad}}}
\newcommand{\ceff}{C_{\mathrm{eff}}}
\newcommand{\ff}{\mathcal F}
\newcommand{\lam}{\Lambda_L}
\newcommand{\hc}{\mathcal H}
\newcommand{\cA}{\mathcal A}
\newcommand{\cM}{\mathcal M}
\newcommand{\cC}{\mathcal C}
\begin{document}
\setlength{\abovedisplayskip}{6pt plus 2pt minus 1pt}
\setlength{\belowdisplayskip}{6pt plus 2pt minus 1pt}
\setlength{\abovedisplayshortskip}{3pt plus 2pt}
\setlength{\belowdisplayshortskip}{4pt plus 2pt}

\thispagestyle{plain}
\begingroup
\setlength{\parindent}{0pt}
{\footnotesize\sffamily\bfseries ORIGINAL RESEARCH ARTICLE\hfill\mdseries Manuscript for the Journal of Statistical Physics\par}
\vspace{2pt}\hrule height .35pt\vspace{14pt}
{\raggedright\fontsize{18.5}{22.5}\selectfont\bfseries\PaperTitle\par}
\vspace{9pt}
{\large\bfseries \FirstAuthor\textsuperscript{1} \textnormal{and} \SecondAuthor\textsuperscript{2}\par}
\vspace{4pt}
{\small
\textsuperscript{1}\,Doctoral student, \FirstDepartment%
\hfill{\footnotesize\href{https://orcid.org/\ProtsORCID}{ORCID \ProtsORCID}}\par
\textsuperscript{2}\,Professor, \SecondDepartment%
\hfill{\footnotesize\href{https://orcid.org/\BogatovORCID}{ORCID \BogatovORCID}}\par
\Institute\par}
\vspace{3pt}
{\footnotesize Correspondence to \FirstAuthor\enspace\href{mailto:\AuthorEmail}{\AuthorEmail}%
\hfill N.~M.~Bogatov\enspace\href{mailto:\BogatovEmail}{\BogatovEmail}\par}
\vspace{8pt}
{\bfseries Abstract\par}
\vspace{4pt}
We study chemical order at zero temperature in an equiatomic binary crystal with anisotropic elasticity. Elastic anisotropy favors layers, whereas electronic dimers on nearest-neighbor bonds favor alternating volumetric strains. A lower bound on overlapping cubes retains the electronic energy exactly and is sharp for compatible fields of period two. For an explicit parameter range it classifies all chemical ground states on every even cubic torus. Increasing the coupling selects alternating layers, an intermediate structure with eight translates, and finally checkerboard order. The intermediate structure shares all spatial pair correlations with a mixture of the pure structures. Independent relaxation of two strain amplitudes lowers its energy below that of the mixture near the crossing. At fixed hopping amplitude the width of its stability interval scales as the sixth power of the eigenstrain and the energy gain as the eighth. For analytic bond energies subject to a growth bound, the first nonlinear term determines local selection at small eigenstrain. In a three-level model, competition between quartic and sextic terms produces two zeros of the signed energy gain. The intermediate interval closes and reopens at one zero and disappears beyond the other. We also derive a stability criterion for finite-range chemical interactions and an exact threshold for suppression by a four-site interaction. Finally, we distinguish the optimal energy bound per defective bond from the cost of a prescribed planar antiphase boundary.

\par\vspace{9pt}
{\small\textbf{Keywords}\quad
\begin{tabular}[t]{@{}l@{}}
Chemical ordering \enspace$\cdot$\enspace Eigenstrain \enspace$\cdot$\enspace Elastic anisotropy\\
Electron--strain coupling \enspace$\cdot$\enspace Antiphase boundaries
\end{tabular}\par}
\endgroup

\section*{Introduction}
Two atomic species with different stress-free volumes share a displacement field in a coherent crystal. Elastic relaxation couples their occupations across the lattice. If the electrons also respond to local strain differences, the two mechanisms can favor different chemical structures. Does the system switch directly between those structures, or can a third pattern minimize the energy on an interval of coupling strengths? We find an intermediate structure that shares every spatially averaged pair correlation with a mixture of the competing structures. Which features of the electronic energy select this order, and which chemical interactions can suppress it?

Cluster expansions describe alloy energies in terms of occupation variables~\citep{Sanchez1984,ConnollyWilliams1983}. Recent work addresses their construction, sampling and nonlinear extensions~\citep{EkborgTanner2024,Stroth2025}. We start from a specified microscopic energy and retain the common displacement field until elastic compatibility has been imposed. This choice draws on the theory of point defects and inclusions~\citep{Kanzaki1957,Eshelby1957} and on the role of anisotropic elasticity in selecting composition modulations~\citep{KhachaturyanShatalov1969,Cahn1962}. In concentrated alloys, the forces and elastic coefficients can themselves depend on the configuration~\citep{Zhuravlev2014}. Mechanical constraints affect phase stability~\citep{Behara2024,LarcheCahn1973}. Here the moduli are uniform and the macroscopic strain is fixed.

Deformation potentials and microscopic theories of electron--phonon coupling motivate the strain dependence of the electronic energy~\citep{BardeenShockley1950,Giustino2017,Holstein1959}. Rigorous results include crystalline order in the Falicov--Kimball model~\citep{FalicovKimball1969,KennedyLieb1986} and period-two ground states under symmetry conditions in the static Holstein model~\citep{LebowitzMacris1994}. Exact local diagonalization is also used in decorated spin--electron systems~\citep{Strecka2009,Strecka2010}. In our model each bond carries an independent electronic dimer. Its occupied level favors alternating expanded and contracted cells. Elastic anisotropy favors layers normal to a coordinate axis. We also ask how much energy an antiphase domain costs once the strain relaxes throughout the crystal~\citep{Khachaturyan1973,VanDeWalleAsta2002}.

Our analysis combines a spectral comparison, related to the variational principle of Luttinger and Tisza~\citep{LuttingerTisza1946,LyonsKaplan1960,Litvin1974,SchmidtRichter2022}, with a local minimization. Elementary-cube decompositions are known for finite-range Ising Hamiltonians~\citep{Cappi1992,Johnston1996}. Cluster bounds can also certify global optimality in generalized Ising models~\citep{Huang2016}. The intermediate pattern defined in Sect.~\ref{sec:classes} occurs, up to translation, as $\bar\psi_4$ in Table~1 of Johnston and Malmini~\citep{Johnston1996}. Related ordering phenomena include strain-induced spatial modulation in lattice-mismatched solids~\citep{Frechette2019}, layered and checkerboard arrangements during spin-crossover relaxation~\citep{Belmouri2024}, and intervening stripe phases in two-dimensional Falicov--Kimball-type systems~\citep{Derzhko2005}. Competing elastic interactions also lead to multistep ordering in spin-crossover models~\citep{Cruddas2020}.

Eliminating the displacement field leaves a nonlocal anisotropic stiffness. We bound its Fourier symbol by a local expression exact on all period-two fields. The cube minimizers then force their continuation across shared faces, ruling out competitors of longer period (Theorem~\ref{th:classes}). Section~\ref{sec:asym} separates local selection from strong-coupling behavior and resolves the competition between quartic and sextic bond energies when the quartic coefficient tends to zero. The intermediate structure also sets the optimal defect bound for a reference material (Theorem~\ref{th:sharp}). Theorem~\ref{th:chemical} reduces small finite-range chemical perturbations to two independent energy shifts.

\section{Physical basis and mathematical model}\label{sec:1}

\subsection{Competing elastic and electronic mechanisms of ordering}\label{sec:1.1}

A stress-free cell would have the fractional volume change $\alpha\sigma_x$, where $\alpha>0$ and $\sigma_x=+1$ for species $\mathrm A$ or $-1$ for species $\mathrm B$. The actual strains derive from a common displacement field. When the prescribed eigenstrains are incompatible, relaxation costs elastic energy even at zero temperature.

\begin{figure}[!htbp]
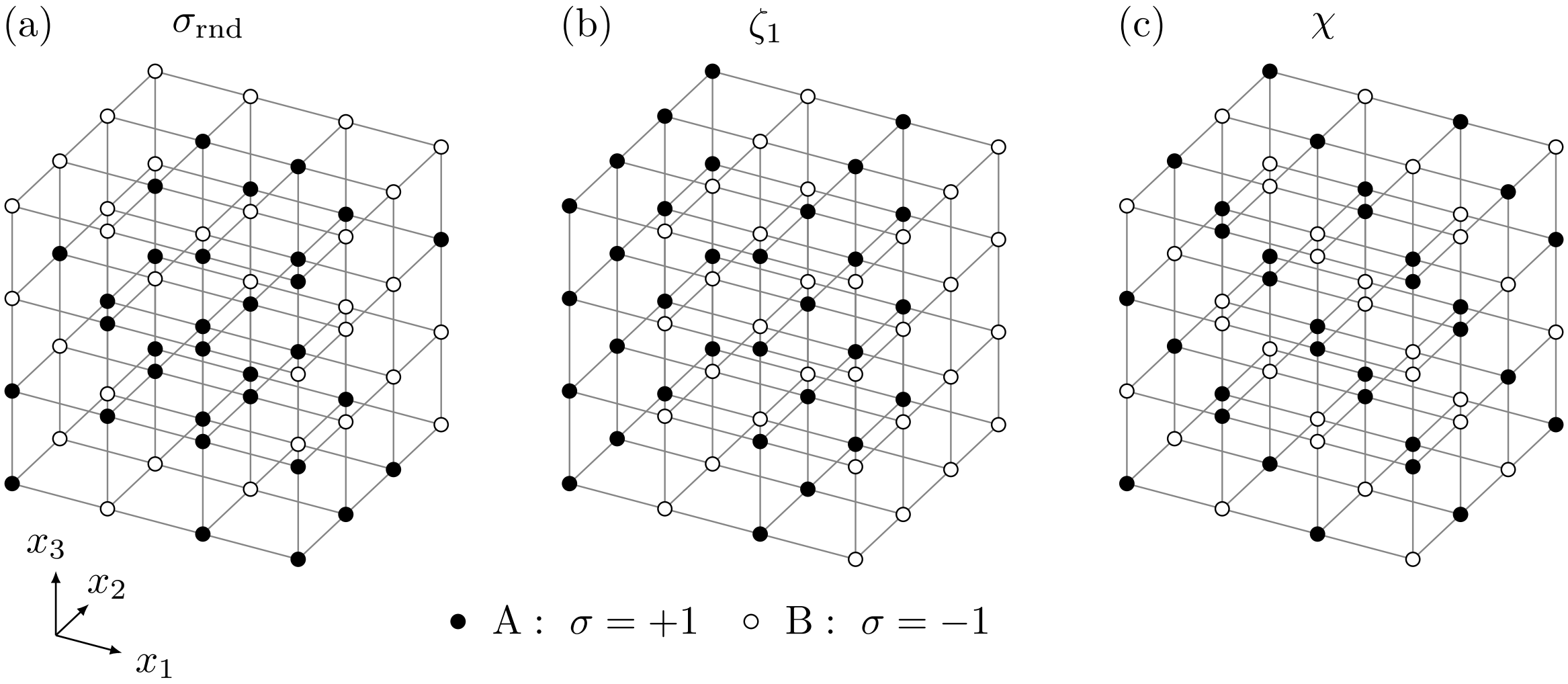

\centering
\begingroup
\ArticleSchematicStyles
\resizebox{0.90\linewidth}{!}{%

}%
\endgroup
\caption{Chemical configurations on a cubic lattice of \(4\times4\times4\) sites. The three panels show (a) a random equiatomic configuration, (b) alternating layers, and (c) checkerboard order. Sites are shown at their reference positions. Bonds across periodic boundaries are omitted}\label{fig:1}
\end{figure}

On each nearest-neighbor bond an electronic dimer has two orbitals with opposite energy shifts proportional to the difference in actual volumetric strain. The coupling $g\ge0$ favors strain alternation. Figure~\ref{fig:1} compares a random equiatomic configuration $\sigma_{\rm rnd}$, alternating layers $\zeta_1(x)=(-1)^{x_1}$ and checkerboard order $\chi_x=(-1)^{x_1+x_2+x_3}$.

\subsection{Assumptions and limitations of the model}\label{sec:1.2}

We minimize the zero-temperature energy for equal numbers of both species. The harmonic elastic tensor is uniform and cubic. We impose zero macroscopic strain. Real displacements are measured in units of the cell edge $h$. Components on different faces of a cell do not constitute the displacement vector of an atom. The staggered grid removes spurious zero modes (Appendix~\ref{sec:A.2}).

The electrons are spinless and their chemical potential is fixed. Dimers on different bonds are independent even when the bonds share a site. The reference model omits direct chemical interactions, Coulomb interactions, interdimer hopping, vibrations and kinetic barriers. Sections~\ref{sec:asym} and~\ref{sec:chemical} vary the bond law and the direct chemical interactions separately.

\subsection{Model variables, normalization, and dimensions}\label{sec:1.3}

Consider a three-dimensional periodic cubic lattice $\Lambda_L$ with $L$ unit cells along each coordinate axis, where $L\geq 2$ is even. Let $N$ denote the total number of cells and $\mathcal B_L$ the set of nearest-neighbor bonds. Then
\begin{equation*}
	\Lambda_L=(\mathbb Z/L\mathbb Z)^3,
	\qquad N=L^3,
	\qquad \mathcal B_L=\Lambda_L\times\{1,2,3\}.
	\tag{1.1}\label{eq:1.1}
\end{equation*}
Let $\mathbf e_i$ denote the $i$th Cartesian unit vector. Each bond $(x,i)$ joins $x$ to $x+\mathbf e_i$ modulo $L$. There are $3N$ indexed bonds. For $L=2$ both $(x,i)$ and $(x+\mathbf e_i,i)$ join the same pair of sites. Each carries a separate dimer, so all bond sums, the Laplacian and the defect count retain both contributions. The composition constraint gives

\begin{equation*}
	\Sigma_{L,0}
	=
	\left\{
	\sigma\in\{-1,1\}^{\Lambda_L}
	\;\middle|\;
	\sum_{x\in\Lambda_L}\sigma_x=0
	\right\}.
	\tag{1.2}\label{eq:1.2}
\end{equation*}
Thus the mean volumetric eigenstrain is zero.

For site fields $f,w$ we use the inner product and norm
\[
\langle f,w\rangle
=
\sum_{x\in\Lambda_L}\overline{f_x}\,w_x,
\qquad
\|f\|^2
=
\sum_{x\in\Lambda_L}|f_x|^2,
\]
where $\overline{f_x}$ denotes complex conjugation. We sum over all components of vector or bond fields. Norms are unnormalized unless specified. Repeated Cartesian indices are summed only when a sum is shown.

Strains are dimensionless. Physical moduli $C^{\rm phys}_{ijkl}$ have units of pressure. We use $C_{ijkl}=v_0 C^{\rm phys}_{ijkl}$ with $v_0=h^3$, so the elastic coefficients have units of energy. The reference hopping amplitude $t_0$ sets the numerical energy unit.

\subsection{Discrete elasticity and volumetric strain response}\label{sec:1.4}

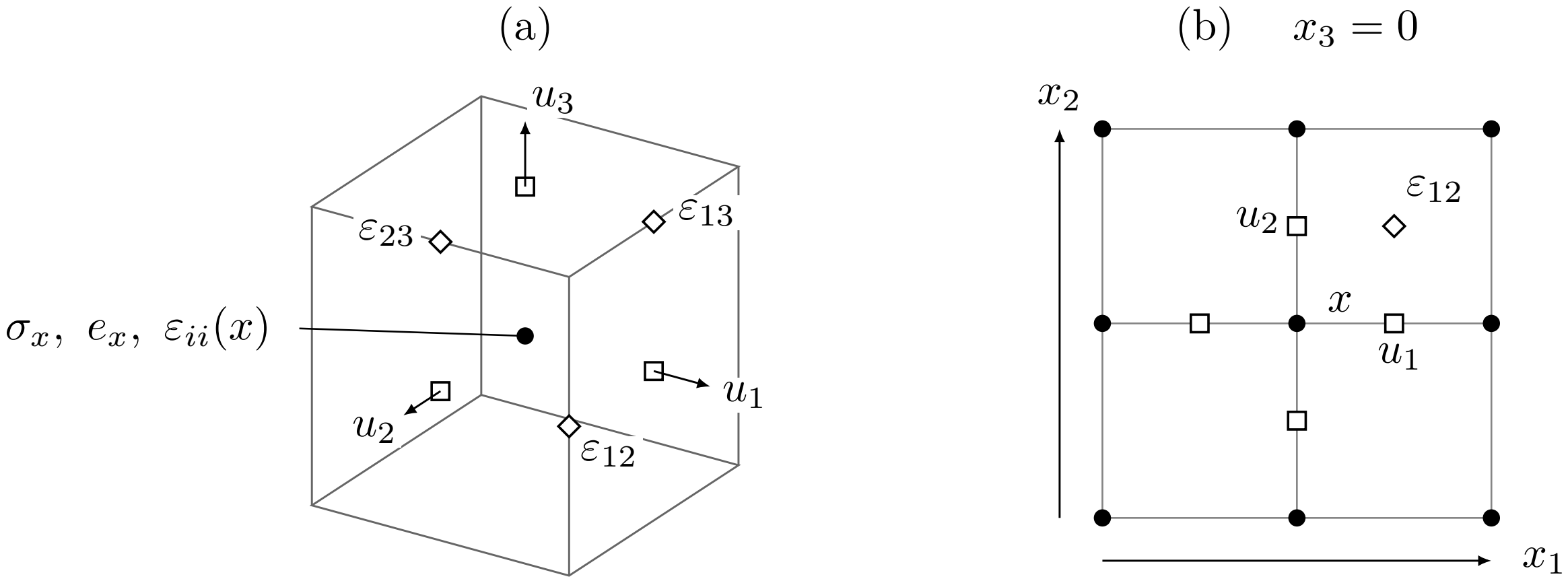
\begin{figure}[!htbp]
\centering
\begingroup
	\ArticleSchematicStyles
	\resizebox{0.90\linewidth}{!}{%
		\begin{tikzpicture}[x=1cm,y=1cm]

			\draw[black!60,line width=.45pt]
			(2.50,1.43) -- (4.55,0.87) --
			(3.20,-0.01) -- (1.15,0.55) -- cycle;
			
			\draw[black!60,line width=.45pt]
			(2.50,3.81) -- (4.55,3.25) --
			(3.20,2.37) -- (1.15,2.93) -- cycle;
			
			\draw[black!60,line width=.45pt]
			(2.50,1.43) -- (2.50,3.81);
			
			\draw[black!60,line width=.45pt]
			(1.15,0.55) -- (1.15,2.93);
			
			\draw[black!60,line width=.45pt]
			(4.55,0.87) -- (4.55,3.25);
			
			\draw[black!60,line width=.45pt]
			(3.20,-0.01) -- (3.20,2.37);

			\node[centerpoint] at (2.85,1.90) {};
			\draw[black,line width=.4pt]
			(2.85,1.90) -- (1.05,1.96);
			
			\node[anchor=east] at (0.96,1.96)
			{$\sigma_x,\ e_x,\ \varepsilon_{ii}(x)$};

			\node[facepoint] at (3.875,1.62) {};
			\draw[direction]
			(3.875,1.62) -- (4.326,1.497);
			\node[fill=white,inner sep=1pt]
			at (4.60,1.43) {$u_1$};
			
			\node[facepoint] at (2.175,1.46) {};
			\draw[direction]
			(2.175,1.46) -- (1.878,1.266);
			\node[fill=white,inner sep=1pt]
			at (1.65,1.15) {$u_2$};
			
			\node[facepoint] at (2.85,3.09) {};
			\draw[direction]
			(2.85,3.09) -- (2.85,3.614);
			\node[fill=white,inner sep=1pt]
			at (3.08,3.78) {$u_3$};

			\node[edgepoint] at (3.20,1.18) {};
			\node[fill=white,inner sep=1pt]
			at (3.52,0.96) {$\varepsilon_{12}$};
			
			\node[edgepoint] at (3.875,2.81) {};
			\node[fill=white,inner sep=1pt]
			at (4.30,2.88) {$\varepsilon_{13}$};
			
			\node[edgepoint] at (2.175,2.65) {};
			\node[fill=white,inner sep=1pt]
			at (1.75,2.72) {$\varepsilon_{23}$};
			
			\node at (2.85,4.35) {(a)};

			\begin{scope}[shift={(9.0,2.0)},x=1.55cm,y=1.55cm]
				
				\foreach \i in {-1,0,1}{
					\draw[bond] (\i,-1) -- (\i,1);
					\draw[bond] (-1,\i) -- (1,\i);
				}
				
				\foreach \i in {-1,0,1}{
					\foreach \j in {-1,0,1}{
						\node[centerpoint] at (\i,\j) {};
					}
				}
				
				\node[facepoint] at (-0.5,0) {};
				\node[facepoint] at (0.5,0) {};
				\node[facepoint] at (0,-0.5) {};
				\node[facepoint] at (0,0.5) {};
				
				\node[edgepoint] at (0.5,0.5) {};
				
				\node at (0.53,-0.17) {$u_1$};
				\node at (-0.20,0.53) {$u_2$};
				\node at (0.71,0.69) {$\varepsilon_{12}$};
				\node[anchor=west] at (0.07,0.11) {$x$};
				
				\draw[direction] (-1,-1.22) -- (1,-1.22);
				\node[anchor=west] at (1.07,-1.22) {$x_1$};
				
				\draw[direction] (-1.22,-1) -- (-1.22,1);
				\node at (-1.22,1.16) {$x_2$};
				
			\end{scope}
			
			\node at (9.0,4.35) {(b) \quad $x_3=0$};
			
		\end{tikzpicture}%
	}
	\endgroup
\caption{Locations of the variables on the staggered grid. Panels (a) and (b) show a unit cell and the \(x_3=0\) section of the lattice, respectively. Black dots mark cell centers, squares mark face centers, and diamonds mark edge midpoints. Arrows indicate the directions of the displacement components}\label{fig:2}
\end{figure}

On the staggered grid (Fig.~\ref{fig:2}), the component $u_i$ of the dimensionless displacement field is defined at the center $x+\mathbf e_i/2$ of the face perpendicular to coordinate axis $i$. The normal strain components are defined at the cell centers and the shear components at the midpoints of the corresponding edges.

In linear elasticity the infinitesimal strain tensor is \mbox{$\varepsilon_{ij}=\tfrac12(\partial u_i/\partial x_j+\partial u_j/\partial x_i)$}. On the staggered grid the discrete normal and shear strains are
\begin{align*}
	\varepsilon_{ii}(x)
	&=
	u_i\left(x+\frac{\mathbf e_i}{2}\right)
	-
	u_i\left(x-\frac{\mathbf e_i}{2}\right),
	\tag{1.3}\label{eq:1.3}\\[4pt]
	2\varepsilon_{ij}
	\left(x+\frac{\mathbf e_i+\mathbf e_j}{2}\right)
	&=
	u_i\left(x+\frac{\mathbf e_i}{2}+\mathbf e_j\right)
	-
	u_i\left(x+\frac{\mathbf e_i}{2}\right)
	\\
	&\quad+
	u_j\left(x+\frac{\mathbf e_j}{2}+\mathbf e_i\right)
	-
	u_j\left(x+\frac{\mathbf e_j}{2}\right),
	\qquad i<j.
	\tag{1.4}\label{eq:1.4}
\end{align*}
No factor of $1/h$ appears in these differences because both displacements and spatial coordinates are measured in units of the reference cell edge length~$h$.

The species occupying a cell determines its eigenstrain. Since the cell's preferred fractional change in length is the same in all three coordinate directions, its eigenstrain tensor is
\[
  \varepsilon_x^*=\frac{\alpha\sigma_x}{3}I,
  \qquad \operatorname{tr}\varepsilon_x^*=\alpha\sigma_x,
\]
where $I$ is the second-order identity tensor. The factor $1/3$ reflects the equal partition of the volumetric eigenstrain among the three coordinate directions.

Summing the normal components in~\eqref{eq:1.3} gives the linearized fractional volume change, or volumetric strain,

\[
e_x
=
\operatorname{tr}\varepsilon(x)
=
\sum_{i=1}^{3}\varepsilon_{ii}(x).
\]
The trace $e_x$ generally differs from $\alpha\sigma_x$. Compatibility holds because all six independent strain components derive from $u$. Periodicity fixes the macroscopic strain. We remove rigid translations by imposing

\begin{equation*}
	\mathcal U_0
	=
	\left\{
	u\;\middle|\;
	\sum_{x\in\Lambda_L}
	u_i\left(x+\frac{\mathbf e_i}{2}\right)=0,
	\quad i=1,2,3
	\right\}.
	\tag{1.5}\label{eq:1.5}
\end{equation*}

For the analysis below, we introduce two linear difference operators $G$ and $D$ acting on a scalar field $f$ defined on the lattice sites,
\[
(Gf)_i\left(x+\frac{\mathbf e_i}{2}\right)
=
f_x-f_{x+\mathbf e_i},
\qquad
(Df)_{(x,i)}
=
f_x-f_{x+\mathbf e_i}.
\]
The operator $G$ assigns the difference to the center of the face separating the two cells, whereas $D$ assigns it to the corresponding nearest-neighbor bond.

Let $G^*$ and $D^*$ denote the adjoints of $G$ and $D$ with respect to the inner products defined above. Summation by parts under periodic boundary conditions and Eq.~\eqref{eq:1.3} give (see Appendix~\ref{sec:A.1})
\begin{equation*}
e=G^*u,\qquad G^*G=D^*D=-\Delta,\qquad
\mathcal E_0=\mathbf 1^\perp=\left\{e\;\middle|\;
\sum_{x\in\Lambda_L}e_x=0\right\}.
	\tag{1.6}\label{eq:1.6}
\end{equation*}
Here $\Delta$ is the discrete Laplacian defined by
\[
(\Delta f)_x
=
\sum_{i=1}^{3}
\left(
f_{x+\mathbf e_i}
+
f_{x-\mathbf e_i}
-
2f_x
\right).
\]
In~\eqref{eq:1.6}, $\mathbf 1$ has every entry equal to one, and $\Ezero$ is the space of real zero-mean traces. Periodicity gives $\sum_x e_x=0$. Conversely, each $e\in\Ezero$ is $G^*u$ for some $u\in\Uzero$ by~\eqref{eq:A.3}. The trace alone does not determine the deviatoric strain.

For cubic symmetry we use Voigt notation $C_{11}=C_{1111}$, $C_{12}=C_{1122}$ and $C_{44}=C_{2323}=C_{1212}$. Define $B=(C_{11}+2C_{12})/3$, $\mu=C_{44}$ and $\delta=C_{11}-C_{12}-2C_{44}$. These are the bulk modulus, a shear modulus and the elastic anisotropy parameter in energy units. The isotropic medium with the same $B,\mu$ has longitudinal stiffness $C_0$. Then

\begin{equation*}
	\begin{gathered}
		C_0=B+\frac{4\mu}{3},
		\qquad
		C_{11}=C_0+\frac{2\delta}{3},
		\\[3pt]
		C_{12}=B-\frac{2\mu}{3}-\frac{\delta}{3},
		\qquad
		C_{44}=\mu.
	\end{gathered}
	\tag{1.7}\label{eq:1.7}
\end{equation*}

Mechanical stability requires $C_{11}+2C_{12}>0$, $C_{44}>0$, and $C_{11}-C_{12}>0$. By Eq.~\eqref{eq:1.7}, these conditions are equivalent to $B>0$, $\mu>0$, and $2\mu+\delta>0$. They ensure a positive elastic energy cost for volume changes, shear, and distortions due to unequal normal strains.

We study negative cubic anisotropy, $\delta=-\eta$ with $0<\eta<2\mu$. The axial longitudinal stiffness $C_1=C_{11}=C_0-2\eta/3$ satisfies $0<C_1<C_0$. The Zener anisotropy ratio is
\[
A_{\mathrm Z}
=
\frac{2C_{44}}{C_{11}-C_{12}}
=
\frac{2\mu}{2\mu-\eta}
>1.
\]
The quantities $B$, $\mu$, $\delta$, $\eta$, $C_0$, and $C_1$ have dimensions of energy, whereas $A_{\mathrm Z}$ is dimensionless.

The elastic energy of the crystal depends on the difference between the actual strain and the eigenstrain in each cell. For cubic symmetry, it takes the form
\begin{align*}
	H_{\mathrm{mec}}(u,\sigma)
	&=
	\frac{C_{11}}{2}
	\sum_{x,i}
	\left(
	\varepsilon_{ii}(x)
	-
	\frac{\alpha\sigma_x}{3}
	\right)^2
	\\
	&\quad+
	C_{12}
	\sum_{x,i<j}
	\left(
	\varepsilon_{ii}(x)
	-
	\frac{\alpha\sigma_x}{3}
	\right)
	\left(
	\varepsilon_{jj}(x)
	-
	\frac{\alpha\sigma_x}{3}
	\right)
	\\
	&\quad+
	2\mu
	\sum_{x,i<j}
	\varepsilon_{ij}
	\left(
	x+\frac{\mathbf e_i+\mathbf e_j}{2}
	\right)^2.
	\tag{1.8}\label{eq:1.8}
\end{align*}
The first two terms account for normal strains and the last for shear strains. Since the eigenstrain is hydrostatic, its shear components vanish.

Equation~\eqref{eq:1.8} is the discrete counterpart of the linear elasticity functional
\[
H_{\mathrm{mec}}
=
\frac{1}{2}
\int_{\mathcal V}
(\varepsilon-\varepsilon^*)
:
C^{\mathrm{phys}}
:
(\varepsilon-\varepsilon^*)
\,dV,
\]
where $\mathcal V$ is the reference domain and the colon denotes a double tensor contraction.

Expanding Eq.~\eqref{eq:1.8} and using $C_{11}+2C_{12}=3B$, $\sigma_x^2=1$, and $e=G^*u$, we obtain
\begin{equation*}
	H_{\mathrm{mec}}(u,\sigma)
	=
	\frac{1}{2}
	\langle u,K_\delta u\rangle
	-
	a\langle\sigma,G^*u\rangle
	+
	\frac{a^2N}{2B},
	\qquad
	a=B\alpha.
	\tag{1.9}\label{eq:1.9}
\end{equation*}
The elastic stiffness $K_\delta$ is positive definite on $\Uzero$. Since $-a\langle\sigma,G^*u\rangle=-a\langle G\sigma,u\rangle$, the generalized force conjugate to $u$ is $aG\sigma$, corresponding to physical force $(a/h)G\sigma$. At zero displacement, \mbox{$H_{\rm mec}(0,\sigma)=B\alpha^2N/2$}. Both $a$ and $K_\delta$ have units of energy. At $g=0$ the electronic energy is independent of $u$. Minimizing~\eqref{eq:1.9} gives

\[
 K_\delta u_{\mathrm{eq}}=aG\sigma,\qquad
 u_{\mathrm{eq}}=aK_\delta^+G\sigma,
\]
where the pseudoinverse $K_\delta^+$ coincides with the inverse on $\mathcal U_0$ and vanishes on the three translational modes of the crystal.

The corresponding equilibrium volumetric strain field is
\[
e_{\mathrm{eq}}
=
G^*u_{\mathrm{eq}}
=
aG^*K_\delta^+G\sigma
=
aR_\delta\sigma.
\]
The volumetric response $R_\delta=G^*K_\delta^+G$ is positive definite on $\Ezero$ and has units of inverse energy. Equiatomic composition implies $G\sigma\ne0$, hence $u_{\rm eq}\ne0$. At fixed $B,\mu,\alpha,u,\sigma$, Eqs.~\eqref{eq:1.7} and~\eqref{eq:1.8} give

\begin{equation*}
	H_{\mathrm{mec},\delta}
	-
	H_{\mathrm{mec},0}
	=
	\frac{\delta}{2}
	\sum_{x,i}
	\left(
	\varepsilon_{ii}(x)-\frac{e_x}{3}
	\right)^2.
	\tag{1.10}\label{eq:1.10}
\end{equation*}
The hydrostatic eigenstrain cancels in~\eqref{eq:1.10}. For $\delta<0$ the normal deviatoric strains $\varepsilon_{ii}(x)-e_x/3$ cost less than in the isotropic medium.

To study this directional dependence, we use the discrete Fourier transform. The allowed wave vectors are
\[
k=\frac{2\pi}{L}(j_1,j_2,j_3),
\qquad
j_i=-\frac{L}{2},\ldots,\frac{L}{2}-1.
\]
For a scalar field $f$ defined on lattice sites and displacement components defined at face centers, we use the unitary transforms
\begin{align*}
 \widehat f(k)&=\frac{1}{\sqrt N}\sum_{x\in\Lambda_L}f_x\,\exp(-\mathrm i k\cdot x),\\
 \widehat u_i(k)&=\frac{1}{\sqrt N}\sum_{x\in\Lambda_L}
 u_i\left(x+\frac{\mathbf e_i}{2}\right)
 \exp\left[-\mathrm i k\cdot\left(x+\frac{\mathbf e_i}{2}\right)\right],
\end{align*}
where $\mathrm i$ is the imaginary unit. Accounting for the positions of the displacement components on the staggered grid gives the Fourier symbols of the difference operators,
\[
 \widehat G(k)=-\mathrm i q,\qquad \widehat{G^*}(k)=\mathrm i q^*,
 \qquad q=(q_1,q_2,q_3)^{\mathsf T},\qquad q_i=2\sin\frac{k_i}{2},
\]
where $q^*$ denotes the Hermitian transpose of $q$. We also introduce
\[
\ell(k)
=
q^*q
=
\sum_{i=1}^{3}q_i^2
=
4\sum_{i=1}^{3}\sin^2\frac{k_i}{2},
\qquad
0\leq\ell(k)\leq12,
\]
the eigenvalue of $-\Delta$ for the corresponding Fourier mode. In our units, $k$, $q$, and $\ell(k)$ are dimensionless.

In Fourier space, the elastic stiffness operator $K_\delta$ is represented by the matrix
\begin{equation*}
	K_\delta(k)
	=
	\mu\ell I
	+
	\left(
	B+\frac{\mu}{3}-\frac{\delta}{3}
	\right)qq^*
	+
	\delta\operatorname{diag}
	\left(q_1^2,q_2^2,q_3^2\right).
	\tag{1.11}\label{eq:1.11}
\end{equation*}

Appendix~\ref{sec:A} derives~\eqref{eq:1.11} and proves $K_\delta(k)\succ0$ for $k\ne0$. The three translation modes at $k=0$ exhaust the null space.

The volumetric strain response operator $R_\delta$ has the scalar Fourier symbol $r_\delta(k)$,
\begin{equation*}
	R_\delta=G^*K_\delta^+G,
	\qquad
	r_\delta(k)=
	\begin{cases}
		q^*K_\delta(k)^{-1}q, & k\ne0,\\[3pt]
		0, & k=0.
	\end{cases}
	\tag{1.12}\label{eq:1.12}
\end{equation*}
At $g=0$ the response to each composition mode is $\widehat e_{\mathrm{eq}}(k)=a\,r_\delta(k)\widehat\sigma(k)$.

Thus $r_\delta(k)>0$ for $k\ne0$ and we invert $R_\delta$ only on $\Ezero$. For $\delta=0$ and $k\ne0$, $K_0(k)q=C_0\ell q$, hence $r_0(k)=q^*q/(C_0\ell)=1/C_0$. Thus $e_{\rm eq}=(B\alpha/C_0)\sigma$ at $g=0$. Anisotropy introduces dependence on the direction of $q$, which can differ from that of $k$ away from the long-wavelength limit $q_i\simeq k_i$. We retain $q_i=2\sin(k_i/2)$ throughout.

\subsection{The electronic dimer and its ground-state energy}\label{sec:1.5}

\begin{figure}[!htbp]
\centering
\begingroup
	\ArticleSchematicStyles
	\resizebox{0.90\linewidth}{!}{%
		\begin{tikzpicture}[x=1cm,y=1cm]

			\node at (2.1,4.80) {(a)};
			
			\node[orbital] (L) at (0.35,2.95) {};
			\node[orbital] (R) at (3.85,2.95) {};
			
			\draw[>=latex,<->,line width=.6pt]
			(L.east) -- node[above=4pt] {$t$} (R.west);
			
			\node[above=5pt] at (L.north) {$b,L$};
			\node[above=5pt] at (R.north) {$b,R$};
			
			\node[below=6pt] at (L.south) {$-gr$};
			\node[below=6pt] at (R.south) {$+gr$};
			
			\node at (0.35,1.65) {$e_x$};
			\node at (3.85,1.65) {$e_{x+\mathbf e_i}$};
			
			\node at (2.1,0.65)
			{$r=e_x-e_{x+\mathbf e_i}$};

			\node at (9.50,4.80) {(b)};
			
			\begin{axis}[
				at={(6.20cm,0.25cm)},
				anchor=south west,
				width=6.6cm,
				height=4.05cm,
				scale only axis,
				xmin=-6,
				xmax=6,
				ymin=-2.4,
				ymax=2.4,
				xlabel={$r$},
				ylabel={$E/t$},
				xtick={-6,-4,-2,0,2,4,6},
				ytick={-2,-1,0,1,2},
				axis line style={line width=.5pt},
				tick style={black,line width=.45pt},
				tick align=inside,
				minor tick num=1,
				tick label style={font=\footnotesize},
				label style={font=\small},
				clip=false
				]

				\addplot[
				black!60,
				dashed,
				line width=.6pt,
				domain=-6:6,
				samples=2
				]
				{0.3*x};
				
				\addplot[
				black!60,
				dashed,
				line width=.6pt,
				domain=-6:6,
				samples=2
				]
				{-0.3*x};

				\addplot[
				black,
				line width=.85pt,
				domain=-6:6,
				samples=201
				]
				{sqrt(1+0.09*x^2)};
				
				\addplot[
				black,
				line width=.85pt,
				domain=-6:6,
				samples=201
				]
				{-sqrt(1+0.09*x^2)};

				\node[font=\small]
				at (axis cs:-1.9,1.78) {$E_+/t$};
				
				\node[font=\small]
				at (axis cs:-1.9,-1.78) {$E_-/t$};

				\draw[>=latex,<->,line width=.5pt]
				(axis cs:0,-1) -- (axis cs:0,1);
				
				\node[
				anchor=west,
				fill=white,
				inner sep=1pt,
				font=\footnotesize
				]
				at (axis cs:1.05,0) {$\Delta E/t=2$};
				
			\end{axis}
		\end{tikzpicture}%
	}
	\endgroup
\caption{Electronic dimer at \(\mu_e=0\). (a) Electron hopping between localized orbitals. (b) Energy levels as functions of the difference \(r\) in volumetric strain between adjacent cells for \(t=t_0\) and \(g/t_0=0.3\). Dashed lines show the levels without hybridization, and solid curves include hopping. The arrow marks the minimum level splitting. For clarity, the plot extends to values of \(r\) outside the range of validity of linear elasticity}\label{fig:3}
\end{figure}
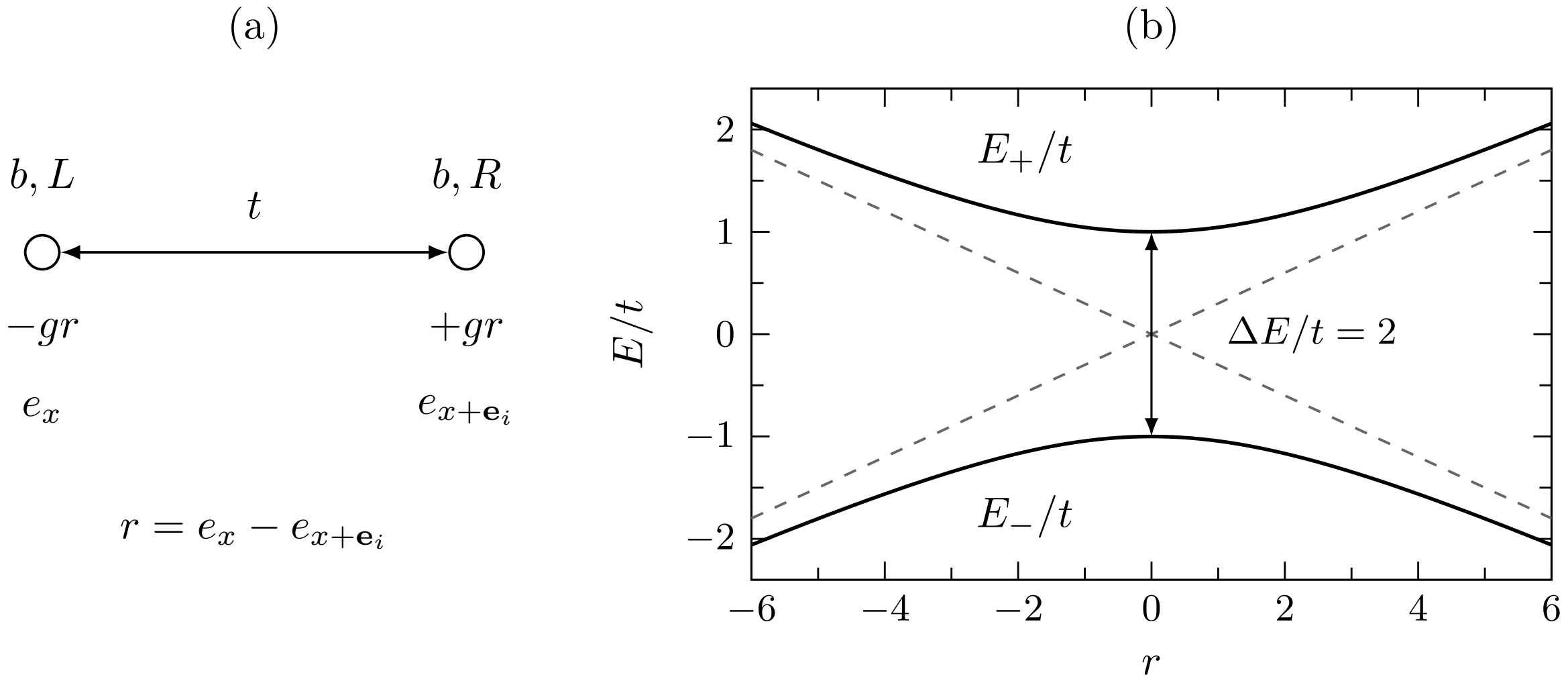

Each bond $b=(x,i)\in\mathcal B_L$ carries two localized orbitals, labeled $L$ at $x$ and $R$ at $x+\mathbf e_i$ (Fig.~\ref{fig:3}).

The creation and annihilation operators for spinless electrons obey the canonical anticommutation relations
\[
 \{c_{b,s},c^\dagger_{b',s'}\}=\delta_{bb'}\delta_{ss'},\qquad
 \{c_{b,s},c_{b',s'}\}=0,\qquad s,s'\in\{L,R\}.
\]
The number operator $n_{b,s}=c^\dagger_{b,s}c_{b,s}$ has eigenvalues 0 and 1. There are $6N$ orbitals in total. Even bonds that share an endpoint have distinct orbitals.

Write $t>0$ for the hopping amplitude and $r=r_b=(De)_b=e_x-e_{x+\mathbf e_i}$ for the strain difference. The two levels shift by $-gr$ and $+gr$, with $g\ge0$. At zero hopping their separation is $2g|r|$.

We neglect any common shift of the levels under uniform strain. Exchanging the ends of the bond reverses the signs of both $r$ and $n_{b,L}-n_{b,R}$, leaving the Hamiltonian invariant.

In the grand canonical ensemble at electronic chemical potential $\mu_e$, the Hamiltonian of a single dimer is
\begin{equation*}
	\begin{aligned}
		\widehat h_{b,\mu_e}(r)
		={}&
		-t\left(
		c_{b,L}^{\dagger}c_{b,R}
		+
		c_{b,R}^{\dagger}c_{b,L}
		\right)
		\\
		&-gr\left(n_{b,L}-n_{b,R}\right)
		-\mu_e\left(n_{b,L}+n_{b,R}\right).
	\end{aligned}
	\tag{1.13}\label{eq:1.13}
\end{equation*}
The terms describe hopping, coupling to strain and exchange with a reservoir. The parameters $t,g,\mu_e$ have units of energy.

We first consider the one-electron sector of the dimer. We choose the basis states
\[
|L\rangle=c_{b,L}^{\dagger}|0\rangle,
\qquad
|R\rangle=c_{b,R}^{\dagger}|0\rangle,
\]
where $|0\rangle$ denotes the dimer state with both orbitals empty. In this basis, the matrix of the Hamiltonian~\eqref{eq:1.13} and its characteristic determinant are
\begin{equation*}
	\begin{gathered}
		h_{b,\mu_e}^{(1)}(r)
		=
		\begin{pmatrix}
			-gr-\mu_e & -t\\
			-t & gr-\mu_e
		\end{pmatrix},
		\\[5pt]
		\det\left(h_{b,\mu_e}^{(1)}-EI\right)
		=
		(E+\mu_e)^2-t^2-g^2r^2.
	\end{gathered}
	\tag{1.14}\label{eq:1.14}
\end{equation*}

Setting this determinant to zero gives the one-electron energies and their splitting,
\begin{equation*}
	E_{\pm}(r)
	=
	-\mu_e\pm\sqrt{t^2+g^2r^2},
	\qquad
	\Delta E(r)
	=
	E_+(r)-E_-(r)
	=
	2\sqrt{t^2+g^2r^2}.
	\tag{1.15}\label{eq:1.15}
\end{equation*}

At zero hopping the levels coincide at $r=0$. Hopping lifts the degeneracy, giving a minimum splitting $\Delta E(0)=2t$. For $g>0$ the levels move apart as $|r|$ increases (Fig.~\ref{fig:3}).

Each dimer has a four-dimensional Fock space with basis $|0\rangle,|L\rangle,|R\rangle,|LR\rangle$, where $|LR\rangle=c_{b,L}^\dagger c_{b,R}^\dagger|0\rangle$. The full electronic space has dimension $4^{3N}$. Empty and doubly occupied dimers have energies $0$ and $-2\mu_e$, respectively, since hopping vanishes in both sectors and the shifts cancel. The complete spectrum is

\[
 \operatorname{spec}\widehat h_{b,\mu_e}(r)
 =\left\{0,\,-2\mu_e,\,E_-(r),\,E_+(r)\right\}.
\]

Single occupancy is unique for $|\mu_e|<\sqrt{t^2+g^2r^2}$, in particular whenever $|\mu_e|<t$. At $|\mu_e|=t$ the minimum remains $E_-(r)$, with degeneracy at $gr=0$ with the empty ($\mu_e=-t$) or doubly occupied ($\mu_e=t$) state. We take $\mu_e=0$ henceforth. Then $E_-(r)<0<E_+(r)$ and the system contains $3N$ electrons.

Exact diagonalization of the Hamiltonian~\eqref{eq:1.13} therefore yields the ground-state energy of a single electronic dimer,
\begin{equation*}
	E_e(r)=-\sqrt{t^2+g^2r^2}.
	\tag{1.16}\label{eq:1.16}
\end{equation*}

This energy is smooth and even in $r$. For $g>0$ it decreases with $|r|$. When $g|r|/t\ll1$, Eq.~\eqref{eq:1.16} gives

\begin{equation*}
	E_e(r)
	=
	-t
	-\frac{g^2r^2}{2t}
	+\frac{g^4r^4}{8t^3}
	+
	O\left(\frac{g^6r^6}{t^5}\right).
	\tag{1.17}\label{eq:1.17}
\end{equation*}

The constant $-t$ is the energy at $r=0$. The quadratic term favors unequal strains.

Summing the quadratic term over all lattice bonds gives
\[
 -\frac{g^2}{2t}\sum_{b\in\mathcal B_L}r_b^2
 =-\frac{g^2}{2t}\|De\|^2.
\]
At fixed strain norm, this term favors a checkerboard of expanded and contracted cells. Linear elasticity requires a small displacement gradient and small eigenstrain. These conditions do not ensure $g|r|/t\ll1$, so we retain~\eqref{eq:1.16}.

\subsection{Full Hamiltonian and exact elimination of the displacement field}\label{sec:1.6}

For fixed occupations $\sigma$ and displacements $u$ the full Hamiltonian is
\begin{equation*}
	\widehat H_{\mu_e}(\sigma,u)
	=
	H_{\mathrm{mec}}(u,\sigma)I
	+
	\sum_{b\in\mathcal B_L}
	\widehat h_{b,\mu_e}
	\bigl((DG^*u)_b\bigr),
	\tag{1.18}\label{eq:1.18}
\end{equation*}
where $I$ is the identity operator on the electronic state space. Here $r_b=(De)_b=(DG^*u)_b$.

Distinct dimers have disjoint sets of electronic orbitals, and each term in the Hamiltonian of an individual dimer contains an even number of fermionic operators. The dimer Hamiltonians therefore commute,
\[
\left[
\widehat h_{b,\mu_e}(r_b),
\widehat h_{b',\mu_e}(r_{b'})
\right]=0,
\qquad b\ne b'.
\]
Consequently, at fixed displacement field, the electronic ground-state energy is the sum of the ground-state energies of the individual dimers.

Using Eqs.~\eqref{eq:1.9} and~\eqref{eq:1.16} and setting $\mu_e=0$, we obtain the lowest eigenvalue of the full Hamiltonian,
\[
\begin{aligned}
	\lambda_{\min}
	\bigl(\widehat H_0(\sigma,u)\bigr)
	={}&
	\frac{1}{2}\langle u,K_\delta u\rangle
	-a\langle\sigma,e\rangle
	+\frac{a^2N}{2B}
	\\
	&-
	\sum_{b\in\mathcal B_L}
	\sqrt{t^2+g^2(De)_b^2}.
\end{aligned}
\]
All dimer energies depend on the same displacement field. At fixed $\sigma$ and $e=G^*u$, only the quadratic form $\langle u,K_\delta u\rangle/2$ depends on the remaining mechanical variables. We therefore first minimize this form at fixed $e$ and then minimize the total energy over $e\in\mathcal E_0$.

Fix an arbitrary field $e\in\mathcal E_0$. Set $\phi=R_\delta^{-1}e$ and $u_e=K_\delta^+G\phi$. Equation~\eqref{eq:1.12} then gives $G^*u_e=e$ and $K_\delta u_e=G\phi$. For any other $u\in\mathcal U_0$ with the same volumetric strain, write $u=u_e+v$ with $G^*v=0$. The field $v$ represents additional displacements that preserve the volume of every cell within linear elasticity. The cross term is $\langle v,K_\delta u_e\rangle=\langle G^*v,\phi\rangle=0$, so
\[
 \frac12\langle u,K_\delta u\rangle
 =\frac12\langle u_e,K_\delta u_e\rangle+\frac12\langle v,K_\delta v\rangle.
\]
Since $K_\delta$ is positive definite on $\mathcal U_0$, the minimizer is unique. Moreover, $\langle u_e,K_\delta u_e\rangle=\langle G^*u_e,\phi\rangle
=\langle e,R_\delta^{-1}e\rangle$. Thus, for a prescribed volumetric strain field,
\begin{equation*}
u_e=K_\delta^+GR_\delta^{-1}e,\qquad
\frac12\langle u_e,K_\delta u_e\rangle
=\frac12\langle e,R_\delta^{-1}e\rangle.
	\tag{1.19}\label{eq:1.19}
\end{equation*}
The operator $R_\delta^{-1}$ therefore accounts for the contributions of all components of the compatible strain tensor at fixed trace.

Substituting Eq.~\eqref{eq:1.19} into the total energy gives the reduced energy functional for a fixed chemical configuration $\sigma$,
\begin{equation*}
	\boxed{
		\begin{aligned}
			H_\sigma(e)
			={}&
			\frac{a^2N}{2B}
			+
			\frac{1}{2}\langle e,R_\delta^{-1}e\rangle
			-a\langle\sigma,e\rangle
			\\
			&-
			\sum_{b\in\mathcal B_L}
			\sqrt{t^2+g^2(De)_b^2},
			\qquad e\in\mathcal E_0.
		\end{aligned}
	}
	\tag{1.20}\label{eq:1.20}
\end{equation*}

At zero volumetric strain $H_\sigma(0)=a^2N/(2B)-3Nt$. The operator $R_\delta^{-1}$ is generally nonlocal. For $\delta=0$, $R_0^{-1}=C_0I$ on $\Ezero$ and the quadratic term reduces to

\[
\frac{1}{2}\langle e,R_0^{-1}e\rangle
=
\frac{C_0}{2}\sum_{x\in\Lambda_L}e_x^2.
\]

Let $E_{\min}(\sigma)$ denote the minimum energy after full mechanical relaxation at fixed atomic arrangement and $E_{\mathrm{gs}}$ the ground-state energy of the crystal. Both are total energies. The ground-state problem is
\begin{equation*}
\begin{gathered}
 E_{\min}(\sigma)=\min_{e\in\mathcal E_0}H_\sigma(e)
 =\min_{u\in\mathcal U_0}\lambda_{\min}\bigl(\widehat H_0(\sigma,u)\bigr),\\
 E_{\mathrm{gs}}=\min_{\sigma\in\Sigma_{L,0}}E_{\min}(\sigma).
\end{gathered}
	\tag{1.21}\label{eq:1.21}
\end{equation*}

We now establish that the functional~\eqref{eq:1.20} attains its minimum. Since $R_\delta^{-1}$ is positive definite on the finite-dimensional space $\mathcal E_0$, there is a constant $c_\delta>0$ such that $\langle e,R_\delta^{-1}e\rangle\ge c_\delta\|e\|^2$. As $D^*D=-\Delta$ and $\ell(k)\le12$, the Cauchy--Schwarz inequality gives
\[
 \|De\|_1=\sum_{b\in\mathcal B_L}|(De)_b|
 \le\sqrt{3N}\,\|De\|\le6\sqrt N\,\|e\|,\qquad
 |\langle\sigma,e\rangle|\le\sqrt N\,\|e\|.
\]
Using $\sqrt{t^2+g^2r^2}\le t+g|r|$, we obtain
\[
H_\sigma(e)
\geq
\frac{a^2N}{2B}
-3Nt
+\frac{c_\delta}{2}\|e\|^2
-(a+6g)\sqrt N\,\|e\|.
\]
Coercivity and continuity give a minimizer for each $\sigma$. Finiteness of $\Sigmazero$ ensures a global minimum.

We impose no proportionality constraint $e=S\sigma$ on the strain.

\section{Analytical results}
\label{sec:2}

\subsection{Ground states in the absence of electron--strain coupling
	\texorpdfstring{$(g=0)$}{(g=0)}}
\label{sec:2.1}

At $g=0$ the electronic energy is independent of strain. The mechanical energy therefore determines the spatial arrangement of the atoms. As in Sect.~\ref{sec:1.4}, we set $\delta=-\eta$, $0<\eta<2\mu$. The volumetric strain response operator $R_{-\eta}$ and its inverse satisfy the sharp bounds
\begin{equation*}
\frac{1}{C_0}P_\perp\preceq R_{-\eta}\preceq\frac{1}{C_1}P_\perp,
\qquad C_1I\preceq R_{-\eta}^{-1}\preceq C_0I
\quad\text{on }\mathcal E_0,
	\tag{2.1}\label{eq:2.1}
\end{equation*}
where $P_\perp=I-\frac{1}{N}\mathbf 1\mathbf 1^*$ is the orthogonal projection onto the space of zero-mean fields. For any scalar field $f$,
$(P_\perp f)_x=f_x-\frac{1}{N}\sum_{y\in\Lambda_L}f_y.$
For self-adjoint operators, $A\preceq B$ means that the associated quadratic forms satisfy $\langle f,Af\rangle \leq \langle f,Bf\rangle$ for every field $f$ in the space under consideration.

Both bounds in~\eqref{eq:2.1} are attained among the modes with $k\ne0$. The response $r_{-\eta}(k)$ attains its maximum $1/C_1$ only when $q$ lies along a coordinate axis and its minimum $1/C_0$ only when $|q_1|=|q_2|=|q_3|$ (Appendix~\ref{sec:B.1}). For a composition wave of fixed amplitude, an axial direction yields the largest energy reduction upon relaxation.

The total energy of the $3N$ dimers at $g=0$ is $-3Nt$. We use the superscript $(0)$ to denote the absence of electron--strain coupling. Completing the square in $e$ in~\eqref{eq:1.20} gives
\begin{equation*}
	\begin{aligned}
		H_\sigma^{(0)}(e)
		={}&
		\frac{a^2N}{2B}
		-3Nt
		-\frac{a^2}{2}
		\langle\sigma,R_{-\eta}\sigma\rangle
		\\
		&+
		\frac{1}{2}
		\left\langle
		e-aR_{-\eta}\sigma,\,
		R_{-\eta}^{-1}
		\left(e-aR_{-\eta}\sigma\right)
		\right\rangle.
	\end{aligned}
	\tag{2.2}\label{eq:2.2}
\end{equation*}

Since $R_{-\eta}^{-1}$ is positive definite on $\mathcal E_0$, the last term in~\eqref{eq:2.2} is nonnegative and vanishes only for $e=aR_{-\eta}\sigma$. Thus,
\begin{equation*}
	\begin{aligned}
		e_\sigma^{(0)}
		&=aR_{-\eta}\sigma,
		\\[4pt]
		E_{\min}^{(0)}(\sigma)
		&=
		\frac{a^2N}{2B}
		-3Nt
		-\frac{a^2}{2}
		\langle\sigma,R_{-\eta}\sigma\rangle.
	\end{aligned}
	\tag{2.3}\label{eq:2.3}
\end{equation*}

Thus we must maximize $\langle\sigma,R_{-\eta}\sigma\rangle$ over $\Sigmazero$.

\Needspace{8\baselineskip}
\begin{proposition}[Layered ground states]
	\label{proposition:2.1}

Let $g=0$, $\delta=-\eta$, and $0<\eta<2\mu$. Then the ground-state energy of the crystal is
	\begin{equation*}
		E_{\mathrm{gs}}^{(0)}
		=
		N\left(
		\frac{a^2}{2B}
		-3t
		-\frac{a^2}{2C_1}
		\right).
		\tag{2.4}\label{eq:2.4}
	\end{equation*}
The total energy attains its minimum for every equiatomic chemical configuration of the form
	\begin{equation*}
		\begin{gathered}
			\sigma_x=s(x_j),
			\qquad
			j\in\{1,2,3\},
			\qquad
			s(r)\in\{-1,1\},
			\\[4pt]
			\sum_{r=0}^{L-1}s(r)=0,
			\qquad
			e=\frac{a}{C_1}\sigma.
		\end{gathered}
		\tag{2.5}\label{eq:2.5}
	\end{equation*}
These configurations exhaust the set of chemical ground states of the system.

\end{proposition}

\nopagebreak[4]
\begin{proof}

Equiatomic composition implies $\sigma\in\mathcal E_0$, so $P_\perp\sigma=\sigma$. Moreover, $\sigma_x=\pm1$ gives $\|\sigma\|^2=N$. Applying the upper operator bound in~\eqref{eq:2.1}, we obtain
	\[
	\langle\sigma,R_{-\eta}\sigma\rangle
	\leq
	\frac{1}{C_1}\langle\sigma,\sigma\rangle
	=
	\frac{N}{C_1}.
	\]
By~\eqref{eq:2.3}, the right-hand side of~\eqref{eq:2.4} is therefore a lower bound on the energy of every admissible chemical configuration.

To show that this bound is attained, consider a chemical configuration $\sigma_x=s(x_j)$ that depends on a single spatial coordinate $x_j$. Its nonzero Fourier coefficients correspond exclusively to wave vectors along the $j$th coordinate axis. For these wave vectors, $r_{-\eta}(k)=1/C_1$. Hence,
\[
 R_{-\eta}\sigma=\frac{1}{C_1}\sigma,\qquad
 \langle\sigma,R_{-\eta}\sigma\rangle=\frac{N}{C_1}.
\]
This attains the lower bound on the energy, and~\eqref{eq:2.3} gives $e_\sigma^{(0)}=(a/C_1)\sigma$.

We next show that no other chemical configuration attains the minimum energy. By Parseval's identity, the quadratic form attains its maximum if and only if
	\[
	\sum_{k\ne0}
	\left(
	\frac{1}{C_1}-r_{-\eta}(k)
	\right)
	|\widehat\sigma(k)|^2
	=0.
	\]
Every summand is nonnegative. Appendix~\ref{sec:B.1} shows that $r_{-\eta}(k)=1/C_1$ holds only on the coordinate axes. The Fourier coefficients of the chemical configuration must therefore vanish off these axes.

Taking the inverse Fourier transform, we obtain
\[
 \sigma_x=\psi_1(x_1)+\psi_2(x_2)+\psi_3(x_3),\qquad
 \sum_{r=0}^{L-1}\psi_j(r)=0,\quad j=1,2,3,
\]
where $\psi_1$, $\psi_2$, and $\psi_3$ are real-valued periodic functions.

It remains to impose the restriction that the chemical variable $\sigma_x$ takes only the two values $+1$ and $-1$. Suppose that at least two of the functions, say $\psi_1$ and $\psi_2$, are nonconstant. We can then choose arguments such that
$\psi_1(x_1')<\psi_1(x_1'')$ and $\psi_2(x_2')<\psi_2(x_2'')$.
Holding the third coordinate $x_3$ fixed gives
	\[
	\begin{aligned}
		\psi_1(x_1')+\psi_2(x_2')+\psi_3(x_3)
		&<
		\psi_1(x_1'')+\psi_2(x_2')+\psi_3(x_3)
		\\
		&<
		\psi_1(x_1'')+\psi_2(x_2'')+\psi_3(x_3).
	\end{aligned}
	\]
Thus $\sigma$ takes at least three distinct values, contradicting $\sigma_x\in\{-1,1\}$.

Only one of the functions $\psi_j$ can therefore be nonconstant. The other two vanish identically because they have zero mean. Hence every chemical configuration that minimizes the total energy has the form~\eqref{eq:2.5}.

\end{proof}

The sequence of chemically uniform atomic planes is thus arbitrary subject to the equiatomic composition constraint. From~\eqref{eq:2.5} we have
\[
 e_x^{(0)}=\frac{B}{C_1}\alpha\sigma_x,\qquad
 C_1=B+\frac{2}{3}(2\mu-\eta)>B,\qquad 0<\frac{B}{C_1}<1.
\]
Thus $|e_x^{(0)}|<\alpha$. The trace $\alpha\sigma$ is admissible even though the full eigenstrain tensor is incompatible. Choosing the stacking direction and $L/2$ positive planes gives $3\binom{L}{L/2}$ distinct states on the labeled lattice, six at $L=2$. In the isotropic limit $R_0=C_0^{-1}P_\perp$ and all equiatomic arrangements are degenerate at $g=0$.

The admissible checkerboard has only the mode $k=(-\pi,-\pi,-\pi)$ with $|q_i|=2$, hence $R_{-\eta}\chi=\chi/C_0$. Equation~\eqref{eq:2.3} gives

\[
 e_\chi^{(0)}=\frac{a}{C_0}\chi,\qquad
 E_{\min}^{(0)}(\chi)=N\left(\frac{a^2}{2B}-3t-\frac{a^2}{2C_0}\right).
\]
Subtracting the energy of the layered ground state in~\eqref{eq:2.4} yields
\begin{equation*}
	E_{\min}^{(0)}(\chi)-E_{\mathrm{gs}}^{(0)}
	=
	\frac{a^2N}{2}
	\left(
	\frac{1}{C_1}-\frac{1}{C_0}
	\right)
	=
	\frac{a^2N\eta}{3C_0C_1}
	>0.
	\tag{2.6}\label{eq:2.6}
\end{equation*}

This energy cost per cell is independent of $L$. Checkerboard order requires an electronic energy gain sufficient to offset the elastic cost after relaxation.
\subsection{Equilibrium volumetric strain in the checkerboard configuration}
\label{sec:2.2}

For the checkerboard configuration $\sigma=\chi$, consider the volumetric strain field \mbox{$e_x=S\chi_x$} with \mbox{$S\geq0$}. The strain has the same magnitude in every cell and opposite signs for the two atomic species. Its root-mean-square value is
\[
S=
\left(
\frac{1}{N}\sum_{x\in\Lambda_L}e_x^2
\right)^{1/2}
=
\frac{\|e\|}{\sqrt N}.
\]

Since $\chi_{x+\mathbf e_i}=-\chi_x$, for each bond $b=(x,i)$ we have
\[
 (De)_b=S(\chi_x-\chi_{x+\mathbf e_i})=2S\chi_x,\qquad
 |(De)_b|=2S,\qquad \|De\|^2=12NS^2.
\]

Using $R_{-\eta}^{-1}\chi=C_0\chi$, we obtain the two strain-dependent terms in the mechanical energy,
\[
\frac{1}{2}\langle e,R_{-\eta}^{-1}e\rangle
=
\frac{NC_0S^2}{2},
\qquad
a\langle\chi,e\rangle=aNS.
\]
Each of the $3N$ dimers has the same electronic energy, $E_e(2S)=-\sqrt{t^2+4g^2S^2}.$

Substitution into the functional~\eqref{eq:1.20} gives the energy per cell of the checkerboard configuration and its minimum over the amplitude,
\begin{equation*}
	\begin{gathered}
		f_\chi(S)
		=
		\frac{H_\chi(S\chi)}{N}
		=
		\frac{a^2}{2B}
		+\frac{C_0S^2}{2}
		-aS
		-3\sqrt{t^2+4g^2S^2},
		\\[4pt]
		f_*=\min_{S\geq0}f_\chi(S).
	\end{gathered}
	\tag{2.7}\label{eq:2.7}
\end{equation*}

The restriction $S\geq0$ aligns the signs of the actual volumetric strain and the volumetric eigenstrain. Indeed, for any $S>0$,
$H_\chi(-S\chi)-H_\chi(S\chi)=2aNS>0.$
\Needspace{7\baselineskip}
\begin{lemma}[Uniqueness of the minimizer among fields $e=S\chi$]
	\label{lemma:2.1}

For any $g\geq0$, $t>0$, and $a>0$, the function $f_\chi(S)$ on the half-line $S\geq0$ has a unique global minimizer $S_*>0$. The amplitude $S_*$ is determined by
	\begin{equation*}
		C_0S_*
		=
		a+
		\frac{12g^2S_*}
		{\sqrt{t^2+4g^2S_*^2}}.
		\tag{2.8}\label{eq:2.8}
	\end{equation*}

\end{lemma}

\nopagebreak[4]
\begin{proof}

Differentiating~\eqref{eq:2.7} with respect to $S$ and dividing by $S>0$ gives
	\begin{equation*}
		\frac{f_\chi'(S)}{S}
		=
		C_0-\frac{a}{S}
		-
		\frac{12g^2}{\sqrt{t^2+4g^2S^2}},
		\qquad S>0.
		\tag{2.9}\label{eq:2.9}
	\end{equation*}
The derivative of the right-hand side is
	\[
	\frac{d}{dS}
	\left(
	\frac{f_\chi'(S)}{S}
	\right)
	=
	\frac{a}{S^2}
	+
	\frac{48g^4S}
	{\left(t^2+4g^2S^2\right)^{3/2}}
	>0.
	\]
Thus $f_\chi^\prime(S)/S$ increases from $-\infty$ to $C_0>0$. Its unique zero solves~\eqref{eq:2.8} and separates strict decrease of $f_\chi$ from strict increase.

\end{proof}

Equation~\eqref{eq:2.8} yields $S_*=a/C_0$ at $g=0$ and $S_*>a/C_0$ at $g>0$. Minimization over $S\chi$ gives only $\Emin(\chi)\le Nf_*$. Equality holds if the mechanical minimizer is unique (Sect.~\ref{sec:3.2}) or if the pair $(\chi,S_*\chi)$ is globally minimizing.

\Needspace{7\baselineskip}
\begin{lemma}[Upper bound on the root-mean-square volumetric strain]
	\label{lemma:2.2}

For each $\sigma\in\Sigmazero$, $H_\sigma$ has a minimizer $e_\sigma\in\Ezero$. Every such minimizer satisfies
	\begin{equation*}
		0<S_\sigma
		:=
		\frac{\|e_\sigma\|}{\sqrt N}
		\leq
		S_{\max}
		:=
		\frac{a+6g}{C_1}.
		\tag{2.10}\label{eq:2.10}
	\end{equation*}

\end{lemma}

\nopagebreak[4]
\begin{proof}

Existence was established in Sect.~\ref{sec:1.6}. By~\eqref{eq:2.1}, we may take $c_\delta=C_1$ in the bound derived there, independently of $L$, giving
	\begin{equation*}
		H_\sigma(e)
		\geq
		\frac{a^2N}{2B}
		-3Nt
		+\frac{C_1}{2}\|e\|^2
		-(a+6g)\sqrt N\,\|e\|.
		\tag{2.11}\label{eq:2.11}
	\end{equation*}
To see why the zero strain field cannot minimize the energy, consider the admissible variation $e=s\sigma$ with $s\in\mathbb R$.
The electronic energy is an even function of the volumetric strain difference, so its first derivative with respect to $s$ vanishes at $s=0$. Hence,
	\[
	\left.
	\frac{d}{ds}H_\sigma(s\sigma)
	\right|_{s=0}
	=
	-a\langle\sigma,\sigma\rangle
	=
	-aN<0.
	\]
The energy decreases for sufficiently small positive $s$, so $\|e_\sigma\|>0$.

To derive the upper bound, we use the stationarity condition for~\eqref{eq:1.20}. Introducing an auxiliary dimensionless field $p$ on the lattice bonds, we write the mechanical equilibrium equation as
	\begin{equation*}
		\begin{gathered}
			R_{-\eta}^{-1}e_\sigma
			=
			a\sigma+gD^*p,
			\\[4pt]
			p_b
			=
			\frac{g(De_\sigma)_b}
			{\sqrt{t^2+g^2(De_\sigma)_b^2}},
			\qquad
			|p_b|\leq1.
		\end{gathered}
		\tag{2.12}\label{eq:2.12}
	\end{equation*}
All terms in the first equation belong to $\mathcal E_0$. In particular,
$\langle\mathbf 1,D^*p\rangle=\langle D\mathbf 1,p\rangle=0.$
The Lagrange multiplier for the zero-mean constraint on the volumetric strain therefore vanishes.

Taking the inner product of the first equation in~\eqref{eq:2.12} with $e_\sigma$ gives
	\[
	\langle e_\sigma,R_{-\eta}^{-1}e_\sigma\rangle
	=
	a\langle\sigma,e_\sigma\rangle
	+
	g\langle p,De_\sigma\rangle.
	\]
By~\eqref{eq:2.1} and the bound $|p_b|\leq1$, we have
\[
 C_1\|e_\sigma\|^2\le a\sqrt N\,\|e_\sigma\|+g\|De_\sigma\|_1
 \le (a+6g)\sqrt N\,\|e_\sigma\|.
\]
Dividing by $C_1\sqrt N\,\|e_\sigma\|>0$ yields~\eqref{eq:2.10}.

\end{proof}

The bound $S_{\max}$ is uniform in $L$ and $\sigma$. It controls the root-mean-square strain. Bounds on $\max_x|e_x|$ or individual $\varepsilon_{ij}$ require further analysis.

\subsection{Spectral bound and competing mechanisms of chemical ordering}
\label{sec:2.3}

By~\eqref{eq:1.6} and Parseval's identity,
\[
 \|De\|^2=\langle e,-\Delta e\rangle
 =\sum_k\ell(k)|\widehat e(k)|^2,\qquad
 \ell(k)=4\sum_{i=1}^{3}\sin^2\frac{k_i}{2}\le12.
\]
On a periodic lattice with an even number of cells along each coordinate axis, the largest eigenvalue of $-\Delta$ is $12$. In the chosen Brillouin zone, it is attained only at the wave vector $k=(-\pi,-\pi,-\pi)$ corresponding to the checkerboard field $\chi$ introduced above.

The maximum of $\|De\|^2$ at fixed strain norm is therefore $12\|e\|^2$. Define
\begin{equation*}
	\begin{gathered}
		\mathcal D(e)
		:=
		12\|e\|^2-\|De\|^2
		\geq0,
		\\[4pt]
		\mathcal D(e)=0
		\quad\Longleftrightarrow\quad
		e=c\chi,
		\qquad c\in\mathbb R.
	\end{gathered}
	\tag{2.13}\label{eq:2.13}
\end{equation*}
We call $\mathcal D(e)$ the \textit{spectral deficit} of the volumetric strain field.

In Fourier space,
$\mathcal D(e)=\sum_k(12-\ell(k))|\widehat e(k)|^2$.
It measures the shortfall in $\|De\|^2$ relative to a checkerboard of the same norm.

For $\delta=-\eta$ and $0<\eta<2\mu$, the effective stiffness satisfies

\begin{equation*}
	\begin{gathered}
		\frac{1}{r_{-\eta}(k)}
		\geq
		C_0-\kappa_*\bigl[12-\ell(k)\bigr],
		\qquad k\ne0,
		\\[4pt]
		\kappa_*=\frac{\eta}{12\rho},
		\qquad
		\rho=1-\frac{\eta}{2\mu}>0.
	\end{gathered}
	\tag{2.14}\label{eq:2.14}
\end{equation*}
Here $\rho$ is dimensionless, and $\kappa_*$ has units of energy. A detailed proof of~\eqref{eq:2.14} using the Schur complement of a block of the elastic stiffness matrix is given in Appendix~\ref{sec:B}.

Multiplying~\eqref{eq:2.14} by $|\widehat e(k)|^2$ and summing over all nonzero wave vectors gives
\[
 \langle e,R_{-\eta}^{-1}e\rangle=\sum_{k\ne0}
 \frac{|\widehat e(k)|^2}{r_{-\eta}(k)}
 \geq C_0\|e\|^2-\kappa_*\mathcal D(e).
\]

At fixed strain norm, the quadratic elastic term can fall below its checkerboard value by at most $\kappa_*\mathcal D(e)/2$. The electronic penalty follows from concavity.

Define the linear operator $Q_+$ by assigning to each bond the sum of the field values at its endpoints,
$(Q_+e)_{(x,i)}=e_x+e_{x+\mathbf e_i}.$
For any two neighboring cells $x$ and $y$, we have
$(e_x-e_y)^2+(e_x+e_y)^2=2(e_x^2+e_y^2).$
Each cell meets six bonds, counted with multiplicity. Summing gives
$\|De\|^2+\|Q_+e\|^2=12\|e\|^2.$
We call a bond joining two atoms of the same species a \emph{defective bond} and denote the number of such bonds by $B_{\mathrm{bad}}(\sigma)$,
\[
B_{\mathrm{bad}}(\sigma)
=
\#\left\{
(x,i)\in\mathcal B_L
\;\middle|\;
\sigma_x=\sigma_{x+\mathbf e_i}
\right\},
\]
where $\#$ denotes the cardinality of a set.

For the chemical variables $\sigma_x=\pm1$, the square $(\sigma_x+\sigma_{x+\mathbf e_i})^2$ equals four for atoms of the same species and zero for atoms of different species. Thus,
\begin{equation*}
\mathcal D(e)=\|Q_+e\|^2,\qquad \|Q_+\|\leq\sqrt{12},
\qquad \|Q_+\sigma\|^2=4B_{\mathrm{bad}}(\sigma).
	\tag{2.15}\label{eq:2.15}
\end{equation*}

In particular $\Bbad(\chi)=0$.

\Needspace{8\baselineskip}
\begin{lemma}[Energy comparison with the checkerboard configuration]
	\label{lemma:2.3}

For every chemical configuration $\sigma\in\Sigma_{L,0}$ and every nonzero field $e\in\mathcal E_0$, let $S=\|e\|/\sqrt N$. Then
	\begin{equation*}
		\begin{aligned}
			H_\sigma(e)-Nf_\chi(S)
			\geq{}&
			\frac{1}{2}
			\left[
			\frac{g^2}{\sqrt{t^2+4g^2S^2}}
			-\kappa_*
			\right]\|Q_+e\|^2
			\\
			&+
			\frac{a}{2S}\|e-S\sigma\|^2.
		\end{aligned}
		\tag{2.16}\label{eq:2.16}
	\end{equation*}

\end{lemma}

\nopagebreak[4]
\begin{proof}

For $z\geq0$, let $F(z)=\sqrt{t^2+g^2z}$. Its first two derivatives are
	\[
	F'(z)=\frac{g^2}{2\sqrt{t^2+g^2z}},
	\qquad
	F''(z)=
	-\frac{g^4}{4(t^2+g^2z)^{3/2}}\leq0.
	\]
Thus $F(z)$ is concave, and its graph lies at or below the tangent line at any $z_0\geq0$,
	\[
	F(z)\leq F(z_0)+F'(z_0)(z-z_0).
	\]

For the checkerboard field, the squared strain difference across each bond is $4S^2$. We therefore take $z_0=4S^2$ as the point of tangency. Setting $z=(De)_b^2$, summing over all $3N$ bonds, and using
\[
 \sum_{b\in\mathcal B_L}\bigl((De)_b^2-4S^2\bigr)
 =\|De\|^2-12NS^2=-\mathcal D(e),
\]
we obtain
	\begin{equation*}
\sum_{b\in\mathcal B_L}\sqrt{t^2+g^2(De)_b^2}
\leq 3N\sqrt{t^2+4g^2S^2}
-\frac{g^2\mathcal D(e)}{2\sqrt{t^2+4g^2S^2}}.
		\tag{2.17}\label{eq:2.17}
	\end{equation*}

Expanding $\|e-S\sigma\|^2$ and using $\|\sigma\|^2=N$ and $\|e\|^2=NS^2$ gives the identity
	\begin{equation*}
		a\bigl(NS-\langle\sigma,e\rangle\bigr)
		=
		\frac{a}{2S}\|e-S\sigma\|^2.
		\tag{2.18}\label{eq:2.18}
	\end{equation*}

Substituting~\eqref{eq:2.17}, \eqref{eq:2.18}, and the bound
$\langle e,R_{-\eta}^{-1}e\rangle\ge NC_0S^2-\kappa_*\mathcal D(e)$
from~\eqref{eq:2.14} into~\eqref{eq:1.20} and using~\eqref{eq:2.7} and~\eqref{eq:2.15} yields~\eqref{eq:2.16}.

\end{proof}

The coefficient of $\|Q_+e\|^2$ in~\eqref{eq:2.16} accounts for the increase in electronic energy and the possible decrease in elastic energy. The second term vanishes only when $e=S\sigma$. Both terms are needed to bound the defect energy because the two fields are generally no longer proportional after relaxation.

\subsection{Sufficient conditions for excluding or selecting checkerboard order}
\label{sec:2.4}

Define
\begin{equation*}
\lambda_g=\frac{12g^2}{t},\qquad
W(g)=\min\left(C_1,\frac{2\eta}{3}\right)-\lambda_g,\qquad
\gamma_*(g)=\frac{g^2}{\sqrt{t^2+4g^2S_{\max}^2}}-\kappa_*.
	\tag{2.19}\label{eq:2.19}
\end{equation*}

All three quantities have units of energy. At mechanical minima, $\gamma_*$ bounds the bracket in~\eqref{eq:2.16} from below by Lemma~\ref{lemma:2.2}.

\Needspace{9\baselineskip}
\begin{theorem}[Exclusion and selection of checkerboard order]
	\label{theorem:1}

Suppose that the assumptions of Sect.~\ref{sec:1} hold, with $\delta=-\eta$ and $0<\eta<2\mu$. The following statements hold on every periodic cubic lattice with an even number of cells $L\geq2$ along each coordinate axis.

	\begin{enumerate}[label=(\roman*),leftmargin=2em]

		\item
If $W(g)>0$, neither of the checkerboard configurations $\chi$ and $-\chi$ is a chemical ground state of the crystal. After full mechanical relaxation, the excess energy of the checkerboard configuration above the ground-state energy satisfies
		\begin{equation*}
			\begin{gathered}
				E_{\min}(\pm\chi)-E_{\mathrm{gs}}
				\geq N\Delta_{\mathrm{weak}}>0,
				\\[4pt]
				\Delta_{\mathrm{weak}}
				=
				\frac{a^2}{2}
				\left(
				\frac{1}{C_1}
				-
				\frac{1}{C_0-\lambda_g}
				\right).
			\end{gathered}
			\tag{2.20}\label{eq:2.20}
		\end{equation*}

		\item
If $g>0$ and $\gamma_*(g)>0$, the only chemical ground states of the crystal are the two checkerboard configurations
		\[
		\sigma=\chi,
		\qquad
		\sigma=-\chi.
		\]
The corresponding equilibrium volumetric strain fields are
		\[
		e=S_*\chi,
		\qquad
		e=-S_*\chi,
		\]
where $S_*$ is determined by~\eqref{eq:2.8}. The equilibrium displacement fields are given by~\eqref{eq:1.19}, and the ground-state energy is
		\[
		E_{\mathrm{gs}}=Nf_*.
		\]

	\end{enumerate}

Both sufficient conditions and the bound on the energy difference per cell are independent of the size of the periodic system.

\end{theorem}

\nopagebreak[4]
\begin{proof}

\textit{(i)} For the concave function $F$ in the proof of Lemma~\ref{lemma:2.3}, the tangent bound at $z_0=0$ gives, for any $r\in\mathbb R$ and $t>0$,
$\sqrt{t^2+g^2r^2}\leq t+g^2r^2/(2t)$.
Summing over all bonds and substituting into~\eqref{eq:1.20} yields
	\begin{equation*}
		\begin{gathered}
			H_\sigma(e)
			\geq
			\frac{a^2N}{2B}
			-3Nt
			+\frac{1}{2}\langle e,A_ge\rangle
			-a\langle\sigma,e\rangle,
			\\[4pt]
			A_g
			=
			R_{-\eta}^{-1}
			-\frac{g^2}{t}D^*D
			\succeq
			(C_1-\lambda_g)I.
		\end{gathered}
		\tag{2.21}\label{eq:2.21}
	\end{equation*}
The operator bound follows from~\eqref{eq:2.1} and $D^*D\preceq12I$.

The condition $W(g)>0$ implies both inequalities
$\lambda_g<C_1$ and $\lambda_g<2\eta/3$.
The first ensures that $A_g$ is positive definite on $\mathcal E_0$. Thus the right-hand side of~\eqref{eq:2.21} attains its minimum over all admissible volumetric strain fields at $e=aA_g^{-1}\sigma.$ It follows that
	\[
	E_{\min}(\sigma)
	\geq
	\frac{a^2N}{2B}
	-3Nt
	-\frac{a^2}{2}
	\langle\sigma,A_g^{-1}\sigma\rangle.
	\]

For the checkerboard field,
$R_{-\eta}^{-1}\chi=C_0\chi$ and $D^*D\chi=12\chi$.
Hence,
	\[
	A_g\chi=(C_0-\lambda_g)\chi,
	\qquad
	A_g^{-1}\chi
	=
	\frac{1}{C_0-\lambda_g}\chi.
	\]
The energy of either checkerboard configuration after full mechanical relaxation therefore satisfies the lower bound
	\begin{equation*}
		\frac{E_{\min}(\pm\chi)}{N}
		\geq
		\frac{a^2}{2B}
		-3t
		-\frac{a^2}{2(C_0-\lambda_g)}.
		\tag{2.22}\label{eq:2.22}
	\end{equation*}

For an upper bound, take alternating layers $\zeta_1(x)=(-1)^{x_1}$ and their equilibrium field at $g=0$, $e_{\mathrm{ax}}=(a/C_1)\zeta_1$.

The strain difference has magnitude $2a/C_1$ on the $N$ bonds along the first axis and vanishes on the other $2N$ bonds.

Substitution into~\eqref{eq:1.20} gives
	\begin{equation*}
		\begin{aligned}
			\frac{H_{\zeta_1}(e_{\mathrm{ax}})}{N}
			={}&
			\frac{a^2}{2B}
			-\frac{a^2}{2C_1}
			-2t
			-\sqrt{t^2+\frac{4g^2a^2}{C_1^2}}
			\\
			\leq{}&
			\frac{a^2}{2B}
			-3t
			-\frac{a^2}{2C_1}.
		\end{aligned}
		\tag{2.23}\label{eq:2.23}
	\end{equation*}

The admissible pair $(\zeta_1,e_{\mathrm{ax}})$ gives
$E_{\mathrm{gs}}\leq E_{\min}(\zeta_1)\leq H_{\zeta_1}(e_{\mathrm{ax}})$.
Comparing~\eqref{eq:2.22} and~\eqref{eq:2.23} yields~\eqref{eq:2.20}, with $\Delta_{\mathrm{weak}}>0$ because
$C_0-\lambda_g>C_0-2\eta/3=C_1$.

\textit{(ii)} Consider any pair $(\sigma,e)$ that globally minimizes the total energy functional. By Lemma~\ref{lemma:2.2}, the corresponding equilibrium volumetric strain field satisfies
$0<S=\|e\|/\sqrt N\leq S_{\max}$.
Since the function $g^2/\sqrt{t^2+4g^2S^2}$ for $g>0$ decreases with increasing $S$, the coefficient in square brackets in~\eqref{eq:2.16} is bounded below by $\gamma_*(g)>0$.

Lemma~\ref{lemma:2.3} now gives
	\begin{equation*}
H_\sigma(e)\geq Nf_\chi(S)
+\frac{\gamma_*(g)}{2}\mathcal D(e)
+\frac{a}{2S}\|e-S\sigma\|^2\geq Nf_*.
		\tag{2.24}\label{eq:2.24}
	\end{equation*}
For the admissible pair $(\chi,S_*\chi)$, the definition of $f_\chi(S)$ gives
$H_\chi(S_*\chi)=Nf_\chi(S_*)=Nf_*.$
Thus $E_{\mathrm{gs}}=Nf_*.$

At equality, $\mathcal D(e)=0$, $\|e-S\sigma\|=0$ and $f_\chi(S)=f_*$. By~\eqref{eq:2.13} and Lemma~\ref{lemma:2.1} this forces $e=c\chi=S\sigma$ and $|c|=S=S_*$. The only pairs are $(\chi,S_*\chi)$ and $(-\chi,-S_*\chi)$, with displacements fixed by~\eqref{eq:1.19}.

\end{proof}

The weak-coupling condition $W(g)>0$ is equivalent to
\[
g<
\sqrt{
	\frac{t}{12}
	\min\left(C_1,\frac{2\eta}{3}\right)
}.
\]
This criterion excludes the checkerboards without identifying the minimizing configuration.

Substituting $S_{\max}$ from~\eqref{eq:2.10} into the definition of $\gamma_*(g)$, we can write the first term for $g>0$ as
\begin{equation*}
	\frac{g^2}
	{\sqrt{
			t^2+4g^2\left(\dfrac{a+6g}{C_1}\right)^2
	}}
	=
	\left[
	\frac{t^2}{g^4}
	+
	\frac{4}{C_1^2}
	\left(\frac{a}{g}+6\right)^2
	\right]^{-1/2}.
	\tag{2.25}\label{eq:2.25}
\end{equation*}
As $g$ increases, this quantity increases strictly from zero to the limiting value $C_1/12$. Thus $\gamma_*(0)=-\kappa_*<0,$ and as $g\to+\infty$ we have
\[
\lim_{g\to+\infty}\gamma_*(g)
=
\frac{C_1}{12}-\kappa_*
=
\frac{1}{12}
\left(
C_1-\frac{\eta}{\rho}
\right).
\]

Thus $\gamma_*(g)>0$ for some $g$ if and only if $\eta/\rho<C_1$, where $\rho=1-\eta/(2\mu)$.
Under this condition, there is a unique positive $g$ at which $\gamma_*(g)=0$, and checkerboard order is guaranteed at all larger coupling strengths.

To test $\gamma_*(g)>0$ in practice, it is convenient to eliminate the square root. Both quantities being compared are nonnegative, so squaring gives the equivalent inequality
\begin{equation*}
	g^4>
	\kappa_*^2
	\left[
	t^2+\frac{4g^2(a+6g)^2}{C_1^2}
	\right].
	\tag{2.26}\label{eq:2.26}
\end{equation*}
For rational model parameters, one can check~\eqref{eq:2.26} in exact rational arithmetic, avoiding roundoff in the evaluation of the square root.

The conditions $W(g)>0$ and $\gamma_*(g)>0$ are sufficient. The equalities
$W(g)=0$ and $\gamma_*(g)=0$
mark the limits of applicability of the analytical bounds. The chemical ground state may change at other values of the electron--strain coupling strength.

\subsection{Energies of chemical defects and antiphase domains}\label{sec:2.5}

We seek a lower bound on the root-mean-square volumetric strain $S_\sigma=\|e_\sigma\|/\sqrt N$ at any mechanical minimum. Equation~\eqref{eq:2.12} gives
\begin{equation*}
a\sigma=A(e_\sigma)e_\sigma,\qquad
A(e)=R_{-\eta}^{-1}-g^2D^*\operatorname{diag}\left[(t^2+g^2(De)_b^2)^{-1/2}\right]D.
\tag{2.27}\label{eq:2.27}
\end{equation*}
The secant operator in this stationarity equation differs from the Hessian. Its norm is at most \(C_0+12g^2/t\), so
\begin{equation*}
S_{\min}:=\frac{a}{C_0+12g^2/t}
\le S_\sigma\le S_{\max}.
\tag{2.28}\label{eq:2.28}
\end{equation*}
If \(\lambda=C_1-\lambda_g=C_1-12g^2/t>0\), then
\(0\prec\lambda I\preceq A(e)\preceq C_0I\),
and we can strengthen the lower bound to \(S_\sigma\ge a/C_0\).

\Needspace{12\baselineskip}
\begin{theorem}[Lower bound on the defect energy]\label{theorem:2}
Assume \(\gamma_*>0\). Use \(S_{\min}\) from~\eqref{eq:2.28}, or replace it by \(a/C_0\) when \(\lambda>0\). Then for every \(\sigma\in\Sigma_{L,0}\),
\begin{equation*}
\boxed{E_{\min}(\sigma)-Nf_*\ge\tau_E B_{\mathrm{bad}}(\sigma),
\qquad
\tau_E=\frac{2a\gamma_*S_{\min}^2}
{a+12\gamma_*S_{\min}}>0.}
\tag{2.29}\label{eq:2.29}
\end{equation*}
The constant is independent of the lattice period and of the positions and number of defects.
\end{theorem}

\nopagebreak[4]
\begin{proof}
For any minimizing field, set \(S=S_\sigma\), \(X=\norm{Q_+e_\sigma}\), and \(Y=\norm{e_\sigma-S\sigma}\).
By~\eqref{eq:2.15} and the triangle inequality,
\begin{equation*}
2S\sqrt{B_{\mathrm{bad}}}
=\norm{Q_+(S\sigma)}
\le X+\sqrt{12}\,Y.
\tag{2.30}\label{eq:2.30}
\end{equation*}
The weighted Cauchy--Schwarz inequality gives
\begin{equation*}
(X+\sqrt{12}\,Y)^2
\le
\left(\gamma_*X^2+\frac aS Y^2\right)
\left(\frac1{\gamma_*}+\frac{12S}a\right).
\tag{2.31}\label{eq:2.31}
\end{equation*}
Consequently,
\begin{equation*}
\frac{\gamma_*}{2}X^2+\frac{a}{2S}Y^2
\ge\frac{2a\gamma_*S^2}{a+12\gamma_*S}B_{\mathrm{bad}}.
\tag{2.32}\label{eq:2.32}
\end{equation*}
For $S>0$ the coefficient increases strictly, with derivative
\(4a\gamma_*S(a+6\gamma_*S)/(a+12\gamma_*S)^2>0\).
We may therefore replace \(S\) by its lower bound \(S_{\min}\).
Applying~\eqref{eq:2.16} and \(f_\chi(S)\ge f_*\) yields~\eqref{eq:2.29}.
\end{proof}

This lower bound per defective bond has units of energy. Different parts of a boundary interact through the strain field, so $\tau_E$ need not equal the cost of any one bond.

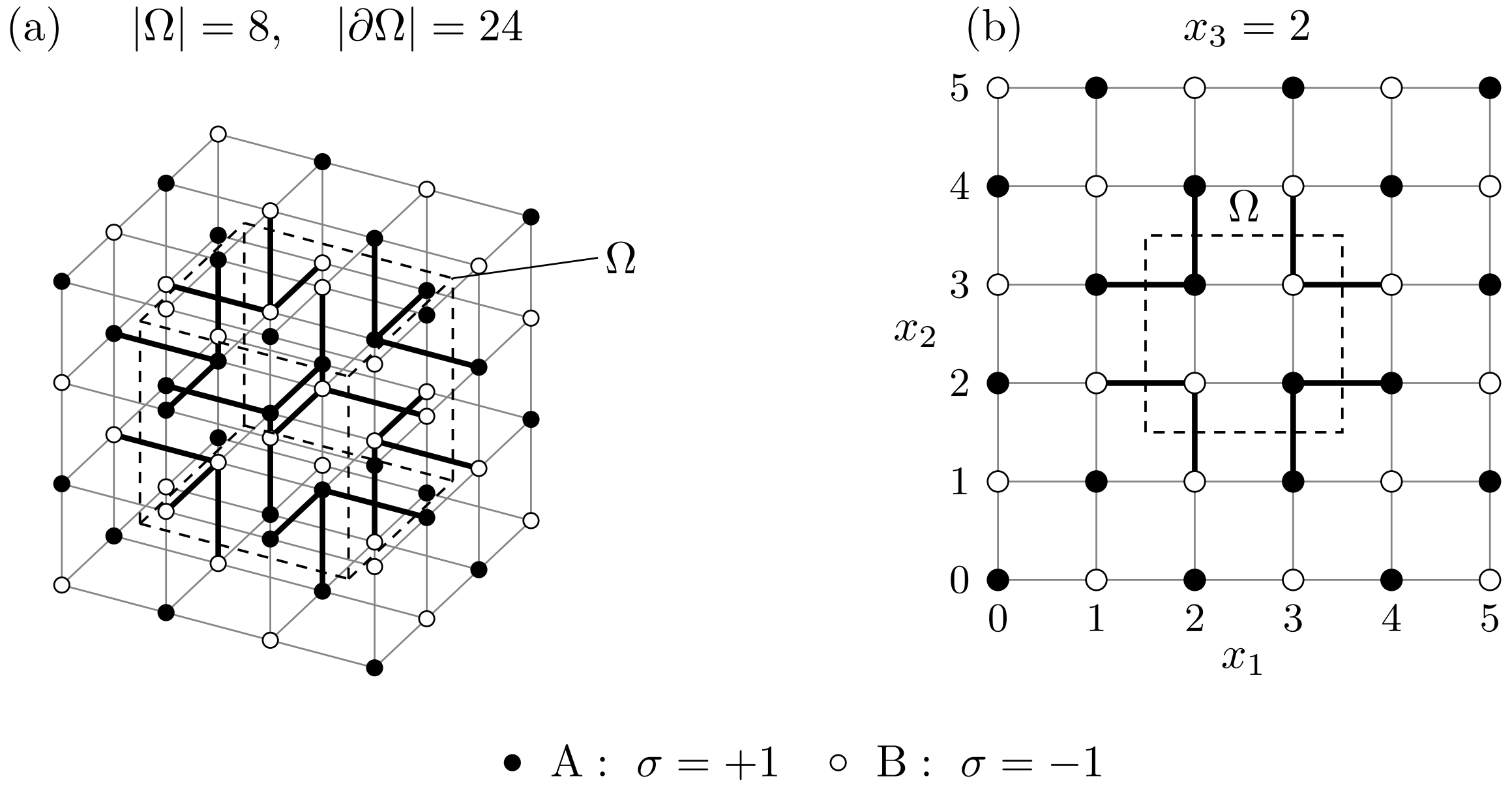
\begin{figure}[!htbp]
\centering
\begingroup
\ArticleSchematicStyles
\resizebox{0.90\linewidth}{!}{%
\begin{tikzpicture}[x=1cm,y=1cm]
\draw[bond] (0.22400,0.14000) -- (1.04000,-0.07600);
\draw[bond] (0.22400,0.14000) -- (0.63200,0.52400);
\draw[bond] (0.22400,0.14000) -- (0.22400,0.93200);
\draw[bond] (0.22400,0.93200) -- (1.04000,0.71600);
\draw[bond] (0.22400,0.93200) -- (0.63200,1.31600);
\draw[bond] (0.22400,0.93200) -- (0.22400,1.72400);
\draw[bond] (0.22400,1.72400) -- (1.04000,1.50800);
\draw[bond] (0.22400,1.72400) -- (0.63200,2.10800);
\draw[bond] (0.22400,1.72400) -- (0.22400,2.51600);
\draw[bond] (0.22400,2.51600) -- (1.04000,2.30000);
\draw[bond] (0.22400,2.51600) -- (0.63200,2.90000);
\draw[bond] (0.63200,0.52400) -- (1.44800,0.30800);
\draw[bond] (0.63200,0.52400) -- (1.04000,0.90800);
\draw[bond] (0.63200,0.52400) -- (0.63200,1.31600);
\draw[bond] (0.63200,1.31600) -- (1.04000,1.70000);
\draw[bond] (0.63200,1.31600) -- (0.63200,2.10800);
\draw[bond] (0.63200,2.10800) -- (1.04000,2.49200);
\draw[bond] (0.63200,2.10800) -- (0.63200,2.90000);
\draw[bond] (0.63200,2.90000) -- (1.44800,2.68400);
\draw[bond] (0.63200,2.90000) -- (1.04000,3.28400);
\draw[bond] (1.04000,0.90800) -- (1.85600,0.69200);
\draw[bond] (1.04000,0.90800) -- (1.44800,1.29200);
\draw[bond] (1.04000,0.90800) -- (1.04000,1.70000);
\draw[bond] (1.04000,1.70000) -- (1.44800,2.08400);
\draw[bond] (1.04000,1.70000) -- (1.04000,2.49200);
\draw[bond] (1.04000,2.49200) -- (1.44800,2.87600);
\draw[bond] (1.04000,2.49200) -- (1.04000,3.28400);
\draw[bond] (1.04000,3.28400) -- (1.85600,3.06800);
\draw[bond] (1.04000,3.28400) -- (1.44800,3.66800);
\draw[bond] (1.44800,1.29200) -- (2.26400,1.07600);
\draw[bond] (1.44800,1.29200) -- (1.44800,2.08400);
\draw[bond] (1.44800,2.08400) -- (2.26400,1.86800);
\draw[bond] (1.44800,2.08400) -- (1.44800,2.87600);
\draw[bond] (1.44800,2.87600) -- (2.26400,2.66000);
\draw[bond] (1.44800,2.87600) -- (1.44800,3.66800);
\draw[bond] (1.44800,3.66800) -- (2.26400,3.45200);
\draw[bond] (1.04000,-0.07600) -- (1.85600,-0.29200);
\draw[bond] (1.04000,-0.07600) -- (1.44800,0.30800);
\draw[bond] (1.04000,-0.07600) -- (1.04000,0.71600);
\draw[bond] (1.04000,0.71600) -- (1.85600,0.50000);
\draw[bond] (1.04000,0.71600) -- (1.04000,1.50800);
\draw[bond] (1.04000,1.50800) -- (1.85600,1.29200);
\draw[bond] (1.04000,1.50800) -- (1.04000,2.30000);
\draw[bond] (1.04000,2.30000) -- (1.85600,2.08400);
\draw[bond] (1.04000,2.30000) -- (1.44800,2.68400);
\draw[bond] (1.44800,0.30800) -- (2.26400,0.09200);
\draw[bond] (1.44800,0.30800) -- (1.85600,0.69200);
\draw[bond] (1.44800,1.10000) -- (2.26400,0.88400);
\draw[bond] (1.44800,1.10000) -- (1.85600,1.48400);
\draw[bond] (1.44800,1.10000) -- (1.44800,1.89200);
\draw[bond] (1.44800,1.89200) -- (2.26400,1.67600);
\draw[bond] (1.44800,1.89200) -- (1.85600,2.27600);
\draw[bond] (1.44800,2.68400) -- (2.26400,2.46800);
\draw[bond] (1.44800,2.68400) -- (1.85600,3.06800);
\draw[bond] (1.85600,0.69200) -- (2.67200,0.47600);
\draw[bond] (1.85600,0.69200) -- (2.26400,1.07600);
\draw[bond] (1.85600,1.48400) -- (2.67200,1.26800);
\draw[bond] (1.85600,1.48400) -- (1.85600,2.27600);
\draw[bond] (1.85600,2.27600) -- (2.67200,2.06000);
\draw[bond] (1.85600,3.06800) -- (2.67200,2.85200);
\draw[bond] (1.85600,3.06800) -- (2.26400,3.45200);
\draw[bond] (2.26400,1.07600) -- (3.08000,0.86000);
\draw[bond] (2.26400,1.07600) -- (2.26400,1.86800);
\draw[bond] (2.26400,1.86800) -- (3.08000,1.65200);
\draw[bond] (2.26400,1.86800) -- (2.26400,2.66000);
\draw[bond] (2.26400,2.66000) -- (3.08000,2.44400);
\draw[bond] (2.26400,2.66000) -- (2.26400,3.45200);
\draw[bond] (2.26400,3.45200) -- (3.08000,3.23600);
\draw[bond] (1.85600,-0.29200) -- (2.67200,-0.50800);
\draw[bond] (1.85600,-0.29200) -- (2.26400,0.09200);
\draw[bond] (1.85600,-0.29200) -- (1.85600,0.50000);
\draw[bond] (1.85600,0.50000) -- (2.67200,0.28400);
\draw[bond] (1.85600,0.50000) -- (1.85600,1.29200);
\draw[bond] (1.85600,1.29200) -- (2.67200,1.07600);
\draw[bond] (1.85600,1.29200) -- (1.85600,2.08400);
\draw[bond] (1.85600,2.08400) -- (2.67200,1.86800);
\draw[bond] (1.85600,2.08400) -- (2.26400,2.46800);
\draw[bond] (2.26400,0.09200) -- (3.08000,-0.12400);
\draw[bond] (2.26400,0.09200) -- (2.67200,0.47600);
\draw[bond] (2.26400,0.88400) -- (2.67200,1.26800);
\draw[bond] (2.26400,0.88400) -- (2.26400,1.67600);
\draw[bond] (2.26400,1.67600) -- (2.67200,2.06000);
\draw[bond] (2.26400,2.46800) -- (3.08000,2.25200);
\draw[bond] (2.26400,2.46800) -- (2.67200,2.85200);
\draw[bond] (2.67200,0.47600) -- (3.48800,0.26000);
\draw[bond] (2.67200,0.47600) -- (3.08000,0.86000);
\draw[bond] (2.67200,1.26800) -- (2.67200,2.06000);
\draw[bond] (2.67200,2.85200) -- (3.48800,2.63600);
\draw[bond] (2.67200,2.85200) -- (3.08000,3.23600);
\draw[bond] (3.08000,0.86000) -- (3.89600,0.64400);
\draw[bond] (3.08000,0.86000) -- (3.08000,1.65200);
\draw[bond] (3.08000,1.65200) -- (3.89600,1.43600);
\draw[bond] (3.08000,1.65200) -- (3.08000,2.44400);
\draw[bond] (3.08000,2.44400) -- (3.89600,2.22800);
\draw[bond] (3.08000,2.44400) -- (3.08000,3.23600);
\draw[bond] (3.08000,3.23600) -- (3.89600,3.02000);
\draw[bond] (2.67200,-0.50800) -- (3.08000,-0.12400);
\draw[bond] (2.67200,-0.50800) -- (2.67200,0.28400);
\draw[bond] (2.67200,0.28400) -- (3.08000,0.66800);
\draw[bond] (2.67200,0.28400) -- (2.67200,1.07600);
\draw[bond] (2.67200,1.07600) -- (3.08000,1.46000);
\draw[bond] (2.67200,1.07600) -- (2.67200,1.86800);
\draw[bond] (2.67200,1.86800) -- (3.08000,2.25200);
\draw[bond] (3.08000,-0.12400) -- (3.48800,0.26000);
\draw[bond] (3.08000,-0.12400) -- (3.08000,0.66800);
\draw[bond] (3.08000,0.66800) -- (3.48800,1.05200);
\draw[bond] (3.08000,0.66800) -- (3.08000,1.46000);
\draw[bond] (3.08000,1.46000) -- (3.48800,1.84400);
\draw[bond] (3.08000,1.46000) -- (3.08000,2.25200);
\draw[bond] (3.08000,2.25200) -- (3.48800,2.63600);
\draw[bond] (3.48800,0.26000) -- (3.89600,0.64400);
\draw[bond] (3.48800,0.26000) -- (3.48800,1.05200);
\draw[bond] (3.48800,1.05200) -- (3.89600,1.43600);
\draw[bond] (3.48800,1.05200) -- (3.48800,1.84400);
\draw[bond] (3.48800,1.84400) -- (3.89600,2.22800);
\draw[bond] (3.48800,1.84400) -- (3.48800,2.63600);
\draw[bond] (3.48800,2.63600) -- (3.89600,3.02000);
\draw[bond] (3.89600,0.64400) -- (3.89600,1.43600);
\draw[bond] (3.89600,1.43600) -- (3.89600,2.22800);
\draw[bond] (3.89600,2.22800) -- (3.89600,3.02000);
\draw[badbond] (0.63200,1.31600) -- (1.44800,1.10000);
\draw[badbond] (0.63200,2.10800) -- (1.44800,1.89200);
\draw[badbond] (1.04000,1.70000) -- (1.85600,1.48400);
\draw[badbond] (1.04000,2.49200) -- (1.85600,2.27600);
\draw[badbond] (1.04000,0.71600) -- (1.44800,1.10000);
\draw[badbond] (1.04000,1.50800) -- (1.44800,1.89200);
\draw[badbond] (1.44800,0.30800) -- (1.44800,1.10000);
\draw[badbond] (1.44800,1.89200) -- (1.44800,2.68400);
\draw[badbond] (1.85600,0.69200) -- (1.85600,1.48400);
\draw[badbond] (1.85600,1.48400) -- (2.26400,1.86800);
\draw[badbond] (1.85600,2.27600) -- (2.26400,2.66000);
\draw[badbond] (1.85600,2.27600) -- (1.85600,3.06800);
\draw[badbond] (1.85600,0.50000) -- (2.26400,0.88400);
\draw[badbond] (1.85600,1.29200) -- (2.26400,1.67600);
\draw[badbond] (2.26400,0.09200) -- (2.26400,0.88400);
\draw[badbond] (2.26400,0.88400) -- (3.08000,0.66800);
\draw[badbond] (2.26400,1.67600) -- (3.08000,1.46000);
\draw[badbond] (2.26400,1.67600) -- (2.26400,2.46800);
\draw[badbond] (2.67200,0.47600) -- (2.67200,1.26800);
\draw[badbond] (2.67200,1.26800) -- (3.48800,1.05200);
\draw[badbond] (2.67200,1.26800) -- (3.08000,1.65200);
\draw[badbond] (2.67200,2.06000) -- (3.48800,1.84400);
\draw[badbond] (2.67200,2.06000) -- (3.08000,2.44400);
\draw[badbond] (2.67200,2.06000) -- (2.67200,2.85200);
\node[atomB] at (0.22400,0.14000) {};
\node[atomA] at (0.22400,0.93200) {};
\node[atomA] at (0.63200,0.52400) {};
\node[atomA] at (1.04000,-0.07600) {};
\node[atomB] at (0.22400,1.72400) {};
\node[atomB] at (0.63200,1.31600) {};
\node[atomB] at (1.04000,0.90800) {};
\node[atomB] at (1.04000,0.71600) {};
\node[atomB] at (1.44800,0.30800) {};
\node[atomB] at (1.85600,-0.29200) {};
\node[atomA] at (0.22400,2.51600) {};
\node[atomA] at (0.63200,2.10800) {};
\node[atomA] at (1.04000,1.70000) {};
\node[atomA] at (1.44800,1.29200) {};
\node[atomA] at (1.04000,1.50800) {};
\node[atomB] at (1.44800,1.10000) {};
\node[atomA] at (1.85600,0.69200) {};
\node[atomA] at (1.85600,0.50000) {};
\node[atomA] at (2.26400,0.09200) {};
\node[atomA] at (2.67200,-0.50800) {};
\node[atomB] at (0.63200,2.90000) {};
\node[atomB] at (1.04000,2.49200) {};
\node[atomB] at (1.44800,2.08400) {};
\node[atomB] at (1.04000,2.30000) {};
\node[atomA] at (1.44800,1.89200) {};
\node[atomA] at (1.85600,1.48400) {};
\node[atomB] at (2.26400,1.07600) {};
\node[atomB] at (1.85600,1.29200) {};
\node[atomA] at (2.26400,0.88400) {};
\node[atomB] at (2.67200,0.47600) {};
\node[atomB] at (2.67200,0.28400) {};
\node[atomB] at (3.08000,-0.12400) {};
\node[atomA] at (1.04000,3.28400) {};
\node[atomA] at (1.44800,2.87600) {};
\node[atomA] at (1.44800,2.68400) {};
\node[atomB] at (1.85600,2.27600) {};
\node[atomA] at (2.26400,1.86800) {};
\node[atomA] at (1.85600,2.08400) {};
\node[atomB] at (2.26400,1.67600) {};
\node[atomB] at (2.67200,1.26800) {};
\node[atomA] at (3.08000,0.86000) {};
\node[atomA] at (2.67200,1.07600) {};
\node[atomA] at (3.08000,0.66800) {};
\node[atomA] at (3.48800,0.26000) {};
\node[atomB] at (1.44800,3.66800) {};
\node[atomB] at (1.85600,3.06800) {};
\node[atomB] at (2.26400,2.66000) {};
\node[atomB] at (2.26400,2.46800) {};
\node[atomA] at (2.67200,2.06000) {};
\node[atomB] at (3.08000,1.65200) {};
\node[atomB] at (2.67200,1.86800) {};
\node[atomB] at (3.08000,1.46000) {};
\node[atomB] at (3.48800,1.05200) {};
\node[atomB] at (3.89600,0.64400) {};
\node[atomA] at (2.26400,3.45200) {};
\node[atomA] at (2.67200,2.85200) {};
\node[atomA] at (3.08000,2.44400) {};
\node[atomA] at (3.08000,2.25200) {};
\node[atomA] at (3.48800,1.84400) {};
\node[atomA] at (3.89600,1.43600) {};
\node[atomB] at (3.08000,3.23600) {};
\node[atomB] at (3.48800,2.63600) {};
\node[atomB] at (3.89600,2.22800) {};
\node[atomA] at (3.89600,3.02000) {};
\draw[boundary] (0.83600,0.62000) -- (2.46800,0.18800);
\draw[boundary] (0.83600,0.62000) -- (1.65200,1.38800);
\draw[boundary] (0.83600,0.62000) -- (0.83600,2.20400);
\draw[boundary] (0.83600,2.20400) -- (2.46800,1.77200);
\draw[boundary] (0.83600,2.20400) -- (1.65200,2.97200);
\draw[boundary] (1.65200,1.38800) -- (3.28400,0.95600);
\draw[boundary] (1.65200,1.38800) -- (1.65200,2.97200);
\draw[boundary] (1.65200,2.97200) -- (3.28400,2.54000);
\draw[boundary] (2.46800,0.18800) -- (3.28400,0.95600);
\draw[boundary] (2.46800,0.18800) -- (2.46800,1.77200);
\draw[boundary] (2.46800,1.77200) -- (3.28400,2.54000);
\draw[boundary] (3.28400,0.95600) -- (3.28400,2.54000);
\draw[black,line width=.4pt] (3.28400,2.54000) -- (4.42000,2.70000);
\node[] at (4.60000,2.70000) {$\Omega$};
\node[anchor=west] at (-0.35000,4.49) {(a)};
\node[] at (2.30000,4.49) {$|\Omega|=8,\quad |\partial\Omega|=24$};
\begin{scope}[shift={(7.55,.18)},x=.77cm,y=.77cm]
\draw[bond] (0.00000,0.00000) -- (1.00000,0.00000);
\draw[bond] (0.00000,0.00000) -- (0.00000,1.00000);
\draw[bond] (0.00000,1.00000) -- (1.00000,1.00000);
\draw[bond] (0.00000,1.00000) -- (0.00000,2.00000);
\draw[bond] (0.00000,2.00000) -- (1.00000,2.00000);
\draw[bond] (0.00000,2.00000) -- (0.00000,3.00000);
\draw[bond] (0.00000,3.00000) -- (1.00000,3.00000);
\draw[bond] (0.00000,3.00000) -- (0.00000,4.00000);
\draw[bond] (0.00000,4.00000) -- (1.00000,4.00000);
\draw[bond] (0.00000,4.00000) -- (0.00000,5.00000);
\draw[bond] (0.00000,5.00000) -- (1.00000,5.00000);
\draw[bond] (1.00000,0.00000) -- (2.00000,0.00000);
\draw[bond] (1.00000,0.00000) -- (1.00000,1.00000);
\draw[bond] (1.00000,1.00000) -- (2.00000,1.00000);
\draw[bond] (1.00000,1.00000) -- (1.00000,2.00000);
\draw[badbond] (1.00000,2.00000) -- (2.00000,2.00000);
\draw[bond] (1.00000,2.00000) -- (1.00000,3.00000);
\draw[badbond] (1.00000,3.00000) -- (2.00000,3.00000);
\draw[bond] (1.00000,3.00000) -- (1.00000,4.00000);
\draw[bond] (1.00000,4.00000) -- (2.00000,4.00000);
\draw[bond] (1.00000,4.00000) -- (1.00000,5.00000);
\draw[bond] (1.00000,5.00000) -- (2.00000,5.00000);
\draw[bond] (2.00000,0.00000) -- (3.00000,0.00000);
\draw[bond] (2.00000,0.00000) -- (2.00000,1.00000);
\draw[bond] (2.00000,1.00000) -- (3.00000,1.00000);
\draw[badbond] (2.00000,1.00000) -- (2.00000,2.00000);
\draw[bond] (2.00000,2.00000) -- (3.00000,2.00000);
\draw[bond] (2.00000,2.00000) -- (2.00000,3.00000);
\draw[bond] (2.00000,3.00000) -- (3.00000,3.00000);
\draw[badbond] (2.00000,3.00000) -- (2.00000,4.00000);
\draw[bond] (2.00000,4.00000) -- (3.00000,4.00000);
\draw[bond] (2.00000,4.00000) -- (2.00000,5.00000);
\draw[bond] (2.00000,5.00000) -- (3.00000,5.00000);
\draw[bond] (3.00000,0.00000) -- (4.00000,0.00000);
\draw[bond] (3.00000,0.00000) -- (3.00000,1.00000);
\draw[bond] (3.00000,1.00000) -- (4.00000,1.00000);
\draw[badbond] (3.00000,1.00000) -- (3.00000,2.00000);
\draw[badbond] (3.00000,2.00000) -- (4.00000,2.00000);
\draw[bond] (3.00000,2.00000) -- (3.00000,3.00000);
\draw[badbond] (3.00000,3.00000) -- (4.00000,3.00000);
\draw[badbond] (3.00000,3.00000) -- (3.00000,4.00000);
\draw[bond] (3.00000,4.00000) -- (4.00000,4.00000);
\draw[bond] (3.00000,4.00000) -- (3.00000,5.00000);
\draw[bond] (3.00000,5.00000) -- (4.00000,5.00000);
\draw[bond] (4.00000,0.00000) -- (5.00000,0.00000);
\draw[bond] (4.00000,0.00000) -- (4.00000,1.00000);
\draw[bond] (4.00000,1.00000) -- (5.00000,1.00000);
\draw[bond] (4.00000,1.00000) -- (4.00000,2.00000);
\draw[bond] (4.00000,2.00000) -- (5.00000,2.00000);
\draw[bond] (4.00000,2.00000) -- (4.00000,3.00000);
\draw[bond] (4.00000,3.00000) -- (5.00000,3.00000);
\draw[bond] (4.00000,3.00000) -- (4.00000,4.00000);
\draw[bond] (4.00000,4.00000) -- (5.00000,4.00000);
\draw[bond] (4.00000,4.00000) -- (4.00000,5.00000);
\draw[bond] (4.00000,5.00000) -- (5.00000,5.00000);
\draw[bond] (5.00000,0.00000) -- (5.00000,1.00000);
\draw[bond] (5.00000,1.00000) -- (5.00000,2.00000);
\draw[bond] (5.00000,2.00000) -- (5.00000,3.00000);
\draw[bond] (5.00000,3.00000) -- (5.00000,4.00000);
\draw[bond] (5.00000,4.00000) -- (5.00000,5.00000);
\node[atomA,minimum size=4.6pt] at (0.00000,0.00000) {};
\node[atomB,minimum size=4.6pt] at (0.00000,1.00000) {};
\node[atomA,minimum size=4.6pt] at (0.00000,2.00000) {};
\node[atomB,minimum size=4.6pt] at (0.00000,3.00000) {};
\node[atomA,minimum size=4.6pt] at (0.00000,4.00000) {};
\node[atomB,minimum size=4.6pt] at (0.00000,5.00000) {};
\node[atomB,minimum size=4.6pt] at (1.00000,0.00000) {};
\node[atomA,minimum size=4.6pt] at (1.00000,1.00000) {};
\node[atomB,minimum size=4.6pt] at (1.00000,2.00000) {};
\node[atomA,minimum size=4.6pt] at (1.00000,3.00000) {};
\node[atomB,minimum size=4.6pt] at (1.00000,4.00000) {};
\node[atomA,minimum size=4.6pt] at (1.00000,5.00000) {};
\node[atomA,minimum size=4.6pt] at (2.00000,0.00000) {};
\node[atomB,minimum size=4.6pt] at (2.00000,1.00000) {};
\node[atomB,minimum size=4.6pt] at (2.00000,2.00000) {};
\node[atomA,minimum size=4.6pt] at (2.00000,3.00000) {};
\node[atomA,minimum size=4.6pt] at (2.00000,4.00000) {};
\node[atomB,minimum size=4.6pt] at (2.00000,5.00000) {};
\node[atomB,minimum size=4.6pt] at (3.00000,0.00000) {};
\node[atomA,minimum size=4.6pt] at (3.00000,1.00000) {};
\node[atomA,minimum size=4.6pt] at (3.00000,2.00000) {};
\node[atomB,minimum size=4.6pt] at (3.00000,3.00000) {};
\node[atomB,minimum size=4.6pt] at (3.00000,4.00000) {};
\node[atomA,minimum size=4.6pt] at (3.00000,5.00000) {};
\node[atomA,minimum size=4.6pt] at (4.00000,0.00000) {};
\node[atomB,minimum size=4.6pt] at (4.00000,1.00000) {};
\node[atomA,minimum size=4.6pt] at (4.00000,2.00000) {};
\node[atomB,minimum size=4.6pt] at (4.00000,3.00000) {};
\node[atomA,minimum size=4.6pt] at (4.00000,4.00000) {};
\node[atomB,minimum size=4.6pt] at (4.00000,5.00000) {};
\node[atomB,minimum size=4.6pt] at (5.00000,0.00000) {};
\node[atomA,minimum size=4.6pt] at (5.00000,1.00000) {};
\node[atomB,minimum size=4.6pt] at (5.00000,2.00000) {};
\node[atomA,minimum size=4.6pt] at (5.00000,3.00000) {};
\node[atomB,minimum size=4.6pt] at (5.00000,4.00000) {};
\node[atomA,minimum size=4.6pt] at (5.00000,5.00000) {};
\draw[boundary] (1.5,1.5) rectangle (3.5,3.5);
\node[] at (2.50000,3.80000) {$\Omega$};
\node[font=\footnotesize] at (0.00000,-0.39000) {$0$};
\node[font=\footnotesize] at (-0.39000,0.00000) {$0$};
\node[font=\footnotesize] at (1.00000,-0.39000) {$1$};
\node[font=\footnotesize] at (-0.39000,1.00000) {$1$};
\node[font=\footnotesize] at (2.00000,-0.39000) {$2$};
\node[font=\footnotesize] at (-0.39000,2.00000) {$2$};
\node[font=\footnotesize] at (3.00000,-0.39000) {$3$};
\node[font=\footnotesize] at (-0.39000,3.00000) {$3$};
\node[font=\footnotesize] at (4.00000,-0.39000) {$4$};
\node[font=\footnotesize] at (-0.39000,4.00000) {$4$};
\node[font=\footnotesize] at (5.00000,-0.39000) {$5$};
\node[font=\footnotesize] at (-0.39000,5.00000) {$5$};
\node[] at (2.50000,-0.83000) {$x_1$};
\node[] at (-0.83000,2.50000) {$x_2$};
\end{scope}
\node[anchor=west] at (7.15000,4.49) {(b)};
\node[] at (9.50000,4.49) {$x_3=2$};
\node[atomA] at (3.75000,-1.25000) {};
\node[anchor=west] at (3.91000,-1.25000) {$\mathrm A:\ \sigma=+1$};
\node[atomB] at (6.30000,-1.25000) {};
\node[anchor=west] at (6.46000,-1.25000) {$\mathrm B:\ \sigma=-1$};
\end{tikzpicture}
}%
\endgroup
\caption{A compositionally neutral \(2\times2\times2\) antiphase domain in a checkerboard configuration on a periodic lattice with \(L=6\). (a) The window \(\{1,2,3,4\}^3\) contains the domain \(\Omega=\{2,3\}^3\), with four sites from each sublattice. The 24 thick bonds connect atoms of the same species. (b) Cross section at \(x_3=2\). The dashed outline encloses the region in which the sign of the checkerboard order is reversed. Bonds are drawn on the reference grid before mechanical relaxation}\label{fig:4}
\end{figure}

Let \(\mathbf1_\Omega\) be the indicator of \(\Omega\subseteq\Lambda_L\). Reverse the checkerboard signs in this region by setting
\begin{equation*}
\sigma_x^\Omega=\chi_x(1-2\mathbf1_\Omega(x)).
\tag{2.33}\label{eq:2.33}
\end{equation*}
The composition remains equiatomic if and only if
\begin{equation*}
\sum_{x\in\Omega}\chi_x=0.
\tag{2.34}\label{eq:2.34}
\end{equation*}
This condition defines a compositionally neutral antiphase domain, which contains equal numbers of sites from the two sublattices. It makes no assertion about electric charge. Bonds entirely inside or outside the domain retain their alternating signs, whereas bonds crossing the boundary have equal signs at both ends. Let \(\partial\Omega\) denote the set of indexed bonds with exactly one endpoint in \(\Omega\), and let \(|\partial\Omega|\) denote their number. Then
\(B_{\mathrm{bad}}(\sigma^\Omega)=|\partial\Omega|\), and under the assumptions of Theorem~\ref{theorem:2},
\begin{equation*}
E_{\min}(\sigma^\Omega)-E_{\min}(\chi)
\ge\tau_E|\partial\Omega|.
\tag{2.35}\label{eq:2.35}
\end{equation*}
The cell faces along the boundary have area \(h^2|\partial\Omega|\). Thus \(\tau_E/h^2\) bounds the excess per unit area from below. Figure~\ref{fig:4} shows a neutral cubic domain.

For disconnected domains only their union must be compositionally neutral. Boundary counts add across components separated by at least one lattice layer. Relaxed excess energies need not add, because the components share a displacement field.

The estimate compares the entire domain with the perfect checkerboard. For $|\mu_e|\le t$ the minimum grand potential shifts by $-3N\mu_e$ independently of $\sigma$, leaving chemical order and defect energies unchanged.

\FloatBarrier
\subsection{Classification on every even cubic torus}\label{sec:classes}
The previous criteria apply for $0<\eta<2\mu$. On a smaller parameter region we can identify every chemical ground state at every coupling. Set $X_j(x)=(-1)^{x_j}$, so $X_1=\zeta_1$ and $\chi=X_1X_2X_3$. The competing families are
\[
 \cA=\{\pm X_j:1\le j\le3\},\qquad
 \cM=\{\operatorname{sgn}(\epsilon_1 X_1+\epsilon_2 X_2+\epsilon_3 X_3):\epsilon_j=\pm1\},
 \qquad\cC=\{\pm\chi\}.
\]
We label the alternating layers, intermediate patterns and checkerboards by $A,M,C$, respectively. The pure branches are $A$ and $C$. Each $M$ pattern takes the majority sign of the three signed axial waves at each site. Write $f_j=E_{\min}(\sigma)/N$ for the relaxed energy per cell of a representative of family $j\in\{A,M,C\}$. Symmetry makes this independent of the representative.

\Needspace{14\baselineskip}
\setcounter{equation}{35}
\begin{theorem}[Two changes of chemical order]\label{th:classes}
Let $B,\mu,t,a>0$, $\delta=-\eta$ and $0<\eta\le\min(3\mu/2,3C_0/4)$. Put
\begin{equation}\label{eq:groups}
D_0=C_0-\eta,\quad \omega=\frac{\eta}{3D_0},\quad
 Q=\frac{\eta a^2}{3D_0^2t},\quad g_0=\sqrt{\eta t/12},\quad v=(g/g_0)^2 .
\end{equation}
Here $D_0,g_0$ have energy units, while $\omega,Q,v$ are dimensionless and $0<\omega\le1$. If $0<Q\le1/10$, there exist unique thresholds $0<g_{AM}<g_{MC}$, independent of even $L\ge2$, with the following minimizing families at $g>0$.
\par\smallskip\noindent\hfill\begin{tabular}{@{}lccccc@{}}
\toprule
Coupling & $(0,g_{AM})$ & $g_{AM}$ & $(g_{AM},g_{MC})$ & $g_{MC}$ & $(g_{MC},\infty)$\\
\midrule
Minimizers & $\cA$ & $\cA\cup\cM$ & $\cM$ & $\cM\cup\cC$ & $\cC$\\
Number & 6 & 14 & 8 & 10 & 2\\
\bottomrule
\end{tabular}\hfill\null\par\smallskip
Write $v_{ij}=(g_{ij}/g_0)^2$ and $V=(Q+\sqrt{Q^2+4})/2$. In $[1,V]$ the pure energies $f_A$ and $f_C$ coincide at a unique $v_{AC}$. With $g_{AC}=g_0\sqrt{v_{AC}}$, we have
\[
 1<v_{AM}<v_{AC}<v_{MC}<V .
\]
At $g=0$ the full layer degeneracy of Proposition~\ref{proposition:2.1} holds.
\end{theorem}
The proof first bounds the nonlocal energy by local energies on overlapping cubes. Compatibility of the minimizing cubes eliminates longer periods. The order of the crossings then follows from strict inequalities for the three relaxed energies.

\begin{lemma}[Comparison by elementary cubes]\label{lem:cubes}
Let $0<\eta\le3\mu/2$. For $m=1,2,3$ set \mbox{$c_m=C_0+\eta/3-\eta/m$}. Assign the local mean the stiffness $c_0=c_1=C_1$. Thus $c_3=C_0$.
On the cube $U=\{0,1\}^3$ let $\mean_b=2^{-3}\sum_{b\in U}$ denote the vertex average. For $I\subseteq\{1,2,3\}$ define $W_I(b)=(-1)^{\sum_{i\in I}b_i}$. For any cube field $u$, its Walsh coefficients are $u_I=\mean_b u_b W_I(b)$. The local energy per site for signs $s_b=\pm1$ and strains $z_b\in\R$ is
\begin{align}
 \hc_s(z)={}&\frac{a^2}{2B}+\frac12\sum_I c_{|I|}z_I^2
 -a\mean_b s_b z_b
 -\mean_b\sum_{i=1}^3\sqrt{t^2+g^2(z_b-z_{b\oplus\mathbf e_i})^2}.
 \label{local}
\end{align}
Here $\oplus\mathbf e_i$ flips bit $i$. Neither $\mean_b s_b$ nor $\mean_b z_b$ is constrained. Put $\ff_s=\min_{z\in\R^8}\hc_s(z)$. For $\sigma\in\Sigmazero$ and $e\in\Ezero$ set $s^x_b=\sigma_{x+b}$ and $z^x_b=e_{x+b}$. Then
\begin{equation}
 \boxed{\quad H_\sigma(e)\ \ge\ \sum_{x\in\lam}\hc_{s^x}(z^x)\
 \ge\ \sum_{x\in\lam}\ff_{s^x}.\quad}
 \label{cubes}
\end{equation}
The first inequality is an equality on every zero-mean strain field of period two in each coordinate.
\end{lemma}
\begin{proof}
The site terms sum exactly. For fixed $i$ and fixed $b$, summing over $x$ counts each indexed bond in direction $i$ once, possibly with reversed orientation. Averaging over $b$ gives precisely the electronic term of \eqref{eq:1.20}, also for $L=2$.
For $k\ne0$ write $p_i=\sin^2(k_i/2)$ and $P=\max_i p_i$.
The transform $e\mapsto(z^x_I)_x$ has Fourier multiplier $m_I(k)$ with
\[
 m_I(k)=\prod_{i\in I}\frac{1-e^{\mathrm i k_i}}{2}
         \prod_{j\notin I}\frac{1+e^{\mathrm i k_j}}{2},
 \qquad |m_I(k)|^2=\prod_{i\in I}p_i\prod_{j\notin I}(1-p_j).
\]
The summed local stiffness is the expectation $\E c_J$, where $J$ is the sum of independent Bernoulli variables with parameters $p_i$. Using the same uniform random variables, increase the parameters to $p_i/P$ to obtain $J'\ge J$ with $J'\ge1$. By monotonicity and the spectral estimate proved in Appendix~\ref{sec:angular},
\begin{equation}\label{eq:comparison}
 \E c_J\le\E c_{J'}=C_0+\eta/3-\eta\,\E(1/J')\le\ceff(k):=r_{-\eta}(k)^{-1}.
\end{equation}
Parseval's identity now gives~\eqref{cubes}, since the global zero mode vanishes. For period-two fields each $p_i$ is zero or one on the support. Then $J=J'=m$ counts the nonzero components of $k$, and $n=q/|q|$ is an eigenvector of $\Gamma_{-\eta}$ with eigenvalue $c_m$ by~\eqref{eq:B.1}. Thus equality holds. Assigning the unconstrained local mean the stiffness $c_1$ permits the comparison even for the 186 cube patterns whose signs are not equiatomic.
\end{proof}

\subsection{Local exclusion and the three relaxed energies}\label{sec:local}
\begin{proof}[Proof of Theorem~\ref{th:classes}]
First suppose $0<v\le V$. Since $Q\le0.1$, $V<1.052$. Write $z=(a/D_0)Y$ and $\tilde c_j=c_j/D_0$. Subtract $a^2/(2B)-3t$ from the energy per site and divide by $a^2/D_0$. Put $E_v(w)=\sqrt{1+Qvw^2}$ and $\Delta_i Y_b=Y_b-Y_{b\oplus\mathbf e_i}$. The normalized energy and stiffnesses are
\begin{align}
 \Psi_s(Y)&=\tfrac12\sum_I \tilde c_{|I|}Y_I^2-\mean_b s_b Y_b
 -\frac{\omega}{Q}\mean_b\sum_i[E_v(\Delta_i Y_b/2)-1],\label{normenergy}\\
 (\tilde c_0,\tilde c_1,\tilde c_2,\tilde c_3)&=(1+\omega,1+\omega,1+5\omega/2,1+3\omega).\notag
\end{align}
The Walsh basis is orthonormal for the vertex average. Since $\sum_i\Delta_i^*\Delta_i W_I=4|I|W_I$ and $E_v^{\prime\prime}\le Qv$, the Hessian in Walsh coordinates dominates the diagonal form with entries $d_j=\tilde c_j-j\omega v$, $j=|I|$. All $d_j>0.844$, so the minimizer is unique. With $F_s=\min_Y\Psi_s(Y)$ we have $\ff_s=a^2/(2B)-3t+(a^2/D_0)F_s$.

\emph{Comparison with alternating layers.} Let $\bar S>0$ minimize $\phi_1(w)=\tilde c_1w^2/2-w-(\omega/Q)[E_v(w)-1]$. By bit-flip symmetry and uniqueness this is the amplitude in the layer problem, with minimum $F_A=\phi_1(\bar S)$. As $\phi'_1(1)=\omega(1-v/\sqrt{1+Qv})\ge0$, we have $\bar S\le1$. Put
\[
 \nu=\omega v/E_v(\bar S),\qquad h_v=2\omega v/[E_v(\bar S)+1],\qquad (1+\omega-\nu)\bar S=1.
\]
Thus $\nu\le \omega$. Write $w_j=\sum_{|I|=j}s_I^2$, so $\sum_j w_j=1$. At $Y=\bar S s$ the number of unlike bonds per site is $\sum_j j w_j$ and the gradient has Walsh coefficients $\bar S[\tilde c_j-\tilde c_1-(j-1)\nu]s_I$. Minimizing the quadratic lower bound from the Hessian gives
\begin{equation}
 F_s-F_A\ge\frac{\bar S^2}{2}\sum_{j=0}^3w_j b_j,\qquad
 b_j=\tilde c_j-\tilde c_1-(j-1)h_v-\frac{[\tilde c_j-\tilde c_1-(j-1)\nu]^2}{d_j}.
 \label{exclude}
\end{equation}
Indeed, every nonzero bond difference has magnitude $2\bar S$ at this trial field, so the electronic derivative is a common multiple of the difference on all bonds, including those with zero difference.

\emph{Case $0<v\le1$.} We have $b_1=0$ and $b_0=h_v-\nu^2/(1+\omega)>0$ because $h_v\ge\nu>0$. Put $X=\omega(1-v)$, $Z=\omega v-\nu$ and $T=\omega/2+X$. Since $E_v(\bar S)\le\sqrt{1.1}$, we have $0<Z<0.05\omega$ and $\omega v-h_v=Z E_v(\bar S)/[1+E_v(\bar S)]\ge Z/2$. Since $d_2\ge1+T$ and $d_3=1+3X$,
\begin{align*}
 b_2&\ge T+Z/2-(T+Z)^2/(1+T)>0,\\
 b_3&\ge 2X+Z-4(X+Z)^2/(1+3X)>0 .
\end{align*}
The respective numerators are $T(1-3Z/2)+Z(1/2-Z)$ and $X(2-5Z)+2X^2+Z(1-4Z)$. Only signs supported on degree-one modes can attain $F_A$. Any linear combination of the $X_i$ taking values $\pm1$ has a single nonzero coefficient, as is seen by squaring.

\emph{Case $1\le v\le V$.} Here $E_v(\bar S)\le V$, $0.95\omega<\nu\le \omega$ and $0.974\omega<h_v<1.026\omega$ by \mbox{$h_v=2\nu E_v(\bar S)/(1+E_v(\bar S))$} and $h_v\ge2\omega/(1+V)$. Using $d_2>1+0.396\omega$, $d_3>0.844$ and $\omega\le1$ gives
\[
 b_0>0.474\omega,\qquad b_2>0.257\omega,\qquad b_3>-0.064\omega.
\]
With $\mathbf1=(1,1,1)$ on the cube, call a pattern odd if $s_{\mathbf1-b}=-s_b$ at every vertex. If this fails on any antipodal pair, $w_0+w_2=\mean_b\{[(s_b+s_{\mathbf1-b})/2]^2\}\ge1/4$. Thus $\sum_jw_j b_j> (0.257-3\cdot0.064)\omega/4>0$ for all 240 such patterns.

\emph{Compatibility.} Exactly $2^4$ cube patterns are odd, namely the six restrictions of $\cA$, the eight of $\cM$ and the two of $\cC$. The signs on one face determine every missing sign of an odd cube. The period-two extension of one odd cube is odd on each neighbor. The shared face forces the same extension throughout any configuration of odd cubes. This argument also applies at coexistence.
For odd $s$, uniqueness and invariance under $z_b\mapsto-z_{\mathbf1-b}$ imply that the minimizing strain is odd and hence has zero mean. Extending both fields with period two attains both inequalities in \eqref{cubes}. Consequently for $0<v\le V$ the minimum normalized energy per cell is precisely $\min(F_A,F_M,F_C)$, where $F_j$ is the normalized cube minimum in family $j$. For $v\le1$ only $\cA$ can minimize by the first case above.

\emph{Symmetry reduction.} By~\eqref{cubes} and periodic extension, $f_j=a^2/(2B)-3t+(a^2/D_0)F_j$ for $j=A,M,C$. For $1\le v\le V$, use $H_v(w)=w/E_v(w)$. Translation by one step, with a sign change when the source changes sign, fixes the unique strain on a pure branch. Hence it is proportional to the source. For the representative of $\cM$ with all signs $\epsilon_i=1$, oddness and permutation symmetry give the normalized field $Y=x(X_1+X_2+X_3)-y\chi$, where $x,y$ are scalar amplitudes. Thus
\begin{align}
 \phi_m(s)&=\tilde c_m s^2/2-s-\frac{m\omega}{Q}[E_v(s)-1],\quad m=1,3,\label{pure}\\
 \Phi(x,y)&=\tfrac12(3\tilde c_1 x^2+\tilde c_3 y^2-3x-y)
 -\frac{3\omega}{2Q}\,[E_v(x+y)+E_v(x-y)-2].\label{mixed}
\end{align}
Write $\bar S_m=\arg\min\phi_m$ and $(x,y)=\arg\min\Phi$. Thus $\bar S_1=\bar S$, $F_A=\phi_1(\bar S_1)$, $F_C=\phi_3(\bar S_3)$ and \mbox{$F_M=\Phi(x,y)$}. Stationarity gives
\begin{align*}
 \tilde c_m \bar S_m&=1+m\omega vH_v(\bar S_m),\\
 \tilde c_1x&=1/2+(\omega v/2)[H_v(x+y)+H_v(x-y)],\\
 \tilde c_3y&=1/2+(3\omega v/2)[H_v(y+x)+H_v(y-x)].
\end{align*}
As for the layer amplitude, $0<\bar S_m\le1$ and $\bar S_3\ge1/[1+3(1-1/V)]>0.869$. Neither $x$ nor $y$ can vanish by stationarity. Oddness and $0<H_v'\le1$ give $2x=1/(\tilde c_1-\omega v\theta_x)$ and $2y=1/(\tilde c_3-3\omega v\theta_y)$, where $\theta_x$ is the average of $H_v'$ on $[y-x,y+x]$ and $\theta_y$ interchanges $x,y$. The amplitudes are positive and $2x<1.056$, $2y<1.185$ by the bounds on $d_1,d_3$.
Since $H_v'(w)\ge1-3Qvw^2/2$, integration yields
\[
 \theta_x\ge1-\tfrac12 Qv(x^2+3y^2)>0.928,
 \qquad \theta_y\ge1-\tfrac12 Qv(y^2+3x^2)>0.928.
\]
It follows that $2x>0.932$, $2y>0.822$ and $E_v(x\pm y)<1.065$.

\emph{Strictly ordered slopes.} Define $P_j=-(2/\omega)dF_j/dv$. The Hessian is positive definite, so the implicit function theorem gives smooth dependence on $v$. Differentiating only the explicit dependence at a stationary point gives
\[
 P_A=\frac{\bar S_1^2}{E_v(\bar S_1)},\qquad
 P_M=\frac32\sum_{\pm}\frac{(x\pm y)^2}{E_v(x\pm y)},\qquad
 P_C=\frac{3\bar S_3^2}{E_v(\bar S_3)}.
\]
The bounds on the amplitudes give
\[
 P_A\le1,\qquad
 1.08<\frac{3(0.932^2+0.822^2)}{4(1.065)}
 \le P_M\le\frac34(1.056^2+1.185^2)<1.90,
 \qquad P_C>2.15 .
\]
Thus $F_A-F_M$, $F_A-F_C$ and $F_M-F_C$ increase strictly throughout $[1,V]$.

\emph{Selection above the crossing region.} In the original energy units, \eqref{eq:comparison} yields $\ceff(k)\ge C_0-K(12-\ell)$ with $K=\eta/12$, since $c_j\ge D_0+\eta j/3$ and $\E J=\ell/4$. This improves $\kappa_*$ in~\eqref{eq:2.14} under the present elastic hypotheses. By~\eqref{eq:2.8},
\[
 C_0=a/S_*+12\beta,\qquad \beta=g^2/E_*,\qquad
 E_*=\sqrt{t^2+4g^2 S_*^2}.
\]
Repeating the tangent comparison of Lemma~\ref{lemma:2.3} at the prescribed amplitude $S_*$ in place of $\|e\|/\sqrt N$ adds $(C_0-12\beta-a/S_*)(\|e\|^2-NS_*^2)/2=0$ on the right. Thus for every $e\in\Ezero$,
\begin{equation}
 H_\sigma(e)-N f_*\ge\frac{\beta-K}{2}\|Q_+ e\|^2+\frac{a}{2S_*}\|e-S_*\sigma\|^2 .
 \label{sq}
\end{equation}
For $g>0$, $\beta$ is the unique fixed point of the decreasing function $b\mapsto g^2/\sqrt{t^2+4g^2a^2/(C_0-12b)^2}$ on $[0,C_0/12)$. Its value at $K$ is $Kv/\sqrt{1+Qv}$, so $\beta\ge K$ exactly for $v\ge V$. For $v\ge V$, $(\chi,S_*\chi)$ attains $Nf_*$. Equality in energy requires $e=S_*\sigma$. Even at $v=V$, strict concavity forces every bond difference to have magnitude $2S_*$, leaving only $\pm\chi$.

\emph{Strict selection of the intermediate order.} By strict monotonicity and the endpoint comparisons, $F_A=F_C$ at exactly one $v_{AC}\in(1,V)$. At this crossing $\bar S_1\ne \bar S_3$. Indeed, if $\bar S_1=\bar S_3=s$, subtracting the stationarity conditions gives $E_v(s)=v$ and $s=1$, hence $v=V$.

Evaluate \eqref{mixed} at $(\bar S_1/2,\bar S_3/2)$. The elastic and source terms are the weighted sum of those of the pure branches with weights $3/4$ and $1/4$. Set $R_\pm=(\bar S_1\pm\bar S_3)^2$. The vector $(4\bar S_1^2,4\bar S_3^2,0,0)$ majorizes $(R_+,R_+,R_-,R_-)$ because the sums coincide, $R_+\le4\max(\bar S_1^2,\bar S_3^2)$ and the two largest entries of the first vector exhaust the sum. Applying strict concavity of $w\mapsto\sqrt{1+Qvw/4}$ gives
\[
 2E_v((\bar S_1+\bar S_3)/2)+2E_v((\bar S_1-\bar S_3)/2)>E_v(\bar S_1)+E_v(\bar S_3)+2 .
\]
The electronic term in~\eqref{mixed} therefore yields $F_M<(3F_A+F_C)/4$ at the crossing. The same comparison holds weakly for every $v\in[1,V]$. Since $F_A$ alone minimizes at $v=1$ and $F_C$ alone at $V$, strictly ordered slopes now prove $1<v_{AM}<v_{AC}<v_{MC}<V$ and give precisely the families in the theorem.
\end{proof}

\begin{corollary}[Energy density and local defects]\label{cor:local}
Under the assumptions of Theorem~\ref{th:classes}, the ground-state energy per cell is independent of even $L$. Its derivative in $g$ jumps down at $g_{AM}$ and $g_{MC}$. For $1\le v\le V$, let $n_j$ count odd cubes in family $j$ and $n_{\rm b}$ the other cubes. Put $f_{\min}=\min_j f_j$, with $f_j$ the physical relaxed energies per cell. Then
\[
 E_{\min}(\sigma)-Nf_{\min}
 \ge \sum_{j=A,M,C} n_j(f_j-f_{\min})+
 0.008\,\frac{a^2}{D_0}\omega \bar S_1^2\,n_{\rm b}.
\]
\end{corollary}
\begin{proof}
The energy follows the lowest of the three smooth branches near each crossing. The jumps follow from the strict slope inequalities and $dv/dg>0$. By~\eqref{exclude}, every non-odd cube exceeds $F_A$ by at least $0.008\,\omega \bar S_1^2$ in normalized units. Summing~\eqref{cubes} proves the assertion. Since $\bar S_1\ge(1+0.05\omega)^{-1}$, the cost per such cube exceeds $2.1\cdot10^{-4}t_0$ for~\eqref{eq:3.1}. This is a bound on total excess energy.
\end{proof}
For $v>V$ set $b=\beta-K>0$. The argument of~\eqref{eq:2.30}--\eqref{eq:2.32} applied to~\eqref{sq}, followed by testing $e=S_*\sigma$ with $\ceff\le C_0$ for the upper estimate, gives
\[
 \frac{2abS_*^2}{a+12bS_*}\,\bads\le E_{\min}(\sigma)-Nf_*\le(E_*-t)\,\bads .
\]

\subsection{Which bond energies select intermediate order?}\label{sec:asym}
We study the small-eigenstrain limit $a=B\alpha\to0^+$ with $B,\mu,\eta,t$ fixed under the elastic hypotheses of Theorem~\ref{th:classes}. Write $E_{\rm sc}=a^2/D_0$.

\begin{theorem}[Dimer at fixed hopping amplitude]\label{th:width}
For the bond energy~\eqref{eq:1.16}, uniformly in even $L$,
\begin{align}
 g_{MC}-g_{AM}
 &=\frac{192 g_0^{11}}{t^8 D_0^8}\,a^6+O(a^8),\label{width}\\
 (f_A-f_M)(g_{AC})
 &=\frac{288 g_0^{12}}{t^9 D_0^{10}}\,a^8+O(a^{10}).
 \label{gain}
\end{align}
The ratio $(g_{AC}-g_{AM})/(g_{MC}-g_{AC})$ tends to three.
\end{theorem}

Consider an effective bond energy $-t\psi(z)$ with $z=(gr/t)^2$ for strain difference $r$. Assume $\psi$ is continuous for $z\ge0$, analytic near zero, and
\[
 \psi(z)=1+z/2-cz^p+O(z^{p+1}),\qquad
 \psi(z)\le1+(1+\epsilon)z/2\quad(z\ge0),\qquad 0\le3\omega\epsilon<1.
\]
Here $p\ge2$ is an integer and $c\ne0$. The upper bound controls large trial strains. Concavity suffices with $\epsilon=0$. Here $f_j,F_j$ refer to this law, held fixed in Proposition~\ref{prop:law}.

\begin{proposition}[First nonlinear term]\label{prop:law}
For sufficiently small $Q>0$ and $v$ in a fixed neighborhood of $1$, every chemical ground state on an even torus belongs to $\cA\cup\cM\cup\cC$. Set $\epsilon_p=Q^{p-1}$ and \mbox{$\Delta_{AC}=(f_A-f_M)(g_{AC})/E_{\rm sc}$}. Let $v_{ij}$ denote a crossing even if neither branch minimizes. Then
\[
 v_{AC}=1+2c\epsilon_p+O(Q\epsilon_p),\qquad
 \Delta_{AC}=6p(2p-1)(p-1)^2\omega^3c^3\epsilon_p^3+O(Q\epsilon_p^3).
\]
For $c>0$, the sequence is $A,M,C$ with $(g_{MC}-g_{AM})/g_0=8\Delta_{AC}/(3\omega)+O(Q\epsilon_p^3)$. The width and the gain per cell thus scale as $\alpha^{6p-6}$ and $\alpha^{6p-4}$, respectively. If $c<0$, the local sequence is $A,C$. If instead $\psi(z)=1+z/2$ near zero with the same global bound, $A$ gives way to $C$ at $v=1$, where all three families tie.
\end{proposition}
\begin{proof}[Proof of Proposition~\ref{prop:law} and Theorem~\ref{th:width}]
The comparison~\eqref{cubes} is unchanged, with $E_v(w)=\psi(Qvw^2)$ in~\eqref{normenergy}, \eqref{pure} and~\eqref{mixed}. The quadratic lower bound now has stiffnesses $\tilde c_j-j\omega v(1+\epsilon)>0$ near $v=1$. With $m>0$ a common lower bound, $\Psi_s(Y)\ge m\|Y\|^2/2-\|Y\|$ in the vertex-average norm. All minimizers therefore lie in a common ball of radius greater than $2/m$. On this ball the quotient $[E_v(w)-1]/Q$ extends analytically to $Q=0$ and the Hessians converge uniformly to the diagonal form with entries $d_j$. At $v=1,Q=0$ these are $(1+\omega,1,1+\omega/2,1)$. The minimum $-\frac12\sum_j w_j/d_j$ is strictly above $-1/2$ for each non-odd pattern. Finiteness, strict convexity on the ball and the implicit function theorem give a persistent gap and unique analytic minima. The continuation and symmetry arguments of Sect.~\ref{sec:local} apply. At $(v,Q)=(1,0)$ the $v$-derivatives of $F_A-F_M$ and $F_M-F_C$ are $\omega/4$ and $3\omega/4$, so each pair crosses once locally.

Expansion of the pure branches gives, for $m=1,3$,
\[
 \bar S_m=d_m^{-1}-2pm\omega c v^p\epsilon_p d_m^{-2p}+O(Q\epsilon_p),
 \qquad
 \phi_m(\bar S_m)=-\frac1{2d_m}+\frac{m\omega c v^p\epsilon_p}{d_m^{2p}}+O(Q\epsilon_p).
\]
This gives the stated $v_{AC}$ and $\bar S_m=1-2m\omega(p-1)c\epsilon_p+O(Q\epsilon_p)$ there.
For $X,Y$ near one, set $u=(X+Y)/2$, $w=(X-Y)/2$. The quadratic and source terms cancel in
\begin{align*}
 R(X,Y)&=\tfrac34\phi_1(X)+\tfrac14\phi_3(Y)-\Phi(X/2,Y/2)\\
 &=\tfrac34\omega c v^p\epsilon_p
 [X^{2p}+Y^{2p}-2u^{2p}-2w^{2p}]+O(Q\epsilon_p w^2).
\end{align*}
The remainder has an analytic factor after division by $Q\epsilon_p w^2$, by evenness in $w$ and cancellation at $w=0$. The bracket equals $2p(2p-1)u^{2p-2}w^2+O(w^4)$. At $X=\bar S_1,Y=\bar S_3$ and $v=v_{AC}$, $w=2\omega(p-1)c\epsilon_p+O(Q\epsilon_p)$. Since $\phi_1^\prime(X)=\phi_3^\prime(Y)=0$, differentiation gives a mixed trial gradient of order $\epsilon_p^2$. For a common Hessian lower bound $\kappa I>0$ on this ball, the extra gain is at most $\|\nabla\Phi\|^2/(2\kappa)=O(\epsilon_p^4)=O(Q\epsilon_p^3)$. This proves the formula for $\Delta_{AC}$. The ordered slopes give
\[
 v_{AC}-v_{AM}=4\Delta_{AC}/\omega+O(Q\epsilon_p^3),\qquad
 v_{MC}-v_{AC}=4\Delta_{AC}/(3\omega)+O(Q\epsilon_p^3).
\]
Negative $\Delta_{AC}$ reverses the crossings and excludes $M$. For a locally affine law the quadratic limit is exact on the ball for small $Q$. For the dimer, $p=2$, $c=1/8$ give $\Delta_{AC}=9\omega^3Q^3/128+O(Q^4)$. Thus $v_{AC}-v_{AM}=9\omega^2Q^3/32+O(Q^4)$ and $v_{MC}-v_{AC}=3\omega^2Q^3/32+O(Q^4)$. Restoring $g=g_0\sqrt v$ and $E_{\rm sc}$ gives~\eqref{width}--\eqref{gain}.
\end{proof}

\emph{Microscopic examples.} Finitely many independent dimers on a bond with hopping $t\rho_i$ and coupling $g\rho_i\sqrt{b_i}$ give $\psi(z)=\sum_i \rho_i\sqrt{1+b_i z}$, where $\rho_i,b_i>0$ and $\sum_i \rho_i=\sum_i \rho_i b_i=1$. Both leading coefficients in~\eqref{width}--\eqref{gain} acquire the factor $(\sum_i \rho_i b_i^2)^3$. A three-level bond realizes either sign of the quartic term or its cancellation. Take $s=gr/t$, $-1/2\le\theta\le3/2$ and the one-particle matrix
\[
 t\begin{pmatrix}
 -1&s\sqrt{3/2}&0\\s\sqrt{3/2}&2&s\sqrt{3/2+\theta}\\0&s\sqrt{3/2+\theta}&2
 \end{pmatrix},
 \qquad u(3+u)^2=z[9/2+(3+\theta)u],\qquad \psi(z)=1+u .
\]
The dimensionless matrix has determinant $-4+(\theta-3/2)z<0$ and positive trace. Hence there is exactly one occupied level at $\mu_e=0$. Its energy $-t(1+u)\le-t$ gives the displayed equation. For $z>0$, $u/z=1/2+(\theta u-u^2/2)/(3+u)^2\le5/8$, so $\epsilon=1/4$ suffices. For fixed $\theta\ne0$, $u=z/2+\theta z^2/18+O(z^3)$. Negative $\theta$ gives the dimer exponents, positive $\theta$ a direct transition near $v=1$. At $\theta=0$ we obtain $u=z/2-z^3/72+O(z^4)$ and powers twelve and fourteen.

\begin{corollary}[Competing quartic and sextic terms]\label{cor:joint}
For the three-level bond on every even torus, uniformly in $-1/2\le\theta\le3/2$ as $Q\to0^+$,
\[
 \Delta_{AC}=\frac{\omega^3 Q^3}{162}(\theta_0-\theta)^2(\theta_*-\theta)[1+O(Q)],
 \qquad \theta_0(Q)=\frac{3Q}{6-Q},\qquad
 \theta_*(Q)=\frac{5Q}{8}+\frac{19Q^2}{144}+O(Q^3).
\]
Near $v=1$, $M$ alone minimizes on an open interval exactly when $\theta<\theta_*$ and $\theta\ne\theta_0$. At either zero of $\Delta_{AC}$, all three families tie only at $v_{AC}$. For $\theta=\tau Q$ with bounded $\tau$,
\[
 v_{AC}=1+\frac{1-4\tau}{36}Q^2+O(Q^3),\qquad \Delta_{AC}=\frac{\omega^3}{5184}(5-8\tau)(1-2\tau)^2 Q^6+O(Q^7).
\]
At $\tau=1/2$ the leading gain is $\omega^3 Q^8/186624$. At $\tau=5/8$ it is $19\omega^3 Q^7/1492992$.
\end{corollary}
\begin{proof}
The common upper bound and joint analyticity near $z=0$ ensure that the reduction and slope bounds of Proposition~\ref{prop:law} hold uniformly in $\theta$. At $v=v_{AC}=1+O(Q)$ define
$h(\xi)=v\xi^2/2-u(Qv\xi^2)/Q=-\theta Qv^2\xi^4/18+O(Q^2)$.
Then $\phi_m(\xi)=d_m\xi^2/2-\xi+m\omega h(\xi)$. With $\lambda=|v-1|+\|h\|_{C^2([0,2])}$, stationarity and equality of the minima give $\bar S_m=1+m\omega[v-1-h^\prime(1)]+O(\lambda^2)$ and $v-1=2h(1)+O(\lambda^2)$. Thus $w=(\bar S_1-\bar S_3)/2=\omega Q b$, $b=-\theta/9+O(Q)$. With $X=\bar S_1$, $Y=\bar S_3$,
\[
 R=\tfrac34\omega[h(X)+h(Y)-2h((X+Y)/2)-2h(w)],\qquad
 \Delta_{AC}=\tfrac34\omega^3 Q^3 b^2 d,\qquad d=-2\theta/3+O(Q).
\]
Indeed $R$ is even in $w$ and vanishes at $w=0$. Since $h''(0)=0$, the quotient $R/(3\omega w^2/4)$ extends analytically to $w=0$ and equals $h''((X+Y)/2)+O(Qw^2)$. The trial gradient has the factor $Qw$, as does the displacement to the mixed minimum by inversion of the averaged Hessian. Taylor's formula gives a relaxation gain divisible by $Q^2w^2$. Consequently $b,d$ extend analytically to $Q=0$ with $\partial_\theta b=-1/9+O(Q)$ and $\partial_\theta d=-2/3+O(Q)$. Each changes sign once. At $b=0$, subtracting the stationarity equations forces both amplitudes to equal one. Equality of energies and stationarity then give $u=Q/2$ and $(u/z)'=0$ at $z=Qv$. The latter gives $3\theta=(3+\theta)u$, hence $\theta_0$ and $v=1-Q^2/36$.

For $\theta=\tau Q$, $h=O(Q^2)$ in $C^2$, hence $\lambda=O(Q^2)$. The cubic yields
\[
 h(\xi)=Q^2(\xi^6-4\tau\xi^4)/72+Q^3(4\tau\xi^6-\xi^8)/216+O(Q^4).
\]
The trial gradient is now $O(Q^2w)$, giving a relaxation gain of $O(Q^4w^2)$. Thus $d=h''(1)/Q+O(Q^3)={Q(5-8\tau)/12}+{Q^2(15\tau-7)/27}+O(Q^3)$. This gives the simple zero $\theta_*$. Factoring $b,d$ at their respective zeros yields the uniform formula. The ordered slopes give the stated selection and, for $\Delta_{AC}>0$, $(g_{MC}-g_{AM})/g_0=8\Delta_{AC}[1+O(Q)]/(3\omega)$.
\end{proof}

\begin{proposition}[Persistence at strong coupling]\label{prop:tail}
Under the assumptions of Proposition~\ref{prop:law}, suppose further that $\psi$ is increasing, concave and continuously differentiable on $[0,\infty)$, with $\psi'(z)\to0$ and $c>0$. For all sufficiently small $Q>0$, the sequence $A,M,C$ with exactly two transitions holds for all $g>0$ on every even torus if and only if
\[
 \liminf_{z\to\infty} z\psi'(z)>0.
\]
For the three-level family, Corollary~\ref{cor:joint} gives the full sequence of chemical minimizers for $g>0$ at sufficiently small $Q$, uniformly in $\theta$, even when $\psi$ is nonconcave.
\end{proposition}
\begin{proof}
In both cases $\psi(z)=o(z)$ at infinity by the derivative limit or the linear growth of the matrix norm in $|s|$. Thus $\psi(z)\le C_h+hz$ for any $h>0$. Taking $12hg^2/t<C_1/2$ gives coercivity by $\|De\|^2\le12\|e\|^2$.

Choose $\delta_v>0$ so that the local argument covers $|v-1|\le\delta_v$. On $[0,1-\delta_v]$ the compact-ball argument applies uniformly. The quadratic limit favors degree one, with degree zero tied only at zero. Squaring shows that an affine function of the $X_i$ taking values $\pm1$ is constant or a signed coordinate wave. Other patterns have a uniform gap by compactness. Constant signs have a constant minimizer by uniqueness. Alternating its amplitude with $A$ lowers the energy for $v>0$ since $\psi$ increases near zero.

Assume the tail condition in the concave case. For $v\ge1+\delta_v$ we claim $2v\psi'(z)>1$ throughout $0\le z\le Qv$ for small $Q$. Near zero this follows from $\psi'(0)=1/2$. For $z$ above a fixed small $z_0>0$ it suffices that $\inf_{z\ge z_0} z\psi'(z)>0$, since $v\ge z/Q$. This follows from concavity and the tail condition in the first case. For the three-level bond, logarithmic differentiation of $z=u(3+u)^2/[9/2+(3+\theta)u]$ gives $0<d\log z/du\le3/u$, hence $z\psi'(z)\ge u/3$ uniformly away from zero.

Put $Y=D_0e/a$, $\xi_b=(DY)_b/2$, $\varsigma_b=(D\sigma)_b/2$. Using $\ceff\ge D_0+(\eta/12)\ell$ and $\|D(Y-\sigma)\|^2\le12\|Y-\sigma\|^2$ gives
\[
 \frac{H_\sigma(e)/N-a^2/(2B)+3t}{E_{\rm sc}}
 \ge-\frac12+\frac1N\sum_{b\in\BL}\left[\frac{(\xi_b-\varsigma_b)^2}{6}+
 \omega\left(\frac{\xi_b^2}{2}-\frac{\psi(Qv\xi_b^2)-1}{Q}\right)\right].
\]
The derivative of the term in parentheses with respect to $|\xi_b|$ is negative on $(0,1]$. Comparison with $\xi_b=\varsigma_b=1$ excludes $|\xi_b|<1$ at a joint minimum. For $|\xi_b|\ge1$ the best $\varsigma_b\in\{0,\pm1\}$ is $\operatorname{sgn}\xi_b$, and the derivative at one excludes equality. A minimizing magnitude $R_*$ exists by subquadratic growth of the electronic term. Taking $\sigma=\chi$, $Y=R_*\chi$ attains equality and minimizes every summand. All bonds must join unlike signs, leaving only $\pm\chi$.

For a concave law, stationarity gives $S_*=aR_*/D_0=a/(C_0-12\beta)$, where $\beta$ is the unique fixed point of the nonincreasing map
\[
 b\longmapsto (2g^2/t)\psi'\!\left(4g^2a^2/[t^2(C_0-12b)^2]\right),\qquad 0\le b<C_0/12.
\]
Here $R_*>1$ gives $\beta>\eta/12$, in agreement with~\eqref{sq}.

For necessity in the concave case, let $z_n\to\infty$ with $z_n\psi'(z_n)\to0$. Fix $0<d<a/(2C_1)$ so small that $C_0d^2<a^2(1/C_1-1/C_0)$. At $g_n=t\sqrt{z_n}/(2d)$ the layer trial $e=(a/C_1)X_1+d\chi$ has $z\ge z_n$ on every bond. Subtract $a^2/(2B)-3t\psi(z_n)$ from both energies per cell. The layer energy is then at most $-a^2/(2C_1)+C_0d^2/2$. For the checkerboard, the tangent at $z_n$ and $\|De\|^2\le12\|e\|^2$ bound the shifted energy below by $-a^2/[2(C_0-\lambda_n)]$ for large $n$, where $\lambda_n=6t z_n\psi'(z_n)/d^2\to0$. We dropped the nonnegative tangent contribution $3tz_n\psi'(z_n)$. Indeed the quadratic stiffness is bounded below by $R_{-\eta}^{-1}-\lambda_n I$, with eigenvalue $C_0-\lambda_n$ on $\chi$. Thus layers beat the checkerboard along this sequence.
\end{proof}
For instance, the saturating effective law $\psi(z)=2-\exp(-z/2)$ has the same $p,c$ as the dimer and hence the same leading width and gain. It fails the tail condition. Checkerboards therefore lose at arbitrarily large coupling. The argument does not identify their replacements. Saturation is possible here because the law is phenomenological. For a finite bond Hamiltonian affine in $s$, the negative lowest energy is convex in $s$ by the variational principle and cannot saturate if it increases near zero.

\subsection{Optimal defect bound for the reference material}\label{sec:sharp}
\begin{theorem}[Optimal coefficient per defective bond]\label{th:sharp}
Take $B=5/3$, $\mu=a=t=1$, $\eta=1/2$ in units $t_0=1$. For every even $L$ and every $g_{MC}\le g\le0.3$, the sharp bound for all equiatomic configurations is
\begin{equation}
 E_{\min}(\sigma)-N f_C\ge \tau_{\rm opt}\bads(\sigma),
 \qquad \boxed{\tau_{\rm opt}=\tfrac23(f_M-f_C)} .
 \label{optimal}
\end{equation}
At coexistence $\tau_{\rm opt}=0$. It is positive for $g_{MC}<g\le0.3$. At $g=0.3$ we find \mbox{$\tau_{\rm opt}\simeq0.020444633663725$}. Every period-two $M$ pattern attains equality.
\end{theorem}
\begin{proof}
In normalized units $\omega=1/15$, $v_{MC}\le v\le2.16$, and $w=\omega(2.16-1)=29/375$. The lower curvatures remain positive, with $d_3\ge1-3w$ and $d_2\ge1+\omega/2-2w$. The symmetry reduction~\eqref{pure}--\eqref{mixed} and the majorization argument still apply because of these positive curvatures. In particular, $F_M\le(3F_A+F_C)/4$ even when the amplitudes exceed one. Set $T_A=(F_A-F_C)/2$ and $T_M=2(F_M-F_C)/3$. Then $0\le T_M\le T_A$.

A cube has $b_{\rm eq}(s)=\sum_j(3-j)w_j$ equal-sign indexed bonds per site, by the difference Laplacian. The values for $A,M,C$ are $2,3/2,0$. With $\bar S=\bar S_1$, define
\[
 a_j=\tilde c_j-\tilde c_1-(j-1)\nu,\qquad R_3=2[\phi_3(\bar S)-F_C]/\bar S^2 .
\]
Since $d_3\le\phi_3''\le \tilde c_3$ and $\phi_3'(\bar S)=\bar S a_3$, one has $a_3^2/\tilde c_3\le R_3\le a_3^2/d_3$ by the two quadratic comparisons at $\bar S$. Using $2(F_A-F_C)/\bar S^2=2(h_v-\omega)+R_3$, subtract the affine interpolation of $F_A,F_C$ in degree $j$ from the trial and gradient bound \eqref{exclude}. This gives
\[
 F_s-F_C-b_{\rm eq}(s) T_A\ge\frac{\bar S^2}{2}\sum_j w_j L_j,\qquad
 L_j=\tilde c_j-\tilde c_1-(j-1)\omega-\frac{a_j^2}{d_j}+\frac{j-1}{2}R_3 .
\]
The stationarity equation implies that $\bar S$ increases with $v$ since $v/E_v(s)$ increases at fixed $s$ and $\phi_1''>0$. Hence $0.95\omega<\nu=1+\omega-1/\bar S\le \omega+w$. Since $0.55\omega<w$, $|a_2|\le w$, $|a_3|\le2w$. Therefore $L_1=0$ and
\begin{align*}
 L_0&\ge \omega-(\omega+w)^2/(1+\omega)-2w^2/(1-3w)>0.0316,\\
 L_2&\ge \omega/2-w^2/(1+\omega/2-2w)>0.0265,\\
 L_3&\ge-4w^2[(1-3w)^{-1}-\tilde c_3^{-1}].
\end{align*}
For a non-odd pattern, $p=w_0+w_2\ge1/4$. Equal antipodal pairs cancel in the degree-three coefficient, so $w_3\le(1-p)^2\le9/16$. Since $9w^2[(1-3w)^{-1}-\tilde c_3^{-1}]=0.02523<0.0265$, the weighted sum is positive. Every cube thus has $F_s\ge F_C+b_{\rm eq}(s) T_M$. Summing \eqref{cubes} with $\sum_x b_{\rm eq}(s^x)=\bads$ and restoring units proves \eqref{optimal}. For a periodic $M$ configuration, $\bads=3N/2$ and equality holds, proving optimality.
\end{proof}

\subsection{Stability under direct chemical interactions}\label{sec:chemical}
Return to the dimer and the full parameter range of Theorem~\ref{th:classes}. Consider
\[
 H_\sigma(e)+\sum_{x\in\lam} U_{\rm ch}\big((\sigma_{x+r})_{r\in\mathcal S}\big),
\]
where $U_{\rm ch}:\{-1,1\}^{\mathcal S}\to\R$ and the finite set $\mathcal S\subset\Z^3$ contains the origin and is connected by nearest-neighbor steps. Unused sites may be added to make the support connected. Assume the total added energy has cubic symmetry and is independent of $g$. Let $u_A,u_M,u_C$ be its values per cell on the three families. Up to a common constant these equal $J_2,\Pi,-3J_2$, respectively, where
\[
 J_2=(u_A-u_C)/4,\qquad \Pi=u_M-(3u_A+u_C)/4 .
\]

\Needspace{12\baselineskip}
\begin{theorem}[Finite-range chemical perturbations]\label{th:chemical}
On $1\le v\le V$, assume
\[
 |\mathcal S|(\max U_{\rm ch}-\min U_{\rm ch})<\delta_{\rm loc}
 :=0.008\,E_{\rm sc}\omega/(1+0.05\omega)^2 .
\]
Then the minimizing families are exactly those attaining the least of $f_A+J_2,f_M+\Pi,f_C-3J_2$ on every even torus. Suppose the shifted pure energies cross at $1<v_\times<V$ and put
\begin{equation}\label{eq:critical}
 \Pi_c(J_2)=\left[(3f_A+f_C)/4-f_M\right]_{v_\times}.
\end{equation}
Then $M$ alone minimizes on an open subinterval of this band exactly when $\Pi<\Pi_c(J_2)$. Equality gives a three-family tie at $v_\times$ alone. For $\Pi>\Pi_c(J_2)$ the switch is direct. For $\Pi<\Pi_c$, both transitions are interior if and only if $A$ and $C$ minimize strictly at the left and right endpoints, respectively.
\end{theorem}
\begin{proof}
Average each local chemical energy over translations of its origin by $b\in\{0,1\}^3$. This preserves the sum. As in Corollary~\ref{cor:local}, $n_j$ counts only odd cubes of family $j$. For the chemical comparison assign each of the $n_{\rm b}$ other cubes the reference value $u_A$. For a given $x$, if the cubes based at $x+r$ for $r\in\mathcal S$ are odd, face compatibility forces one common periodic extension. The average then equals $u_j$ for the label $j$ at $x$. At most $|\mathcal S|n_{\rm b}$ origins fail this test. Each costs at most the oscillation of $U_{\rm ch}$ in the comparison. By~\eqref{exclude} a non-odd cube exceeds $f_A$ by at least $\delta_{\rm loc}$. The total energy is thus at least $\sum_j n_j(f_j+u_j)+n_{\rm b}[f_A+u_A+\delta_{\rm loc}-|\mathcal S|(\max U_{\rm ch}-\min U_{\rm ch})]$, excluding non-odd cubes. Periodic extensions attain the bound. The difference $\min(f_A+J_2,f_C-3J_2)-f_M$ increases up to $v_\times$ and decreases thereafter by the slope inequalities. Its maximum is $\Pi_c(J_2)>0$. Indeed the strict majorization in Sect.~\ref{sec:local} applies at every $1\le v<V$, since equal pure amplitudes would force $v=V$.
\end{proof}

\emph{Two independent perturbations.} Let $P_{x,ij}=\sigma_x\sigma_{x+\ee_i}\sigma_{x+\ee_j}\sigma_{x+\ee_i+\ee_j}$ and add
\begin{equation}\label{eq:terms}
 J_2\sum_{x,i}\sigma_x\sigma_{x+\ee_i}-K_4\sum_{x,i<j}P_{x,ij},\qquad K_4\ge0.
\end{equation}
Each indexed square has product $+1$ on $A,C$ and $-1$ on $M$, whose faces have three signs of one kind and one of the other. The pair sums per cell are $1,0,-3$ for $A,M,C$, giving $\Pi=6K_4$. Here $4|J_2|<\delta_{\rm loc}$ suffices for all $K_4\ge0$. Assign a quarter of each edge and half of each face to a cube, counting periodic multiplicities. The local pair sum ranges from $-3$ to $3$, so the gain relative to $A$ is at most $4|J_2|$. The face term is minimal on $A$. For $J_2=0$ the threshold $K_{4,c}=\Pi_c(0)/6$ applies globally for $g>0$, since the original pure minimizers outside the band already minimize the face term.

\emph{Shift and suppression of the interval.} Write $J_2=j E_{\rm sc}\omega Q/16$ for $j$ in a compact subset of $(-1,1)$ and let $a=B\alpha\to0^+$ at fixed $B,\mu,\eta,t$. Then
\begin{equation}\label{eq:shift}
 v_\times=1+(1-j)Q/4+O(Q^2),\qquad
 \Pi_c(J_2)=\frac{9E_{\rm sc}\omega^3Q^3}{128}\big[(1+j)^2+O(Q)\big].
\end{equation}
Indeed, $F_A-F_C=\omega(v-1-Q/4)+O(Q^2)$ for $v-1=O(Q)$, and $V=1+Q/2+O(Q^2)$. At the shifted crossing $\bar S_m=1-m\omega(1+j)Q/4+O(Q^2)$, so $w=(\bar S_1-\bar S_3)/2=\omega(1+j)Q/4+O(Q^2)$. Section~\ref{sec:asym} gives $\Pi_c/E_{\rm sc}=R(\bar S_1,\bar S_3)+O(Q^4)=9\omega Qw^2/8+O(Q^4)$. Thus pair energies of order $\alpha^4$ can move the crossing while a four-site term of order $\alpha^8$ can remove the intervening order. At the original $g_{AC}$, with $\Delta=(f_A-f_M)(g_{AC})$, $M$ alone minimizes precisely for $\Pi-\Delta<J_2<(\Delta-\Pi)/3$ whenever the three-family reduction holds there.

\section{Numerical results and analysis}\label{sec:3}

\subsection{Parameters, units, and exact reference values}\label{sec:3.1}

We use the reference parameter set
\begin{equation*}
B=\frac53,\quad \mu=a=t=1,\quad \delta=-\frac12,\quad
\eta=\frac12,\quad \mu_e=0. \tag{3.1}\label{eq:3.1}
\end{equation*}
In this section and the figures, $t_0$ is the fixed reference hopping amplitude. We set $t_0=1$, including when $t$ is varied. Equation~\eqref{eq:3.1} gives
\begin{equation*}
C_0=3,\quad C_1=\frac83,\quad C_{12}=\frac76,\quad C_{44}=1,\quad
\rho=\frac34,\quad \kappa_*=\frac1{18},\quad \alpha=\frac35. \tag{3.2}\label{eq:3.2}
\end{equation*}
The reference eigenstrain $\alpha=0.6$ lies outside the small-strain regime. Section~\ref{sec:3.7} describes the rescaling to small strains.

At \(g=1/10\), we have \(\lambda_g=3/25<\min(8/3,1/3)\) and obtain the exact bound
\begin{equation*}
\Delta_{\mathrm{weak}}=\frac12\left(\frac38-\frac{25}{72}\right)=\frac1{72}. \tag{3.3}\label{eq:3.3}
\end{equation*}
At \(g=3/10\), we obtain \(S_{\max}=21/20\), \(t^2+4g^2S_{\max}^2=13969/10000\), and
\begin{equation*}
\gamma_*=\frac9{\sqrt{13969}}-\frac1{18}>\frac{43}{2142}>0. \tag{3.4}\label{eq:3.4}
\end{equation*}
We have \(162^2=26244>13969\), giving positivity, and \(13969<119^2\), giving the strict rational lower bound. The additional convexity condition \(C_1-12g^2/t=119/75>0\) gives \(S_{\min}=1/3\). Monotonicity of \(\tau_E\) in \(\gamma_*\) then yields
\begin{equation*}
\tau_E>\frac{2(43/2142)(1/3)^2}{1+12(43/2142)/3}=\frac{43}{10413},
\qquad \tau_E\simeq0.00422789645527. \tag{3.5}\label{eq:3.5}
\end{equation*}
The strict inequalities can be verified by rational arithmetic independently of the numerical minimization.

\begin{figure}[!htbp]
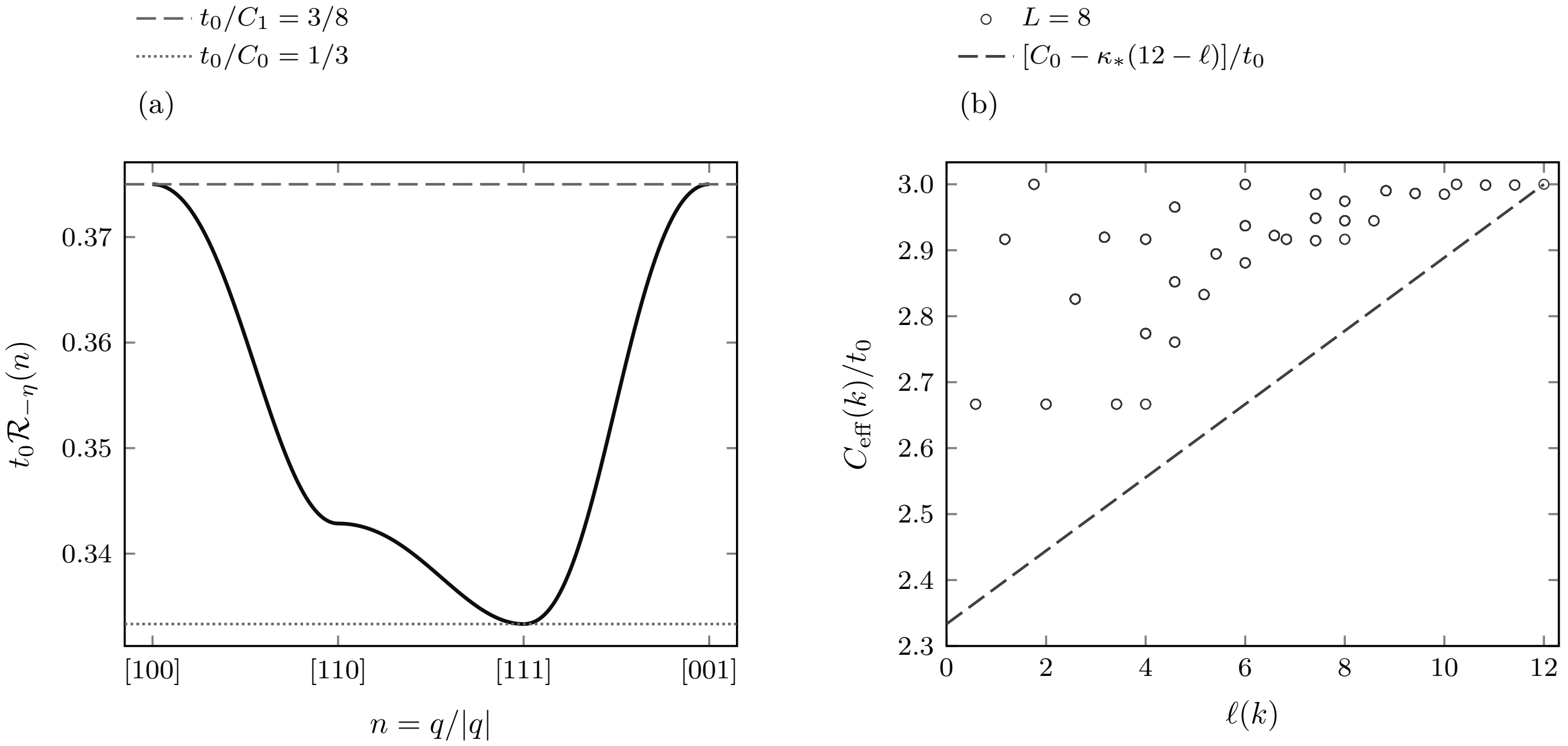

\centering
\begingroup
\resizebox{\linewidth}{!}{%

}%
\endgroup
\caption{Exact anisotropic response for the parameters in Eq.~\eqref{eq:3.1}. (a) Directional response \(t_0\mathcal R_{-\eta}(n)\), where \(\mathcal R_{-\eta}(n)=n^*\Gamma_{-\eta}(n)^{-1}n=r_{-\eta}(k)\) for \(n=q/|q|\), along the path \([100]\to[110]\to[111]\to[001]\) in direction space. The dashed and dotted lines mark the bounds \(t_0/C_1=3/8\) and \(t_0/C_0=1/3\), respectively. The path is continuous and includes directions beyond those accessible on any one finite periodic lattice. (b) Effective stiffness \(C_{\rm eff}(k)=1/r_{-\eta}(k)\) of the nonzero modes for \(L=8\) and the lower bound in Eq.~\eqref{eq:2.14}}\label{fig:5}
\end{figure}

Figure~\ref{fig:5} shows the exact anisotropic response and the bound~\eqref{eq:2.14} for the parameters in~\eqref{eq:3.1}.

\subsection{Minimization over all admissible volumetric strain fields}\label{sec:3.2}

Our implementation uses NumPy and SciPy, the exact symbol~\eqref{eq:1.11}, and the periodic differences in~\eqref{eq:1.6}. We apply \(R_{-\eta}^{-1}\) via a three-dimensional fast Fourier transform with the zero mode excluded. Writing \(E_b(e)=-E_e((De)_b)=\sqrt{t^2+g^2(De)_b^2}\), we obtain the analytical derivatives
\begin{align*}
\nabla H_\sigma(e)&=R_{-\eta}^{-1}e-a\sigma-D^*
\left(\frac{g^2(De)_b}{E_b(e)}\right)_b, \tag{3.6}\label{eq:3.6}\\
\nabla^2H_\sigma(e)&=R_{-\eta}^{-1}-D^*\operatorname{diag}
\left(\frac{g^2t^2}{E_b(e)^3}\right)D. \tag{3.7}\label{eq:3.7}
\end{align*}
The bond weight \(g^2/E_b\) in~\eqref{eq:2.27} becomes \(g^2t^2/E_b^3\) in the Hessian. The inequality \(0\leq g^2t^2/E_b^3\leq g^2/t\) implies
\begin{equation*}
\nabla^2H_\sigma(e)\succeq A_g\succeq\lambda I,\qquad
\lambda=C_1-\frac{12g^2}{t}. \tag{3.8}\label{eq:3.8}
\end{equation*}
For \(\lambda>0\), the functional is strongly convex on \(\mathcal E_0\), so its stationary point is the unique global mechanical minimizer for the prescribed chemical configuration. Selecting the chemical configuration requires a separate energy comparison.

A sharper computable lower bound is
\begin{equation*}
\lambda_F(L,g)=\min_{k\ne0}\left[r_{-\eta}(k)^{-1}-\frac{g^2}{t}\ell(k)\right]. \tag{3.9}\label{eq:3.9}
\end{equation*}
In fact $\lambda_F$ is the smallest eigenvalue of $A_g=\nabla^2 H_\sigma(0)$. Its sign distinguishes strong convexity ($\lambda_F>0$) from nonconvexity ($\lambda_F<0$). For~\eqref{eq:3.1}, \eqref{eq:3.8} guarantees strong convexity for $g<\sqrt2/3\simeq0.4714045208$. The exact threshold is $1/2$. Indeed, $\kappa_*\le C_0/12$ and~\eqref{eq:2.14} imply $r_{-\eta}(k)^{-1}\ge C_0\ell(k)/12$, with equality on $\chi$. Thus $A_g\succ0$ below $1/2$ and its checkerboard eigenvalue changes sign at $1/2$.

At $g=1/2$, the vanishing Hessian eigenvalue at $e=0$ rules out strong convexity. Strict convexity still holds. Indeed, apart from an additive constant, the functional is the sum of the positive semidefinite quadratic form associated with $A_g/2$, a linear term, and the bond contributions $g^2r^2/(2t)-\sqrt{t^2+g^2r^2}$. These contributions have strictly positive second derivatives for $r\ne0$, and $D$ is injective on $\mathcal E_0$.

Given a positive lower bound \(\lambda_0\) on the Hessian, the residual \(\mathbf d=\nabla H_\sigma(e)\) yields the a posteriori estimates
\begin{equation*}
\norm{e-e_\sigma}\leq\frac{\norm{\mathbf d}}{\lambda_0},\qquad
0\leq H_\sigma(e)-E_{\min}(\sigma)\leq\frac{\norm{\mathbf d}^2}{2\lambda_0}. \tag{3.10}\label{eq:3.10}
\end{equation*}
These estimates bound the error from terminating the optimization in exact arithmetic. Floating-point errors in evaluating the energy must be assessed separately. A small right-hand side in~\eqref{eq:3.10} alone cannot provide rigorous interval bounds for all reported digits.

The original calculations used the limited-memory Broyden--Fletcher--Goldfarb--Shanno (L-BFGS) algorithm with an analytic gradient and projection onto $\Ezero$. Newton refinement followed whenever the conjugate gradient solver returned a descent direction. For $\lambda\le0$ we tried five initial fields. The first was the previous solution or the purely elastic field. The others were $\pm S_*\chi$, zero and a random zero-mean field.

In the verification runs we used Newton iterations with conjugate gradient solves, preceded by L-BFGS in the nonconvex regime. For fixed $\sigma$, the lowest energy found in that regime gives an upper bound on the mechanical minimum.

Consider the single-mode configurations
\begin{equation*}
\zeta_m(x)=(-1)^{x_1+\cdots+x_m},\qquad m=1,2,3. \tag{3.11}\label{eq:3.11}
\end{equation*}
Here $\zeta_1=X_1$, $\zeta_2=X_1X_2$ and $\zeta_3=\chi$. When the mechanical minimizer is unique, translating by $y$ and multiplying by $\zeta_m(y)$ leaves it unchanged for $\sigma=\zeta_m$. Thus $e_{x+y}=\zeta_m(y)e_x$ and $e=S\zeta_m$. The source selects $S>0$. For $m=1,2,3$ the stiffness, energy per cell and stationarity equation are
\begin{align*}
C_m&=c_m=C_0-\eta\left(\frac1m-\frac13\right),\\
f_m(S)&=\frac{a^2}{2B}+\frac{C_mS^2}{2}-aS-m\sqrt{t^2+4g^2S^2}-(3-m)t,\\
C_mS&=a+\frac{4mg^2S}{\sqrt{t^2+4g^2S^2}}.\tag{3.12}\label{eq:3.12}
\end{align*}
Let $S_m=\arg\min_{S\ge0}f_m(S)$. In particular, $C_3=C_0$, $f_3=f_\chi$ and $S_3=S_*$. For $1\le v\le V$ the correspondence with the normalized quantities of Sect.~\ref{sec:local} is
\[
 S_m=\frac{a}{D_0}\bar S_m\quad(m=1,3),\qquad
 f_j=\frac{a^2}{2B}-3t+\frac{a^2}{D_0}F_j\quad(j=A,M,C).
\]
Here $f_A=f_1(S_1)$ and $f_C=f_3(S_3)=f_*$. The intermediate branch requires two amplitudes, as shown in Sect.~\ref{sec:3.4}.

\FloatBarrier
\subsection{Energies of chemical configurations and equilibrium volumetric strains}\label{sec:3.3}

We checked all 70 equiatomic configurations at $L=2$ for the 56 couplings in Fig.~\ref{fig:8}, seven configurations at $L=8$ for 44 couplings, and 45 neutral domains at $L=8,12,16,24$. Appendix~\ref{sec:C} describes the checks.

\begin{table}[!htbp]
\caption{Fully relaxed energy per cell \(E_{\min}(\sigma)/(Nt_0)\) at \(L=8\). The mechanical functional is strongly convex at all three coupling strengths. The random configuration was generated with the fixed seed specified in Appendix~\ref{sec:C.1}}\label{tab:1}
\centering\small
\begin{tabular}{lrrr}
\toprule
Configuration & \(g/t_0=0\) & \(0.1\) & \(0.3\)\\
\midrule
Alternating layers \(\zeta_1\) & \(-2.8875000000\) & \(-2.8903511409\) & \(-2.9162147436\)\\
Two-axis alternation \(\zeta_2\) & \(-2.8714285714\) & \(-2.8762570582\) & \(-2.9263052451\)\\
Checkerboard \(\chi\) & \(-2.8666666667\) & \(-2.8736024125\) & \(-2.9571642483\)\\
Two slabs of thickness \(L/2\) & \(-2.8875000000\) & \(-2.8882074423\) & \(-2.8942004314\)\\
Random equiatomic & \(-2.8717452234\) & \(-2.8753570142\) & \(-2.9114190445\)\\
\bottomrule
\end{tabular}
\end{table}

The two layered configurations in Table~\ref{tab:1} are degenerate at $g=0$. At $g=0.1$ the alternating layers minimize the energy globally by Theorem~\ref{th:classes}. At $g=0.3$ both Theorems~\ref{theorem:1} and~\ref{th:classes} select checkerboard order.

\begin{figure}[!htbp]
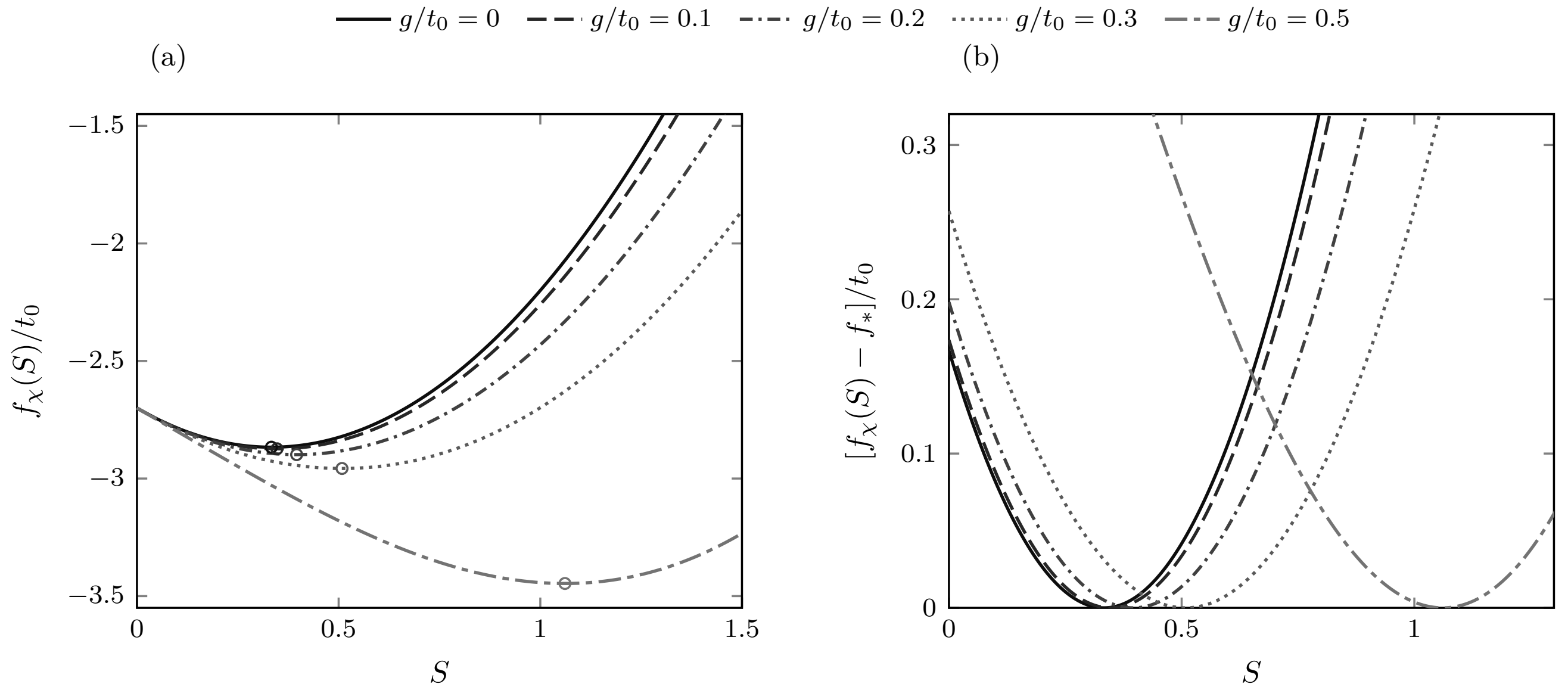

\centering
\begingroup
\resizebox{\linewidth}{!}{%

}%
\endgroup
\caption{Checkerboard energy from Eq.~\eqref{eq:2.7} for the reference parameter set. (a) Energy per cell \(f_\chi(S)/t_0\) for five values of \(g\). Markers indicate the computed minima. (b) Energy relative to the minimum of each curve, \([f_\chi(S)-f_*]/t_0\), for comparison of the energy profiles}\label{fig:6}
\end{figure}

At $g=0.1$, the energy per cell of the checkerboard configuration exceeds that of alternating layers by $0.0167487284\,t_0$ (Table~\ref{tab:2}). This difference exceeds the lower bound $t_0/72$. Figures~\ref{fig:6}, \ref{fig:7}, and~\ref{fig:8} show how increasing $g$ shifts the minimum of $f_\chi$ toward larger $S$ and changes the energetic ordering of the competing structures.

\begin{table}[!htbp]
\caption{Equilibrium amplitudes of single-mode configurations and reference energy differences. The amplitudes \(S_1\) and \(S_2\) correspond to alternating layers and to alternation along two axes, respectively}\label{tab:2}
\centering\small

}%
\endgroup
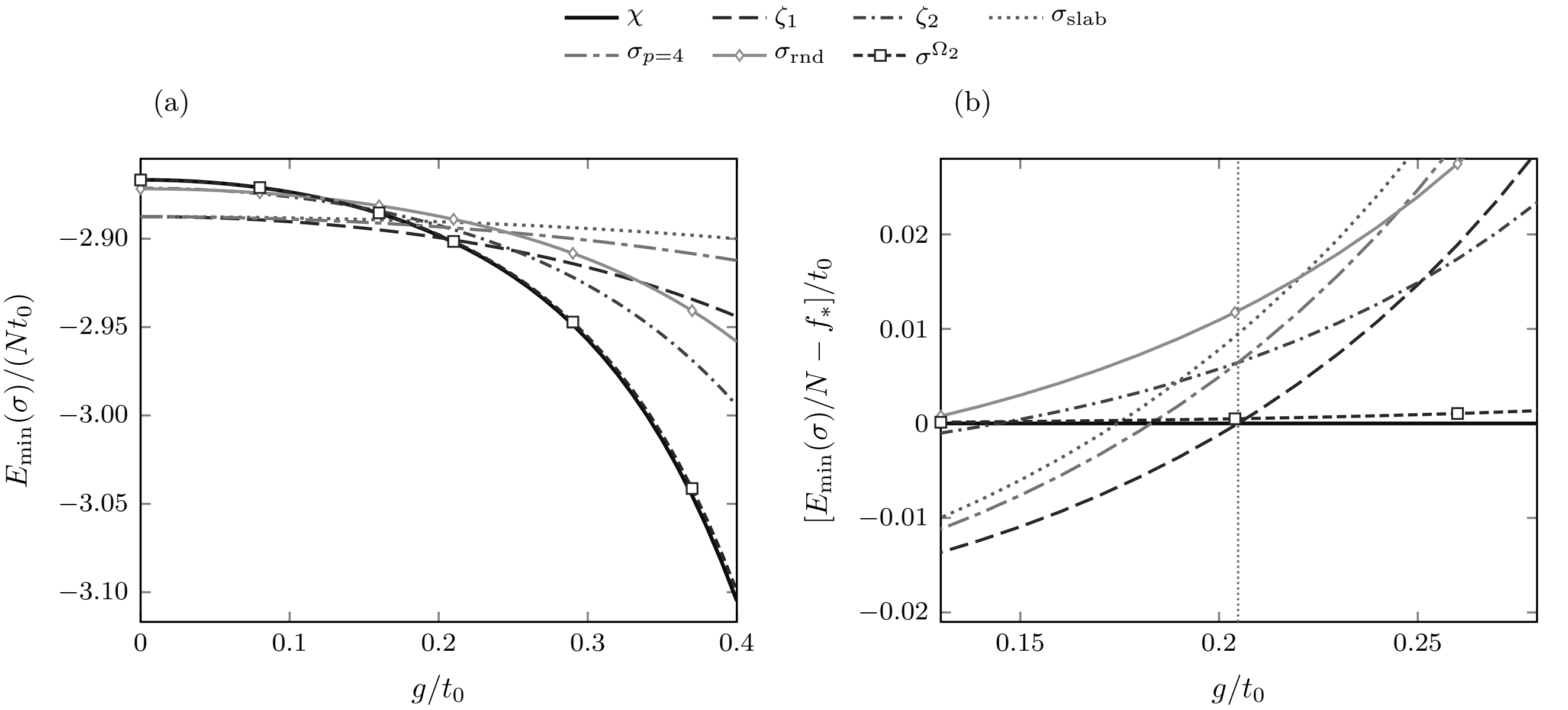
\caption{Chemical configurations on a periodic lattice with \(L=8\) after minimization over all admissible fields of volumetric strain \(e\). (a) Energies per cell. (b) Energy differences relative to the checkerboard configuration near the crossings. The configurations \(\zeta_1\) and \(\zeta_2\) alternate along one and two axes, respectively. The remaining labels denote layers two cells thick (\(\sigma_{p=4}\)), two slabs four cells thick (\(\sigma_{\mathrm{slab}}\)), a fixed random configuration (\(\sigma_{\mathrm{rnd}}\)), and a neutral \(2\times2\times2\) antiphase domain in a checkerboard background (\(\sigma^{\Omega_2}\)). The mechanical functional is strongly convex throughout the range of \(g\) shown. The vertical dotted line marks the pure-branch crossing \(g_{AC}\)}\label{fig:7}
\end{figure}

\begin{figure}[!htbp]
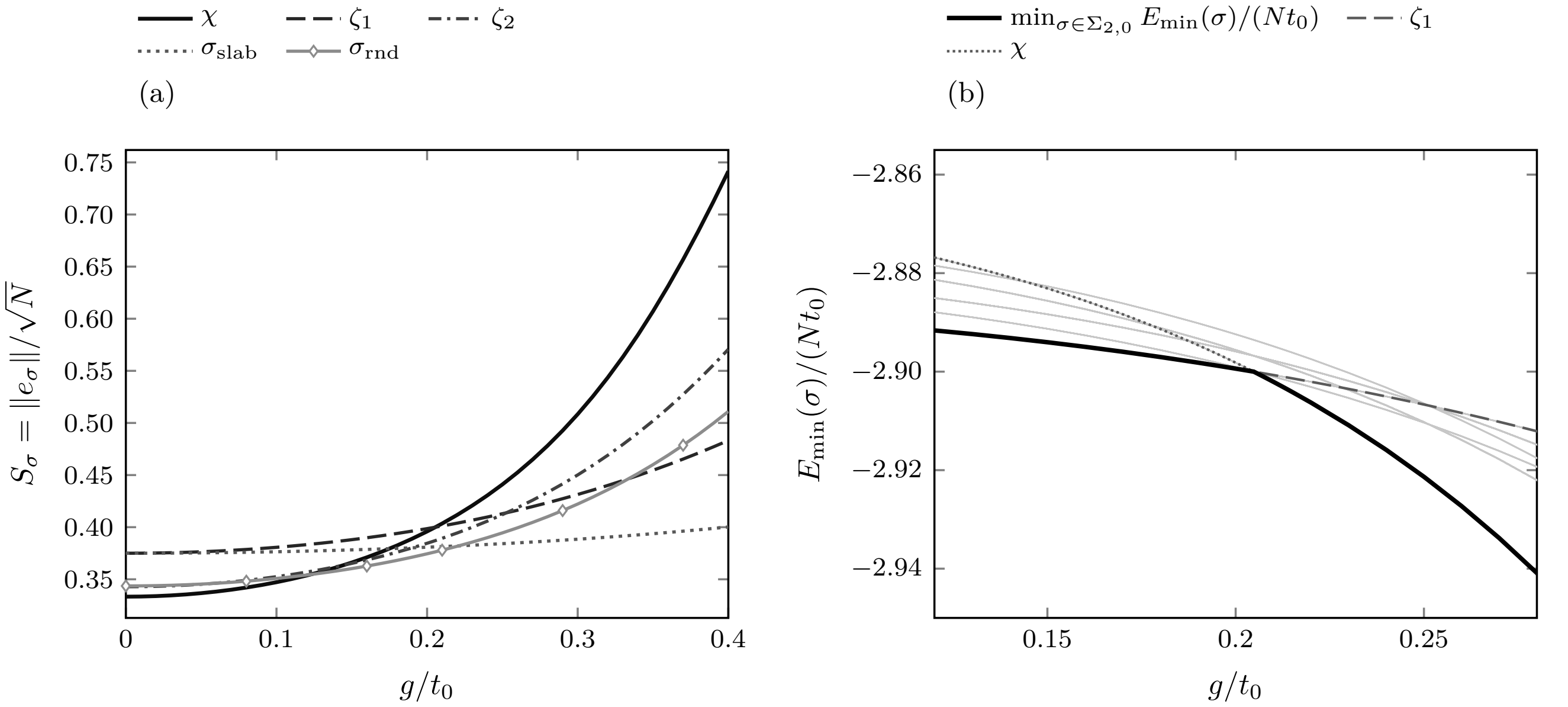

\centering
\begingroup
\resizebox{\linewidth}{!}{%

}%
\endgroup
\caption{Volumetric strain and configuration energies. (a) Root-mean-square volumetric strain for selected configurations at \(L=8\). (b) Energies of all 70 equiatomic configurations at \(L=2\). The thick solid line gives the minimum of the computed energies. The intermediate interval is too narrow to resolve at this scale}\label{fig:8}
\end{figure}

\FloatBarrier
\subsection{Transition thresholds and the intermediate regime}\label{sec:3.4}

For~\eqref{eq:3.1}, $W(g)>0$ for $0\le g<g_W=1/6$ and $\gamma_*(g)>0$ for $g>g_\gamma$, with
\begin{equation*}
g_W\simeq0.1666666667,\qquad g_\gamma\simeq0.24732367913493. \tag{3.13}\label{eq:3.13}
\end{equation*}
Neither threshold in Fig.~\ref{fig:9} is a transition. Both delimit the tests in Theorem~\ref{theorem:1}. Equation~\eqref{eq:2.26} gives an exact test. With $D_0=5/2$, $\omega=1/15$ and $Q=2/75$ in~\eqref{eq:groups}, Theorem~\ref{th:classes} applies for all $g>0$.

\begin{figure}[!htbp]
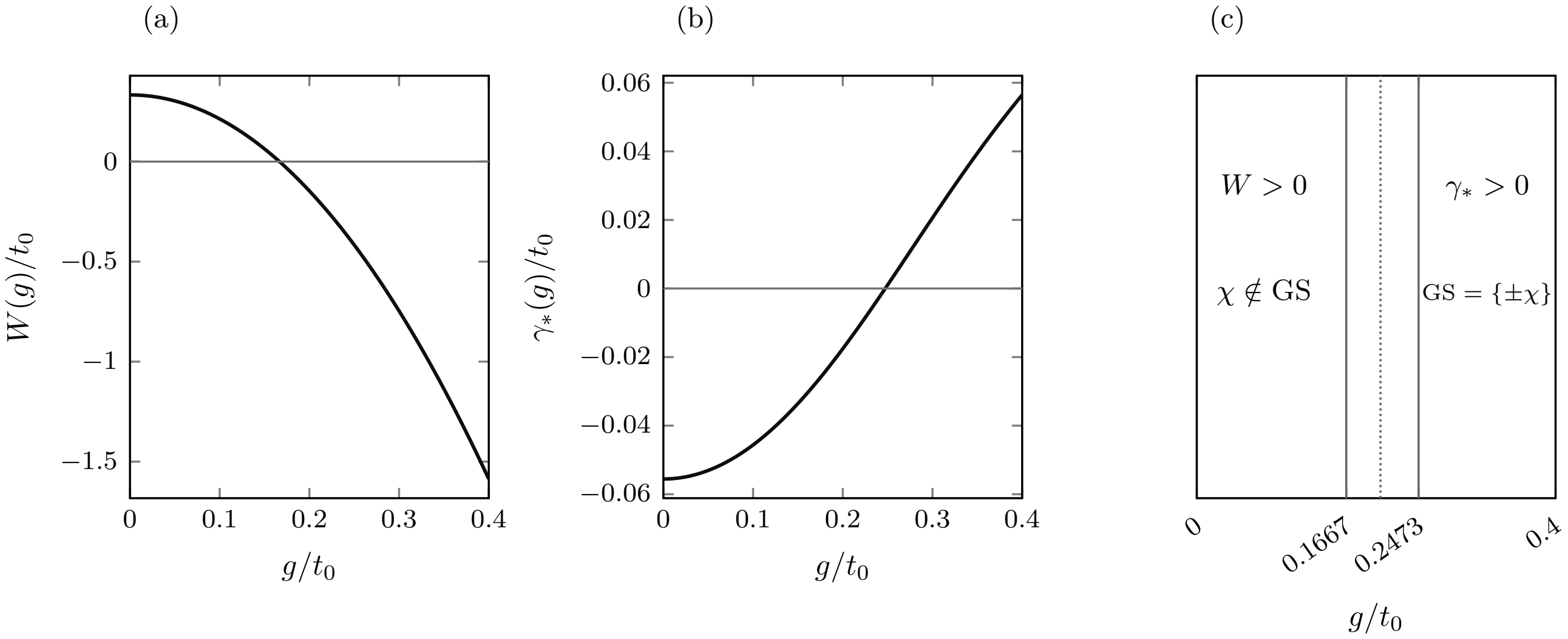

\centering
\begingroup
\resizebox{\linewidth}{!}{%

}%
\endgroup
\caption{Criteria for checkerboard order at fixed elastic parameters. (a) The exclusion criterion holds when \(W(g)>0\). (b) The selection criterion holds when \(\gamma_*(g)>0\). (c) The two regions covered by these sufficient conditions and the intervening region where neither condition applies. The dotted line in the intervening region marks the pure-branch crossing \(g_{AC}\). GS denotes the set of chemical ground states}\label{fig:9}
\end{figure}

With $X_i$ as in Sect.~\ref{sec:classes}, choose the representative of $\cM$ with all $\epsilon_i=1$,
\begin{equation*}
\sigma_{{\rm M},x}=\frac{X_1(x)+X_2(x)+X_3(x)-\chi_x}{2}
=\operatorname{sgn}\!\bigl(X_1(x)+X_2(x)+X_3(x)\bigr). \tag{3.14}\label{eq:3.14}
\end{equation*}
At $L=2$ the positive sites are the origin and its three neighbors. There are eight translates and 12 defective bonds per repeat cell. Translations, axis permutations and sign reversal split the 70 patterns into six orbits of sizes $6,8,24,24,6,2$.

For $1\le v\le V$, uniqueness and symmetry give the strain field of~\eqref{mixed}. In the original strain variables the amplitudes are $A_1=(a/D_0)x$ and $A_3=-(a/D_0)y$, so

\begin{equation*}
 e=A_1(X_1+X_2+X_3)+A_3\chi. \tag{3.15}\label{eq:3.15}
\end{equation*}
Imposing $e=S\sigma_{\mathrm M}$ would require $A_1=-A_3=S/2$. In each direction $|(De)_b|$ takes the values $2|A_1\pm A_3|$ on $N/2$ bonds each. The two-amplitude energy per cell is

\begin{align*}
\Phi_{\mathrm M}(A_1,A_3)={}&\frac{a^2}{2B}+\frac{3C_1A_1^2+C_0A_3^2}{2}
-\frac a2(3A_1-A_3)\\
&-\frac32\left[
\sqrt{t^2+4g^2(A_1+A_3)^2}+\sqrt{t^2+4g^2(A_1-A_3)^2}\right].
\tag{3.16}\label{eq:3.16}
\end{align*}

For $1\le v\le V$, $f_M=\min_{A_1,A_3}\Phi_{\mathrm M}(A_1,A_3)$. Of the three crossings in Table~\ref{tab:3} and Fig.~\ref{fig:10}, only $g_{AM}$ and $g_{MC}$ change the ground state. The interval has width $3.0891278336\times10^{-9}t_0$. The slope bounds in Sect.~\ref{sec:local} show that the gain per cell over the lower pure branch peaks at $g_{AC}$ (Fig.~S1, Online Resource~1), with
\[
 \Delta_M(g)=\min\{f_A(g),f_C(g)\}-f_M(g),\qquad
 \Delta_M(g_{AC})=f_A-f_M=f_C-f_M\simeq1.49324161885\times10^{-10}t_0.
\]
At 80-digit precision the residual $\|\nabla H_{\sigma_{\rm M}}\|_\infty$ was below $7\cdot10^{-74}t_0$ at all three crossings. The eight-site and two-amplitude energies agreed to within $9\cdot10^{-81}t_0$ per cell. Appendix~\ref{sec:C.2} gives independent rational bounds.

\begin{table}[!htbp]
\caption{Energy crossings for Eq.~\eqref{eq:3.1}. The displayed ratios have absolute errors below $5\times10^{-16}$. See the \texttt{base} row of \texttt{data/tab3\_crossings.csv} in Online Resource~1 for higher precision}\label{tab:3}

\centering\small
\begin{tabular}{@{}lrl@{}}
\toprule
Equal energies & $g/t_0$ & Minimizing families at the crossing\\
\midrule
\(f_A=f_M\) & \(0.204802240970333\) & $\cA\cup\cM$\\
\(f_A=f_C\) & \(0.204802243287184\) & $\cM$\\
\(f_M=f_C\) & \(0.204802244059461\) & $\cM\cup\cC$\\
\bottomrule
\end{tabular}
\end{table}

The small gain follows from the identity
\[
\Phi_{\mathrm M}(S/2,-S/2)=\frac34f_1(S)+\frac14f_3(S),
\]
where $f_1,f_3$ are defined in~\eqref{eq:3.12}. At $g_{AC}$ the minimum with a single amplitude exceeds $f_A=f_C$ by $2.8612323\times10^{-8}t_0$. Independent relaxation lowers the energy by $2.8761647\times10^{-8}t_0$. The small difference between these contributions is quantified by~\eqref{gain}.

All 26 parameter sets in Online Resource~1 satisfy Theorem~\ref{th:classes}. Varying $B,\mu,\eta,a,t$ individually by $\pm10\%$ gives widths ranging from $1.48656\times10^{-9}t_0$ to $6.08945\times10^{-9}t_0$. Reducing $a$ alone by factors of two, four and eight gives widths of $4.98541\times10^{-11}t_0$, $7.85366\times10^{-13}t_0$ and $1.22965\times10^{-14}t_0$. The dimensionless ratio $10^9[(g_{MC}-g_{AM})/t_0]/(a/t_0)^6$ thus rises from $3.08913$ to $3.19066$, $3.21686$ and $3.22346$, approaching the limit $3.22567$ in~\eqref{width}.

A $\pm1\%$ change in any one parameter shifts $g_{AC}$ by $2.3\cdot10^3$ to $3.35\cdot10^5$ times the original width. The interval persists in all ten cases, although at the original $g_{AC}$ either $A$ or $C$ now minimizes the energy.

\emph{Direct chemical interactions.} For the pair and square terms in~\eqref{eq:terms}, take $|J_2|\le10^{-5}t_0$. Then $4|J_2|<\delta_{\rm loc}$. The shifted pure energies cross in $0.2042\le g/t_0\le0.2054$, within $1<v<V$. At $K_4=0$, the widths for $J_2/t_0=-10^{-5},0,10^{-5}$ are respectively $1.85872$, $3.08913$ and $4.62730$ in units of $10^{-9}t_0$. At $J_2=0$, the square interaction closes the interval by~\eqref{eq:critical} at $K_{4,c}/t_0\simeq2.48873603\cdot10^{-11}$. At the original $g_{AC}$, taking $J_2=10^{-5}t_0$ with $K_4=0$ selects $C$, yet $M$ persists at lower $g$.

\begin{figure}[!htbp]
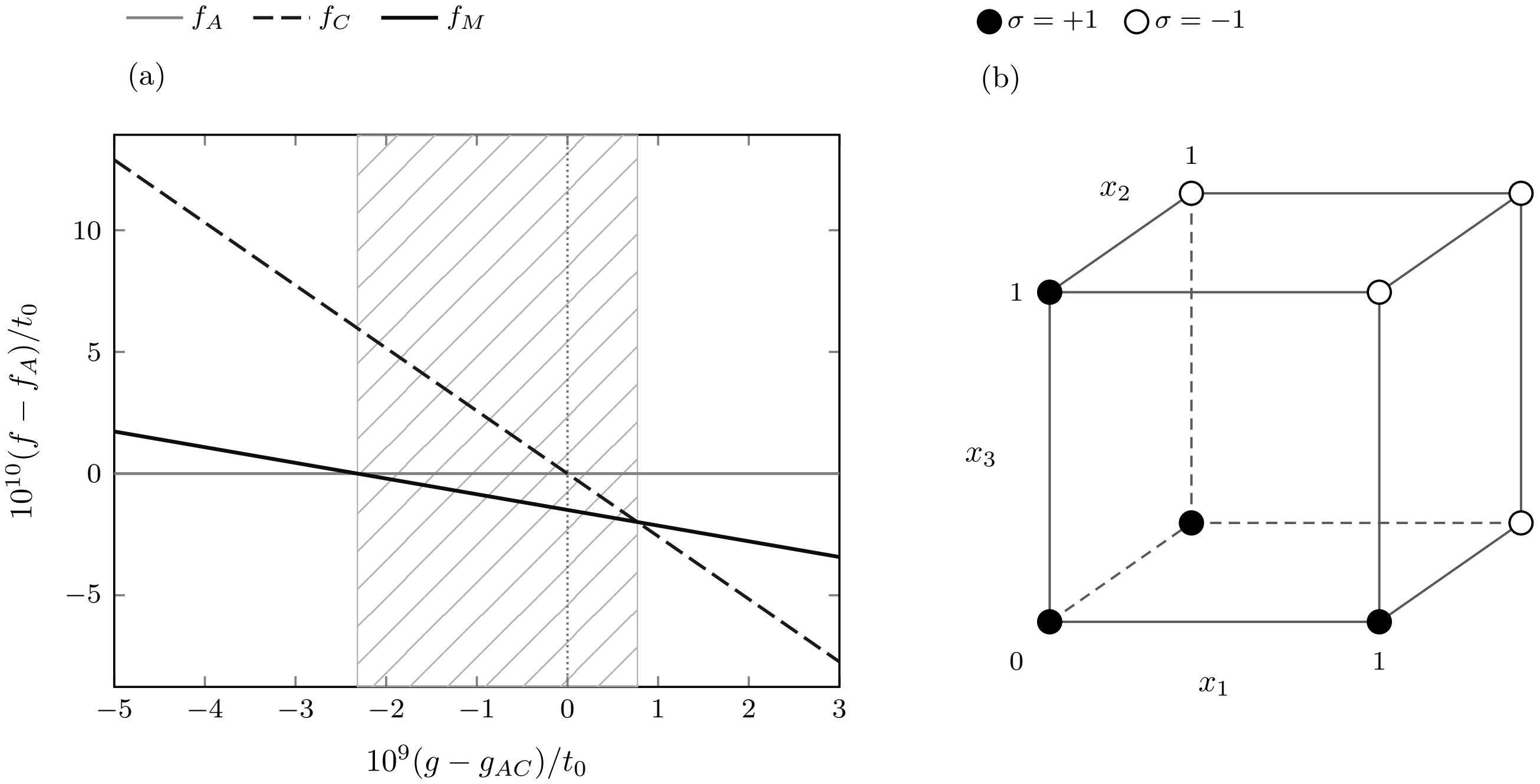

\centering
\begingroup
\resizebox{\linewidth}{!}{%

}%
\endgroup
\caption{Intermediate region for the parameters in Eq.~\eqref{eq:3.1}. (a) Energies per cell relative to $f_A$ for alternating layers (\(A\)), checkerboard order (\(C\)), and the intermediate configuration \(\sigma_{\mathrm M}\) (\(M\)) near \(g_{AC}/t_0\simeq0.204802243287184\). Hatching marks the interval of global minimality of $M$ on every even torus. The crossing at $g_{AC}$ lies strictly inside it. (b) Values of the occupation variable at the eight sites in one repeat cell of \(\sigma_{\mathrm M}\). The energy calculation includes the multiplicity of bonds under periodic boundary conditions}\label{fig:10}
\end{figure}

\FloatBarrier
\Needspace{13\baselineskip}
\begin{proposition}[Intermediate ground state]\label{prop:interval}
For the parameters in~\eqref{eq:3.1}, every even $L$ and every

\begin{equation*}
 \xi=\frac{g}{t_0}\in[\xi_-,\xi_+]=[0.204802240971,\,0.204802244059]
 \tag{3.17}\label{eq:3.17}
\end{equation*}
the chemical ground states are precisely the eight translates of~\eqref{eq:3.14}. For $L=2$ the excess energy of every other configuration exceeds $10^{-14}t_0$ per cell.

\end{proposition}
\nopagebreak[4]
\begin{proof}
Theorem~\ref{th:classes} and the enclosures in Table~\ref{tab:3} prove the first claim. For the independent gap estimate at $L=2$ set $t_0=1$ and write $\mathcal G_\sigma(\xi)=E_{\min}(\sigma)/(Nt_0)$ at $g=\xi t_0$. This function is concave in $\xi$, since it is an infimum of sums of negative norms $-\|(1,\xi(De)_b)\|$ plus terms independent of $\xi$.

To bound \(\mathcal G_{\sigma_{\mathrm M}}\) from above, we use the same trial field~\eqref{eq:3.15} throughout the interval, with amplitudes
\begin{equation*}
 A_1=\frac{1999125477}{10^{10}},\qquad A_3=-\frac{1997374101}{10^{10}}.
 \tag{3.18}\label{eq:3.18}
\end{equation*}
For any positive integer \(\mathcal N\) (here \(10^{45}\)), \(z\in\mathbb Q\), \(z\ge0\), and \(j=\lfloor\sqrt{\lfloor \mathcal{N}^2z\rfloor}\rfloor\), we have
\begin{equation*}
 \frac j{\mathcal N}\le\sqrt z<\frac{j+1}{\mathcal N}. \tag{3.19}\label{eq:3.19}
\end{equation*}
Choose the rational expansion point \(c=2048022433/10^{10}\) and \(d_\pm=A_1\pm A_3\). For \(d=d_\pm\), let \(q_d\) denote the upper bound in~\eqref{eq:3.19} for \(\sqrt{1+4d^2c^2}\). The Cauchy--Schwarz inequality gives \(\sqrt{1+4d^2\xi^2}\ge(1+4d^2c\xi)/q_d\), since the numerator is positive. Equation~\eqref{eq:3.16} then gives the affine upper bound
\[
 \mathcal G_{\sigma_{\mathrm M}}(\xi)\le U(\xi):=
 \frac3{10}+\frac{8A_1^2+3A_3^2}2-\frac{3A_1-A_3}2
 -\frac32\sum_{d\in\{d_+,d_-\}}\frac{1+4d^2c\xi}{q_d}.
\]
Since \(8/3-12\xi_+^2>0\), Eq.~\eqref{eq:3.12} applies to the six configurations of alternating layers and the two checkerboard configurations. For \(m=1,3\), the bound \(f_m''\ge\lambda_m=C_m-4m\xi^2>0\) yields
\begin{equation*}
 \min f_m\ge f_m(s_m)-\frac{|f_m'(s_m)|^2}{2\lambda_m},\qquad
 s_1=\frac{3998246392}{10^{10}},\quad s_3=\frac{3994761821}{10^{10}}.
 \tag{3.20}\label{eq:3.20}
\end{equation*}
We use the upper bound on the square root in the negative term of \(f_m\). To bound \(|f_m'|\), we substitute each bound on the square root and take the larger absolute value. At \(g=ct_0\) exact rational comparison gives
\begin{equation*}
 f_A-U(c)>\frac{14}{10^{11}},\qquad f_C-U(c)>\frac{14}{10^{11}}.
 \tag{3.21}\label{eq:3.21}
\end{equation*}

For the other 54 configurations at $L=2$ use the Walsh weights of Sect.~\ref{sec:local},
$\sigma_I=\mean_b\sigma_b W_I(b)$ and $w_m=\sum_{|I|=m}\sigma_I^2$. Equiatomic composition gives $w_0=0$.

The quadratic bound \(\sqrt{1+y^2}\le1+y^2/2\) and minimization over the modes give
\begin{equation*}
 \mathcal G_\sigma(\xi)\ge\frac3{10}-3-\frac12\sum_{m=1}^3\frac{w_m}{C_m-4m\xi^2}.
 \tag{3.22}\label{eq:3.22}
\end{equation*}
All denominators are positive. Enumerating all choices of four positive signs among eight sites yields, for these 54 configurations, the weight triples \((1/2,1/2,0)\), \((1/4,1/2,1/4)\), and \((0,1,0)\) with multiplicities \(24,24,6\), respectively. Equations~\eqref{eq:3.19}, \eqref{eq:3.20}, and~\eqref{eq:3.22} give the following strict lower bounds on \(\mathcal G_\sigma-U\) at the two endpoints.
\[
\begin{array}{c|ccc}
 & \text{Alternating layers}&\text{Checkerboard}&\text{Other 54}\\ \hline
 \xi_-&4\cdot10^{-14}&5\cdot10^{-10}&3\cdot10^{-3}\\
 \xi_+&10^{-10}&8\cdot10^{-14}&3\cdot10^{-3}
\end{array}
\]
Since \(\mathcal G_\sigma-U\) is concave, we have \(\mathcal G_\sigma-\mathcal G_{\sigma_{\mathrm M}}\ge \mathcal G_\sigma-U>10^{-14}\) throughout the interval for each of the 62 competitors. The eight translates have equal energies.
\end{proof}
For any even $L$ on~\eqref{eq:3.17}, $\sigma\notin\cM$ implies $E_{\min}(\sigma)-N f_M> t_0\min(10^{-14}N,2.1\cdot10^{-4})$. The pure families retain their per-cell gaps. Every other competitor contains a non-odd cube, so Corollary~\ref{cor:local} applies.

\FloatBarrier
\subsection{Behavior beyond the convex regime}\label{sec:3.5}

For \(g>0.5\), the Hessian at \(e=0\) has a negative direction, confirming the nonconvexity of the original mechanical functional. Starting from a symmetric initial guess, an iteration may remain in an invariant subspace and converge to a saddle point (Fig.~\ref{fig:11}). For example, for alternating layers at \(L=8\) and \(g=0.6\), the stationary profile \(e=S_1\zeta_1\) has energy \(-3.0548994175\,t_0\) per cell and the smallest eigenvalue of the Hessian is \(-0.5829956005\,t_0\). Minimization from other initial guesses gives a lower energy of \(-3.1374888739\,t_0\) per cell, a root-mean-square volumetric strain of \(0.9201620993\), and a positive smallest Hessian eigenvalue of \(0.9204481142\,t_0\).

The saddle can be verified analytically. With $t_0=1$ and $g=0.6$, put $S=S_1$ in~\eqref{eq:3.12}. Then $S\le(1+2g)/C_1=33/40$ and $E=\sqrt{1+4g^2S^2}<3/2$. The Hessian eigenvalues along $\chi$ and $\zeta_1$ are $C_0-8g^2-4g^2/E^3<0$ and $C_1-4g^2/E^3>0$, respectively.

The same source has at least two strict local minima. The gradient preserves the span of $\zeta_1,\chi$ because every bond force is odd under simultaneous reversal of the two signs. For the two-mode field $e=s_{\rm A}\zeta_1+s_{\rm C}\chi$, the energy per cell at $(s_{\rm A},s_{\rm C})=(0.489,0.7795)$ is below $-3.1374$ and the gradient with respect to the amplitudes has norm below $7\cdot10^{-5}$ (Online Resource~1). In the amplitude ball of radius $0.01$, $s_{\rm C}\ge0.7695$. The two transverse bond weights in the Hessian are below $0.143$ and the axial weight is at most $0.36$. Thus the full Hessian is bounded below by $[8/3-4(0.36+2\cdot0.143)]I\succ0.08 I$. The quadratic lower bound on the boundary exceeds the central energy because $0.08(0.01)/2>7\cdot10^{-5}$. The interior minimizer is stationary in the full space. A transverse translation reverses $s_{\rm C}$ and gives a second minimum. Neither argument asserts global mechanical optimality for this source. Theorem~\ref{theorem:1} selects the checkerboards globally.

\begin{figure}[!htbp]
\centering
\begingroup
\resizebox{\linewidth}{!}{%
\begin{tikzpicture}[font=\fontsize{9}{11}\selectfont]
\begin{groupplot}[
  group style={group size=2 by 1,horizontal sep=1.65cm},
  width=.39\linewidth,height=.33\linewidth,scale only axis,
  axis lines=box,axis line style={line width=.65pt},
  tick align=inside,tick pos=both,
  major tick length=3.2pt,minor tick length=1.8pt,
  tick style={line width=.65pt},
  tick label style={font=\fontsize{8.2}{10}\selectfont},
  label style={font=\fontsize{9.5}{11.5}\selectfont},
  title style={at={(0,1)},anchor=south west,yshift=3pt},
  legend style={draw=none,fill=none,font=\fontsize{8}{10}\selectfont,
    /tikz/every even column/.append style={column sep=6pt}},
  legend cell align=left,
  scaled ticks=false,
]
\nextgroupplot[
  title={(a)},xmin=-.4,xmax=3.4,ymin=-4.08300919954756,ymax=-2.8649908022754733,
  xtick={0,1,2,3},xticklabels={$\chi$,$\zeta_1$,$\sigma_{\rm slab}$,$\sigma_{\rm rnd}$},
  ytick={-4.0,-3.8,-3.6,-3.4,-3.2,-3.0},ylabel={$H_\sigma(e_{\rm stat})/(Nt_0)$},
  yticklabel style={/pgf/number format/fixed,/pgf/number format/precision=1,/pgf/number format/zerofill},
  legend style={at={(1.12,1.155)},anchor=south},legend columns=5,
]
\addplot[only marks,mark=*,mark size=1.67pt,black!95,mark options={line width=.65pt,solid,fill=white}] coordinates {
  (-0.18,-4.027644726944283)
  (0.82,-3.054899417537779)
  (1.82,-2.92035527487875)
  (2.82,-3.243418688803299)
};
\addlegendentry{$e_0^{(1)}$}
\addplot[only marks,mark=square*,mark size=1.67pt,black!95,mark options={line width=.65pt,solid,fill=white}] coordinates {
  (-0.09,-4.027644726944284)
  (0.91,-3.1374888739275084)
  (1.91,-3.099262512463436)
  (2.91,-3.243418688803299)
};
\addlegendentry{$e_0^{(2)}$}
\addplot[only marks,mark=triangle*,mark size=1.67pt,black!95,mark options={line width=.65pt,solid,fill=white}] coordinates {
  (0,-4.027644726944281)
  (1,-3.1374888739275084)
  (2,-3.099262512463436)
  (3,-3.243418688803299)
};
\addlegendentry{$e_0^{(3)}$}
\addplot[only marks,mark=x,mark size=1.67pt,black!95,mark options={line width=.65pt,solid}] coordinates {
  (0.09,-4.027644726944283)
  (1.09,-3.054899417537779)
  (2.09,-2.92035527487875)
  (3.09,-3.243418688803299)
};
\addlegendentry{$e_0^{(4)}$}
\addplot[only marks,mark=square*,mark size=1.67pt,black!95,mark options={line width=.65pt,solid,fill=white,rotate=45}] coordinates {
  (0.18,-4.027644726944283)
  (1.18,-3.1374888739275075)
  (2.18,-3.0992625124634356)
  (3.18,-3.243418688803299)
};
\addlegendentry{$e_0^{(5)}$}
\nextgroupplot[
  title={(b)},xmin=-.4,xmax=3.4,ymin=-1.4839778326827995,ymax=2.563534486338782,
  xtick={0,1,2,3},xticklabels={$\chi$,$\zeta_1$,$\sigma_{\rm slab}$,$\sigma_{\rm rnd}$},
  ytick={-1,-.5,0,.5,1,1.5,2,2.5},ylabel={$\lambda_{\min}(\nabla^2H_\sigma|_{\mathcal E_0})/t_0$},
  yticklabel style={/pgf/number format/fixed,/pgf/number format/precision=1,/pgf/number format/zerofill},
]
\path[pattern={Lines[angle=45,distance=8.485281374pt,line width=.52pt]},pattern color=black!30]
  (axis cs:-.4,-1.4839778326827995) rectangle (axis cs:3.4,0);
\addplot[black!80,line width=.7pt,forget plot] coordinates {
  (-0.4,0)
  (3.4,0)
};
\addplot[only marks,mark=*,mark size=1.67pt,black!95,mark options={line width=.65pt,solid,fill=white}] coordinates {
  (-0.18,2.3795566536559827)
  (0.82,-0.5829956005084943)
  (1.82,-1.198095576925101)
  (2.82,0.13368441270973927)
};
\addplot[only marks,mark=square*,mark size=1.67pt,black!95,mark options={line width=.65pt,solid,fill=white}] coordinates {
  (-0.09,2.3795566536559827)
  (0.91,0.9204481141682633)
  (1.91,1.4290787533479374)
  (2.91,0.13368441270974507)
};
\addplot[only marks,mark=triangle*,mark size=1.67pt,black!95,mark options={line width=.65pt,solid,fill=white}] coordinates {
  (0,2.3795566536559827)
  (1,0.9204481141682586)
  (2,1.4290787533479363)
  (3,0.13368441270975961)
};
\addplot[only marks,mark=x,mark size=1.67pt,black!95,mark options={line width=.65pt,solid}] coordinates {
  (0.09,2.3795566536559827)
  (1.09,-0.5829956005083572)
  (2.09,-1.1980955768758959)
  (3.09,0.1336844127097737)
};
\addplot[only marks,mark=square*,mark size=1.67pt,black!95,mark options={line width=.65pt,solid,fill=white,rotate=45}] coordinates {
  (0.18,2.3795566536559805)
  (1.18,0.9204481141682678)
  (2.18,1.4290787533479394)
  (3.18,0.13368441270975565)
};
\end{groupplot}
\end{tikzpicture}
}%
\endgroup
\caption{Five initial strain fields in the nonconvex regime at \(L=8\) and \(g/t_0=0.6\). The starting fields \(e_0^{(j)}\), indexed by \(j\), are (1) the purely elastic solution \(aR_\delta\sigma\), (2) \(+S_*\chi\), (3) \(-S_*\chi\), (4) the zero field, and (5) a random field with zero mean. (a) Energies per cell at the resulting stationary points \(e_{\rm stat}\). (b) Smallest eigenvalue of the Hessian on the zero-mean subspace. Hatching indicates negative values. A symmetric initial field for a layered configuration can lead to a saddle point. The configurations are \(\chi\), \(\zeta_1\), two slabs, and a fixed random configuration}\label{fig:11}
\end{figure}
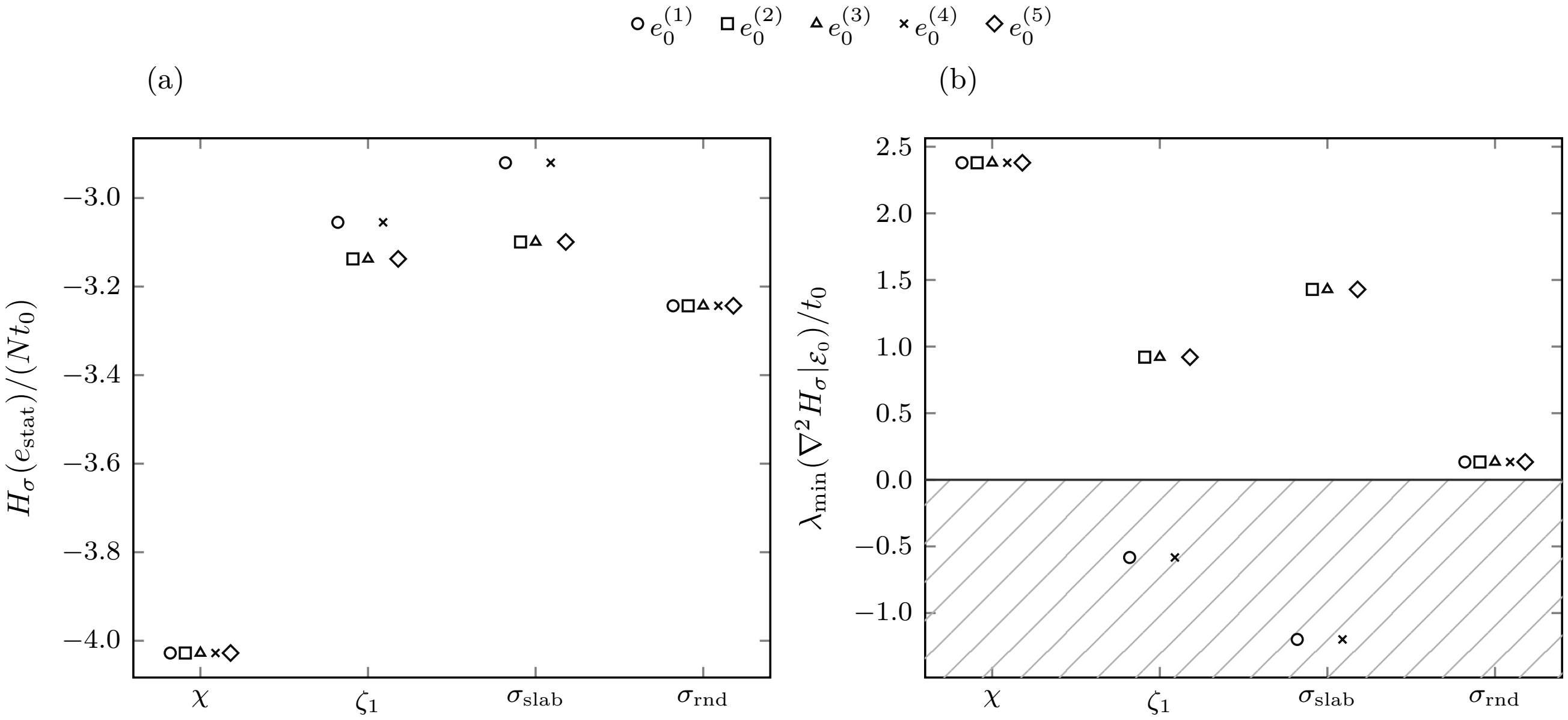

\subsection{Neutral defects, boundary energy, and strain relaxation}\label{sec:3.6}

We studied defects at $g=0.3$. At this coupling, Theorem~\ref{theorem:1} determines the ground state, and~\eqref{eq:3.8} guarantees a unique mechanical minimizer for each $\sigma$. We considered cubes of even side length, periodic slabs, a pair of adjacent sites with reversed signs, and two separated cubes. In each case we verified compositional neutrality and the identity $B_{\mathrm{bad}}=|\partial\Omega|$.

We distinguish two initial mechanical states. If the chemical signs are reversed while the strain field of the perfect checkerboard crystal remains frozen at \(e^{\mathrm{frozen}}=S_*\chi\), the excess energy is
\begin{equation*}
H_{\sigma^\Omega}(S_*\chi)-Nf_*=2aS_*|\Omega|. \tag{3.23}\label{eq:3.23}
\end{equation*}
For comparison we reverse the strain along with the occupations and take $e^{\mathrm{trial}}=S_*\sigma^\Omega$. The relaxed field is $e^{\mathrm{rel}}=e_{\sigma^\Omega}$. Table~\ref{tab:4} reports the corresponding excess energies $\Delta E^{\mathrm{trial}}=H_{\sigma^\Omega}(e^{\mathrm{trial}})-Nf_*$ and $\Delta E^{\mathrm{rel}}=E_{\min}(\sigma^\Omega)-Nf_*$. Equation~\eqref{eq:1.19} gives the displacements in both cases.

\begin{table}[!htbp]
\caption{Neutral cubic domains at \(L=12\) and \(g/t_0=0.3\). A cube of side length \(d\) contains \(|\Omega|=d^3\) sites and has \(B_{\mathrm{bad}}=6d^2\) defective bonds. The trial and relaxed energies are measured relative to the perfect checkerboard. All energies are in units of \(t_0\)}\label{tab:4}
\centering\small
\begin{tabular}{rrrrrr}
\toprule
\(d\) & \(B_{\mathrm{bad}}\) & \(\Delta E^{\mathrm{trial}}\) & \(\Delta E^{\mathrm{rel}}\) & \(\tau_E B_{\mathrm{bad}}\) & \(\Delta E^{\mathrm{rel}}/B_{\mathrm{bad}}\)\\
\midrule
2 & 24 & 1.009537847 & 0.879660201 & 0.101469515 & 0.036652508\\
4 & 96 & 3.926639709 & 3.575695298 & 0.405878060 & 0.037246826\\
6 & 216 & 8.823344060 & 8.124536337 & 0.913225634 & 0.037613594\\
8 & 384 & 15.681318538 & 14.518644998 & 1.623512239 & 0.037808971\\
10 & 600 & 24.767417671 & 22.858531464 & 2.536737873 & 0.038097552\\
\bottomrule
\end{tabular}
\end{table}

For the \(6^3\) cube on the lattice with \(L=12\), full relaxation reduces the excess energy by \(0.698807723\,t_0\) relative to the trial profile. Freezing the perfect checkerboard field would give an initial excess energy of \(219.624906412\,t_0\).

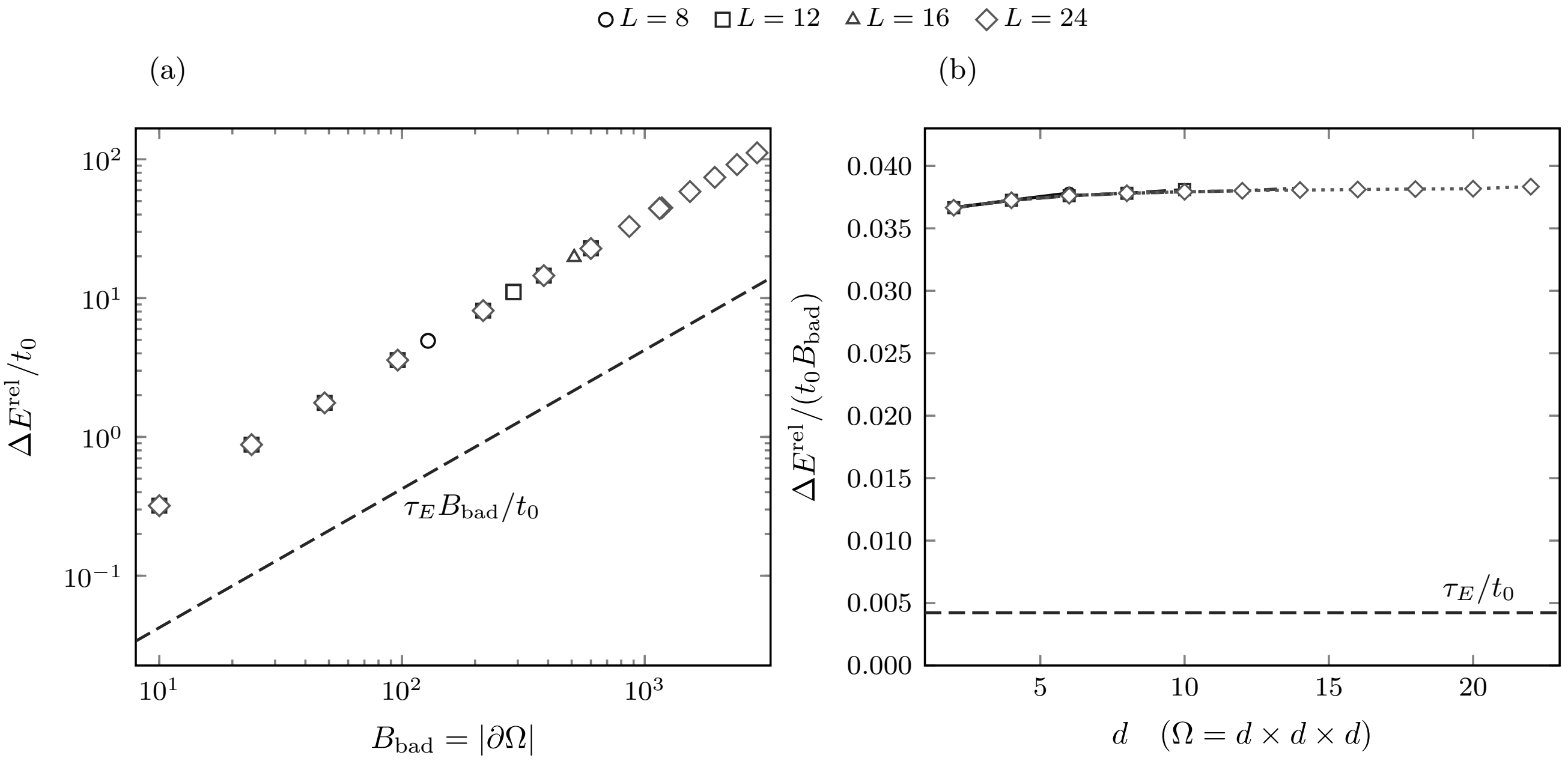
\begin{figure}[!htbp]
\centering
\begingroup
\resizebox{\linewidth}{!}{%
\begin{tikzpicture}[font=\fontsize{9}{11}\selectfont]
\begin{groupplot}[
  group style={group size=2 by 1,horizontal sep=1.65cm},
  width=.39\linewidth,height=.33\linewidth,scale only axis,
  axis lines=box,axis line style={line width=.65pt},
  tick align=inside,tick pos=both,
  major tick length=3.2pt,minor tick length=1.8pt,
  tick style={line width=.65pt},
  tick label style={font=\fontsize{8.2}{10}\selectfont},
  label style={font=\fontsize{9.5}{11.5}\selectfont},
  title style={at={(0,1)},anchor=south west,yshift=3pt},
  legend style={draw=none,fill=none,font=\fontsize{8}{10}\selectfont,
    /tikz/every even column/.append style={column sep=6pt}},
  legend cell align=left,
  scaled ticks=false,
]
\nextgroupplot[
  title={(a)},xmode=log,ymode=log,
  xmin=8,xmax=3300,ymin=.02256027098055614,ymax=166.91090082187839,
  xtick={10,100,1000},ytick={.1,1,10,100},
  minor x tick num=8,minor y tick num=8,
  xlabel={$B_{\rm bad}=|\partial\Omega|$},ylabel={$\Delta E^{\rm rel}/t_0$},
  legend style={at={(1.12,1.155)},anchor=south},legend columns=4,
]
\addplot[only marks,mark=*,mark size=2.061552812808830274910704928pt,black!95,mark options={fill=white,line width=.65pt}] coordinates {
  (24,0.8796658107835356)
  (96,3.576117914461065)
  (216,8.168941860403038)
  (128,4.93370207594694)
  (128,4.918163018789073)
  (10,0.3196346277700286)
  (48,1.7594643891200121)
};
\addlegendentry{$L=8$}
\addplot[only marks,mark=square*,mark size=2.121320343559642573202533086pt,black!85,mark options={fill=white,line width=.65pt}] coordinates {
  (24,0.879660200811486)
  (96,3.575695297507991)
  (216,8.124536337071731)
  (384,14.518644998366653)
  (600,22.85853146371028)
  (288,11.1008350028942)
  (288,11.065755635568166)
  (288,11.06563381668093)
  (10,0.31963653169350437)
  (48,1.7593243227911444)
};
\addlegendentry{$L=12$}
\addplot[only marks,mark=triangle*,mark size=2.179449471770336776118490992pt,black!75,mark options={fill=white,line width=.65pt}] coordinates {
  (24,0.8796600997666246)
  (96,3.575687462622227)
  (216,8.124503756496779)
  (384,14.517982075238251)
  (600,22.755735681257647)
  (864,32.838754424494255)
  (1176,44.94867566813264)
  (512,19.73481778259702)
  (512,19.67245456296223)
  (512,19.67225705266719)
  (10,0.31963681363231444)
  (48,1.7593205513821886)
};
\addlegendentry{$L=16$}
\addplot[only marks,mark=square*,mark size=2.236067977499789696409173668pt,black!65,mark options={fill=white,line width=.65pt,rotate=45}] coordinates {
  (24,0.8796600922432845)
  (96,3.575686869873607)
  (216,8.12449753164401)
  (384,14.51796292133804)
  (600,22.755714479768358)
  (864,32.83774682449439)
  (1176,44.7640569138166)
  (1536,58.534647108732315)
  (1944,74.14947173270775)
  (2400,91.61049911333976)
  (2904,111.33063427617162)
  (1152,44.40334001083829)
  (1152,44.263022766630456)
  (1152,44.26257881715719)
  (10,0.31963688840914983)
  (48,1.7593201956551638)
};
\addlegendentry{$L=24$}
\addplot[black!85,line width=.9pt,dash pattern=on 5pt off 2.2pt,no marks,forget plot] coordinates {
  (8,0.033823171642131396)
  (3500,14.79763759343248575)
};
\node[anchor=base west] at (axis cs:90,0.2739676903012643076) {$\tau_E B_{\rm bad}/t_0$};
\nextgroupplot[
  title={(b)},xmin=1,xmax=23,ymin=0,ymax=.043,
  xtick={5,10,15,20},ytick={0,.005,.010,.015,.020,.025,.030,.035,.040},
  yticklabel style={/pgf/number format/fixed,/pgf/number format/precision=3,/pgf/number format/zerofill},
  xlabel={$d\quad(\Omega=d\times d\times d)$},ylabel={$\Delta E^{\rm rel}/(t_0 B_{\rm bad})$},
]
\addplot[black!95,line width=1pt,solid,mark=*,mark size=1.7pt,mark options={fill=white,solid,line width=.6pt}] coordinates {
  (2,0.03665274211598065)
  (4,0.037251228275636095)
  (6,0.037819175279643694)
};
\addplot[black!85,line width=1pt,dash pattern=on 6pt off 2.4pt,mark=square*,mark size=1.7pt,mark options={fill=white,solid,line width=.6pt}] coordinates {
  (2,0.03665250836714525)
  (4,0.037246826015708244)
  (6,0.037613594153109865)
  (8,0.03780897134991316)
  (10,0.03809755243951713)
};
\addplot[black!75,line width=1pt,dash pattern=on 4pt off 1.8pt on 1pt off 1.8pt,mark=triangle*,mark size=1.7pt,mark options={fill=white,solid,line width=.6pt}] coordinates {
  (2,0.03665250415694269)
  (4,0.03724674440231487)
  (6,0.03761344331711472)
  (8,0.03780724498759961)
  (10,0.03792622613542941)
  (12,0.03800781762094242)
  (14,0.03822166298310598)
};
\addplot[black!65,line width=1pt,dash pattern=on 1.1pt off 1.7pt,mark=square*,mark size=1.7pt,mark options={fill=white,solid,line width=.6pt,rotate=45}] coordinates {
  (2,0.036652503843470186)
  (4,0.037246738227850074)
  (6,0.0376134144983519)
  (8,0.03780719510765115)
  (10,0.03792619079961393)
  (12,0.03800665141723888)
  (14,0.03806467424644269)
  (16,0.03810849421141427)
  (18,0.03814273237279205)
  (20,0.0381710412972249)
  (22,0.03833699527416378)
};
\addplot[black!85,line width=.9pt,dash pattern=on 5pt off 2.2pt,no marks,forget plot] coordinates {
  (1,0.0042278964552664245)
  (23,0.0042278964552664245)
};
\node[anchor=base west] at (axis cs:18.5,0.0055278964552664245) {$\tau_E/t_0$};
\end{groupplot}
\end{tikzpicture}
}%
\endgroup
\caption{Excess energy of neutral domains after full relaxation at \(g/t_0=0.3\). (a) Excess energy versus the number of defective bonds for all domain shapes and sizes studied. The dashed line gives the rigorous lower bound \(\tau_E B_{\mathrm{bad}}\). (b) Excess energy per defective bond versus side length \(d\) for cubic domains. Both \(L\) and \(d\) are measured in lattice spacings. The coefficient of the lower bound is calculated from Eq.~\eqref{eq:2.29}}\label{fig:12}
\end{figure}

The smallest $\Delta E^{\rm rel}/\Bbad$ among the 45 geometries in Fig.~\ref{fig:12} is $0.0319634628\,t_0$, above both the plotted bound $\tau_E$ and the optimal $\tau_{\rm opt}\simeq0.02044463366\,t_0$ from~\eqref{optimal}. The latter is attained by $M$, outside this sample. For $L=12$ a slab of thickness 6 has $\Bbad=288$ and $\Delta E^{\rm rel}=11.065633817\,t_0$, or $0.0384223396\,t_0$ per crossing bond. Appendix~\ref{sec:wall} gives the limit as the two boundaries separate.

Figure~\ref{fig:13} compares the trial and relaxed strain fields. Reconstructing \(u_e\) also gives the full strain tensor. For the perfect checkerboard state,
\begin{equation*}
u_i(x+\ee_i/2)=\frac{S_*\chi_x}{6},\qquad
\varepsilon_{ii}(x)=\frac{S_*\chi_x}{3},\qquad
\varepsilon_{ij}(x+(\ee_i+\ee_j)/2)=-\frac{S_*\chi_x}{3}\quad(i\ne j). \tag{3.24}\label{eq:3.24}
\end{equation*}
Thus the compatible strain field has nonzero shear components even though the eigenstrain is hydrostatic. For \(g=0.3\), the maximum absolute value of both the normal and the shear components is \(0.1694636624\). For the relaxed \(6^3\) cube we obtain
\[
 \begin{aligned}
 S_{\sigma^\Omega}&=0.4998014691, &\max_x|e^{\rm rel}_x|&=0.5092119244,\\
 \max_{x,i}|\varepsilon_{ii}|&=0.2391398995, &\max_{x,i<j}|\varepsilon_{ij}|&=0.2180275424.
 \end{aligned}
\] At strains of this magnitude, applying the harmonic approximation to a real crystal would require separate justification.

\begin{figure}[!htbp]
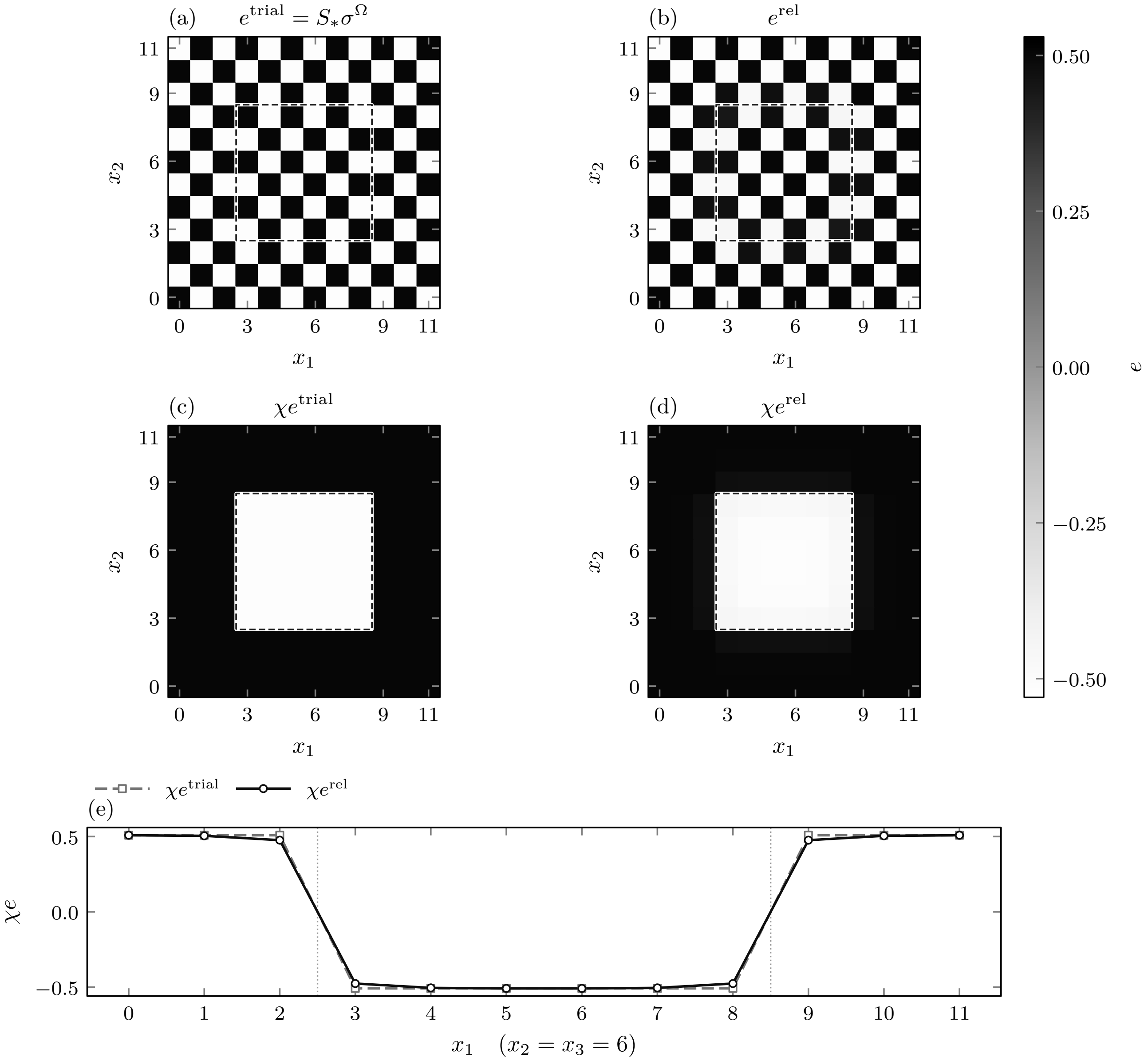

\centering
\begingroup
\resizebox{\linewidth}{!}{%

}%
\endgroup
\caption{Redistribution of volumetric strain around a neutral \(6\times6\times6\) cubic domain at \(L=12\) and \(g/t_0=0.3\). The maps show the section at \(x_3=6\). (a) Compatible trial field \(e^{\mathrm{trial}}=S_*\sigma^\Omega\). (b) Fully relaxed field \(e^{\mathrm{rel}}\). (c) and (d) Corresponding fields multiplied by the checkerboard sign \(\chi\) to reveal the envelope of the antiphase order. (e) Line profiles along \(x_1\) at \(x_2=x_3=6\). The gray scale gives the values of the respective fields. All panels show the same domain. The change in the envelope is most pronounced near its boundary}\label{fig:13}
\end{figure}

Figure~\ref{fig:14} shows how the energies of selected configurations and the energy per defective bond depend on the size of the periodic system.
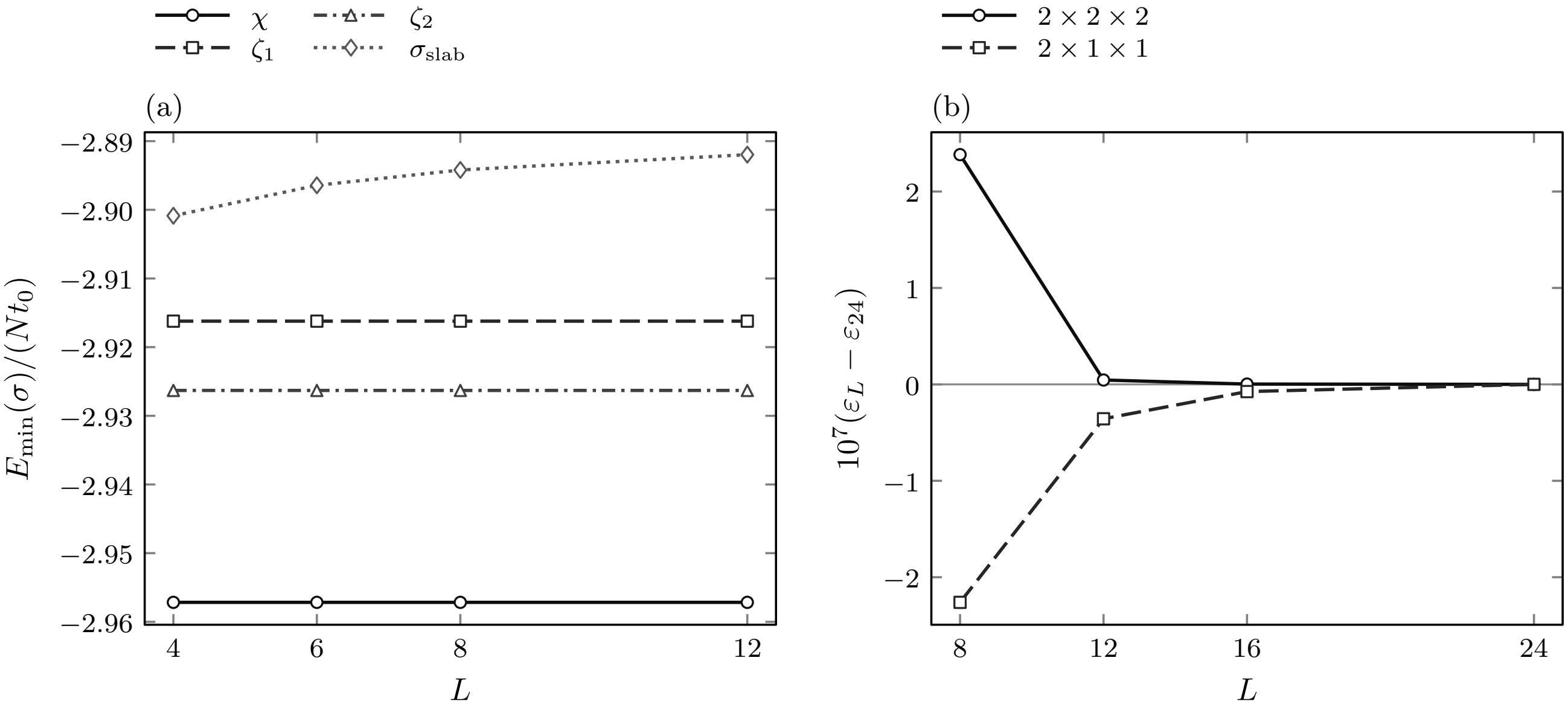
\begin{figure}[!htbp]
\centering
\begingroup
\resizebox{\linewidth}{!}{%
\begin{tikzpicture}[x=1bp,y=1bp,line cap=butt,line join=round]
\path[use as bounding box] (0,0) rectangle (474.48,218.871642);
\pgfplotsset{inlinefigureaxis/.style={
  scale only axis,anchor=south west,axis lines=box,axis on top,
  axis line style={line width=.65bp},tick style={line width=.65bp},
  major tick length=3.2bp,tick align=inside,tick pos=both,
  xticklabel=\empty,yticklabel=\empty,scaled ticks=false,
  enlargelimits=false,clip=true,grid=none,
  /tikz/font=\fontsize{9bp}{11bp}\selectfont}}
\pgfdeclareplotmark{inlinefourteentriangle}{
  \pgfpathmoveto{\pgfqpoint{0pt}{\pgfplotmarksize}}
  \pgfpathlineto{\pgfqpoint{-\pgfplotmarksize}{-\pgfplotmarksize}}
  \pgfpathlineto{\pgfqpoint{\pgfplotmarksize}{-\pgfplotmarksize}}
  \pgfpathclose\pgfusepathqfillstroke}
\begin{axis}[inlinefigureaxis,
  at={(45.524156bp,26.790281bp)},
  width=190.015125bp,height=148.217733bp,
  xmin=3.6000000000000001,xmax=12.4,ymin=-2.9604241122859181,ymax=-2.8887071050269384,
  xtick={4,6,8,12},
  ytick={-2.96,-2.9500000000000002,-2.9399999999999999,-2.9300000000000002,-2.9199999999999999,-2.9100000000000001,-2.8999999999999999,-2.8900000000000001}]
\addplot[draw=black!95,line width=1bp,mark=*,mark size=1.7bp,mark options={solid,draw=black!95,fill=white,line width=.6bp}] coordinates {
  (4,-2.957164248319601)
  (6,-2.957164248319601)
  (8,-2.957164248319601)
  (12,-2.957164248319601)
};
\addplot[draw=black!85,line width=1bp,dash pattern=on 6bp off 2.4bp,mark=square*,mark size=1.7bp,mark options={solid,draw=black!85,fill=white,line width=.6bp}] coordinates {
  (4,-2.9162147436254111)
  (6,-2.9162147436254116)
  (8,-2.9162147436254116)
  (12,-2.9162147436254116)
};
\addplot[draw=black!75,line width=1bp,dash pattern=on 4bp off 1.8bp on 1bp off 1.8bp,mark=inlinefourteentriangle,mark size=1.7bp,mark options={solid,draw=black!75,fill=white,line width=.6bp}] coordinates {
  (4,-2.9263052450590425)
  (6,-2.926305245059043)
  (8,-2.926305245059043)
  (12,-2.926305245059043)
};
\addplot[draw=black!65,line width=1bp,dash pattern=on 1.1bp off 1.7bp,mark=diamond*,mark size=2.404163056bp,mark options={solid,draw=black!65,fill=white,line width=.6bp}] coordinates {
  (4,-2.9008673089785586)
  (6,-2.8964347506287158)
  (8,-2.8942004314327838)
  (12,-2.8919669689932554)
};
\end{axis}
\node[anchor=base,inner sep=0pt,outer sep=0pt,font=\fontsize{8.2bp}{11bp}\selectfont] at (54.161207,17.059562) {$4$};
\node[anchor=base,inner sep=0pt,outer sep=0pt,font=\fontsize{8.2bp}{11bp}\selectfont] at (97.346463,17.059562) {$6$};
\node[anchor=base,inner sep=0pt,outer sep=0pt,font=\fontsize{8.2bp}{11bp}\selectfont] at (140.531719,17.059562) {$8$};
\node[anchor=base,inner sep=0pt,outer sep=0pt,font=\fontsize{8.2bp}{11bp}\selectfont] at (226.90223,17.059562) {$12$};
\node[anchor=base east,inner sep=0pt,outer sep=0pt,font=\fontsize{8.2bp}{11bp}\selectfont] at (42.024156,24.551436) {$-2.96$};
\node[anchor=base east,inner sep=0pt,outer sep=0pt,font=\fontsize{8.2bp}{11bp}\selectfont] at (42.024156,45.218463) {$-2.95$};
\node[anchor=base east,inner sep=0pt,outer sep=0pt,font=\fontsize{8.2bp}{11bp}\selectfont] at (42.024156,65.88549) {$-2.94$};
\node[anchor=base east,inner sep=0pt,outer sep=0pt,font=\fontsize{8.2bp}{11bp}\selectfont] at (42.024156,86.552517) {$-2.93$};
\node[anchor=base east,inner sep=0pt,outer sep=0pt,font=\fontsize{8.2bp}{11bp}\selectfont] at (42.024156,107.219544) {$-2.92$};
\node[anchor=base east,inner sep=0pt,outer sep=0pt,font=\fontsize{8.2bp}{11bp}\selectfont] at (42.024156,127.886571) {$-2.91$};
\node[anchor=base east,inner sep=0pt,outer sep=0pt,font=\fontsize{8.2bp}{11bp}\selectfont] at (42.024156,148.553598) {$-2.90$};
\node[anchor=base east,inner sep=0pt,outer sep=0pt,font=\fontsize{8.2bp}{11bp}\selectfont] at (42.024156,169.220625) {$-2.89$};
\node[anchor=base west,inner sep=0pt,outer sep=0pt,font=\fontsize{9bp}{11bp}\selectfont] at (45.524156,180.008014) {(a)};
\node[anchor=base,inner sep=0pt,outer sep=0pt,font=\fontsize{9.5bp}{11bp}\selectfont] at (140.5317185,4.135703) {$L$};
\node[anchor=base,inner sep=0pt,outer sep=0pt,font=\fontsize{9.5bp}{11bp}\selectfont,rotate=90] at (10.33,100.8991475) {$E_{\min}(\sigma)/(Nt_0)$};
\draw[draw=black!95,line width=1bp] (48.724156,210.232892) -- (71.124156,210.232892);
\draw plot[only marks,mark=*,mark size=1.7bp,mark options={solid,draw=black!95,fill=white,line width=.6bp}] coordinates {(59.924156,210.232892)};
\node[anchor=base west,inner sep=0pt,outer sep=0pt,font=\fontsize{8bp}{11bp}\selectfont] at (77.524156,207.432892) {$\chi$};
\draw[draw=black!85,line width=1bp,dash pattern=on 6bp off 2.4bp] (48.724156,200.474142) -- (71.124156,200.474142);
\draw plot[only marks,mark=square*,mark size=1.7bp,mark options={solid,draw=black!85,fill=white,line width=.6bp}] coordinates {(59.924156,200.474142)};
\node[anchor=base west,inner sep=0pt,outer sep=0pt,font=\fontsize{8bp}{11bp}\selectfont] at (77.524156,197.674142) {$\zeta_1$};
\draw[draw=black!75,line width=1bp,dash pattern=on 4bp off 1.8bp on 1bp off 1.8bp] (96.404156,210.232892) -- (118.804156,210.232892);
\draw plot[only marks,mark=inlinefourteentriangle,mark size=1.7bp,mark options={solid,draw=black!75,fill=white,line width=.6bp}] coordinates {(107.604156,210.232892)};
\node[anchor=base west,inner sep=0pt,outer sep=0pt,font=\fontsize{8bp}{11bp}\selectfont] at (125.204156,207.432892) {$\zeta_2$};
\draw[draw=black!65,line width=1bp,dash pattern=on 1.1bp off 1.7bp] (96.404156,200.474142) -- (118.804156,200.474142);
\draw plot[only marks,mark=diamond*,mark size=2.404163056bp,mark options={solid,draw=black!65,fill=white,line width=.6bp}] coordinates {(107.604156,200.474142)};
\node[anchor=base west,inner sep=0pt,outer sep=0pt,font=\fontsize{8bp}{11bp}\selectfont] at (125.204156,197.674142) {$\sigma_{\rm slab}$};
\begin{axis}[inlinefigureaxis,
  at={(282.304875bp,26.790281bp)},
  width=190.015125bp,height=148.217733bp,
  xmin=7.2000000000000002,xmax=24.800000000000001,ymin=-2.4928073324680113,ymax=2.6148933159435286,
  xtick={8,12,16,24},
  ytick={-2,-1,0,1,2}]
\addplot[draw=black!45,line width=.6bp,mark=none] coordinates {
  (7.2000000000000002,0)
  (24.800000000000001,0)
};
\addplot[draw=black!95,line width=1bp,mark=*,mark size=1.7bp,mark options={solid,draw=black!95,fill=white,line width=.6bp}] coordinates {
  (8,2.3827251046520947)
  (12,0.045236750664812142)
  (16,0.0031347250489810463)
  (24,0)
};
\addplot[draw=black!85,line width=1bp,dash pattern=on 6bp off 2.4bp,mark=square*,mark size=1.7bp,mark options={solid,draw=black!85,fill=white,line width=.6bp}] coordinates {
  (8,-2.2606391211765775)
  (12,-0.35671564542483214)
  (16,-0.07477683534873325)
  (24,0)
};
\end{axis}
\node[anchor=base,inner sep=0pt,outer sep=0pt,font=\fontsize{8.2bp}{11bp}\selectfont] at (290.941926,17.059562) {$8$};
\node[anchor=base,inner sep=0pt,outer sep=0pt,font=\fontsize{8.2bp}{11bp}\selectfont] at (334.127182,17.059562) {$12$};
\node[anchor=base,inner sep=0pt,outer sep=0pt,font=\fontsize{8.2bp}{11bp}\selectfont] at (377.312437,17.059562) {$16$};
\node[anchor=base,inner sep=0pt,outer sep=0pt,font=\fontsize{8.2bp}{11bp}\selectfont] at (463.682949,17.059562) {$24$};
\node[anchor=base east,inner sep=0pt,outer sep=0pt,font=\fontsize{8.2bp}{11bp}\selectfont] at (278.804875,37.975444) {$-2$};
\node[anchor=base east,inner sep=0pt,outer sep=0pt,font=\fontsize{8.2bp}{11bp}\selectfont] at (278.804875,66.993928) {$-1$};
\node[anchor=base east,inner sep=0pt,outer sep=0pt,font=\fontsize{8.2bp}{11bp}\selectfont] at (278.804875,96.012413) {$0$};
\node[anchor=base east,inner sep=0pt,outer sep=0pt,font=\fontsize{8.2bp}{11bp}\selectfont] at (278.804875,125.030898) {$1$};
\node[anchor=base east,inner sep=0pt,outer sep=0pt,font=\fontsize{8.2bp}{11bp}\selectfont] at (278.804875,154.049382) {$2$};
\node[anchor=base west,inner sep=0pt,outer sep=0pt,font=\fontsize{9bp}{11bp}\selectfont] at (282.304875,180.008014) {(b)};
\node[anchor=base,inner sep=0pt,outer sep=0pt,font=\fontsize{9.5bp}{11bp}\selectfont] at (377.3124375,4.135703) {$L$};
\node[anchor=base,inner sep=0pt,outer sep=0pt,font=\fontsize{9.5bp}{11bp}\selectfont,rotate=90] at (260.341281,100.8991475) {$10^7(\varepsilon_L-\varepsilon_{24})$};
\draw[draw=black!95,line width=1bp] (285.504875,210.200392) -- (307.904875,210.200392);
\draw plot[only marks,mark=*,mark size=1.7bp,mark options={solid,draw=black!95,fill=white,line width=.6bp}] coordinates {(296.704875,210.200392)};
\node[anchor=base west,inner sep=0pt,outer sep=0pt,font=\fontsize{8bp}{11bp}\selectfont] at (314.304875,207.400392) {$2\times2\times2$};
\draw[draw=black!85,line width=1bp,dash pattern=on 6bp off 2.4bp] (285.504875,200.457892) -- (307.904875,200.457892);
\draw plot[only marks,mark=square*,mark size=1.7bp,mark options={solid,draw=black!85,fill=white,line width=.6bp}] coordinates {(296.704875,200.457892)};
\node[anchor=base west,inner sep=0pt,outer sep=0pt,font=\fontsize{8bp}{11bp}\selectfont] at (314.304875,197.657892) {$2\times1\times1$};
\end{tikzpicture}
}%
\endgroup
\caption{System-size dependence at \(g/t_0=0.3\). (a) Energies of selected configurations for \(L=4,6,8,12\). The energy per cell of each single-mode configuration is independent of \(L\), whereas the fraction of bonds crossing the interfaces between two slabs varies with \(L\). (b) Deviation of the energy per defective bond from its value at \(L=24\). The plotted quantity is \(10^7(\varepsilon_L-\varepsilon_{24})\), where \(\varepsilon_L=\Delta E^{\mathrm{rel}}/(t_0 B_{\mathrm{bad}})\), for a fixed \(2\times2\times2\) cube and a pair of adjacent sites with reversed signs. The small deviations indicate weak interactions with periodic images in this series. No extrapolation to infinite volume was performed}\label{fig:14}
\end{figure}

\subsection{Rescaling to the small-strain regime}\label{sec:3.7}

To reach the small-strain regime, introduce a dimensionless scale factor \(\epsilon>0\). Holding \(B,\mu,\delta\) fixed, set
\begin{equation*}
a_\epsilon=\epsilon a,\quad g_\epsilon=\epsilon g,\quad t_\epsilon=\epsilon^2t,\quad
(\mu_e)_\epsilon=\epsilon^2\mu_e,\quad e_\epsilon=\epsilon e,\quad u_\epsilon=\epsilon u. \tag{3.25}\label{eq:3.25}
\end{equation*}
Direct substitution into each term of the functional gives the exact identity
\begin{equation*}
H_{\sigma,\epsilon}(\epsilon e)=\epsilon^2H_\sigma(e). \tag{3.26}\label{eq:3.26}
\end{equation*}
Thus \(\alpha,S_*,S_{\min},S_{\max}\) scale by \(\epsilon\), while the energies, \(\Delta_{\mathrm{weak}}\), and \(\tau_E\) scale by \(\epsilon^2\). The quantities \(\lambda_g,W,\kappa_*,\gamma_*\) remain unchanged, preserving both the selection and exclusion criteria.

For \(\epsilon=1/100\) (Table~\ref{tab:5}), \(a_\epsilon=0.01\), \(t_\epsilon=0.0001\) and \(\alpha_\epsilon=0.006\). The examples \(g=0.1,0.3\) give \(g_\epsilon=0.001,0.003\), respectively. The corresponding bounds are
\begin{equation*}
\Delta_{\mathrm{weak},\epsilon}=\frac1{720000},\qquad
\tau_{E,\epsilon}>\frac{43}{104130000}\simeq4.12945\cdot10^{-7}. \tag{3.27}\label{eq:3.27}
\end{equation*}
In the strong-coupling example, the computed value is \(\tau_{E,\epsilon}\simeq4.2278964553\cdot10^{-7}\,t_0\).

\begin{table}[!htbp]
\caption{Checkerboard state under rescaling with \(\epsilon=0.01\). The energy per cell is expressed in the fixed original unit \(t_0\) even after the hopping amplitude changes to \(t_\epsilon\)}\label{tab:5}
\centering\small
\begin{tabular}{ccrrrr}
\toprule
\(g/t_0\) & \(g_\epsilon/t_0\) & \(S_*\) & \(S_{*,\epsilon}\) & \(f_*/t_0\) & \(f_{*,\epsilon}/t_0\)\\
\midrule
0 & 0 & 0.3333333333 & 0.0033333333 & \(-2.8666666667\) & \(-0.0002866667\)\\
0.1 & 0.001 & 0.3471874731 & 0.0034718747 & \(-2.8736024125\) & \(-0.0002873602\)\\
0.3 & 0.003 & 0.5083909871 & 0.0050839099 & \(-2.9571642483\) & \(-0.0002957164\)\\
\bottomrule
\end{tabular}
\end{table}

Repeating the minimization for eight test cases at $L=8$ gave maximum deviations from the rescaled values of at most $10^{-17}$ for the field components and $6\cdot10^{-20}t_0$ for the energies per cell. For the checkerboard at $g_\epsilon=0.003$, the maximum absolute value of each strain tensor component becomes \(0.0016946366\). For the $6^3$ domain at $L=12$ and the same coupling, the corresponding maxima for the normal and shear components are \(0.0023913990\) and \(0.0021802754\), respectively. The magnitude of the volumetric eigenstrain is now \(0.006\), much closer to the small-strain regime.

This rescaling changes the electronic energy scale. Moreover,
\begin{equation*}
\frac{g_\epsilon|(De_\epsilon)_b|}{t_\epsilon}=\frac{g|(De)_b|}{t}. \tag{3.28}\label{eq:3.28}
\end{equation*}
For the checkerboard state with initial coupling $g/t_0=0.3$, the ratio is \(2gS_*/t\simeq0.3050345922\) both before and after rescaling. Reducing the mechanical strains therefore does not automatically improve the quadratic approximation to the electronic energy. The rescaling establishes the existence of a family of small-strain models with mathematically equivalent ordering properties. The experimental validity of the chosen parameters remains a separate question.
In~\eqref{eq:3.25}, $\omega,Q$ stay fixed while $g_0$ scales by $\epsilon$. The width therefore scales exactly as $\epsilon$ and the gain as $\epsilon^2$. The powers six and eight in Theorem~\ref{th:width} apply when $t$ stays fixed.

\FloatBarrier

\section{Physical interpretation and scope of the model}\label{sec:4}

\subsection{Competition between directional elastic response and electronic level splitting}\label{sec:4.1}

At $g=0$, the quadratic form $\langle\sigma,R_\delta\sigma\rangle$ determines the energy gain from relaxation. For $\delta<0$, the volumetric strain response is largest for axial modes. The response is the same at all nonzero wave numbers along a given axis, so elasticity alone selects no particular layer period. Direct chemical interactions can lift this degeneracy. The criterion in Sect.~\ref{sec:chemical} concerns the crossing region and makes no low-coupling prediction for general perturbations.

At fixed strain norm, the checkerboard mode maximizes $\|De\|^2$ and produces the same electronic level splitting on every bond. It thus attains equality in~\eqref{eq:2.17} without any smallness assumption on $g|(De)_b|/t$. The elastic cost of realizing a given volumetric strain depends on the direction of $q$ through the operator $R_\delta^{-1}$. If $\gamma_*>0$, a departure from the checkerboard mode at fixed $0<S\le S_{\max}$ raises the electronic energy by more than it can lower the quadratic elastic energy.

The four modes in~\eqref{eq:3.14} have amplitudes of magnitude $1/2$. Each mode has norm $\sqrt N$, so in the unitary convention of Sect.~\ref{sec:1.4} the nonzero coefficients have magnitude $|\widehat{\sigma}_{\rm M}(k)|=\sqrt N/2$. Each carries spectral weight $|\widehat{\sigma}_{\rm M}(k)|^2/N=1/4$. A translation-invariant quadratic energy is diagonal in these modes. Its energy per cell for $M$ is therefore the mean of its values for $X_1,X_2,X_3,\chi$. With cubic symmetry, $f_M^{\rm pair}=(3f_A^{\rm pair}+f_C^{\rm pair})/4$. Such an interaction cannot put $M$ strictly below both pure structures. In our model the nonlinear dimer energy and independent strain amplitudes give $f_M<f_A=f_C$ at $g_{AC}$. Equivalently, the spatial pair correlation at every separation is the average for the four pure waves. The four-site product $P_{x,ij}$ distinguishes $M$ from this statistical mixture on every square. The distinction explains why a pair term shifts the crossing whereas the square term can offset the relaxation gain there. Equation~\eqref{eq:shift} quantifies the difference in scales.

\subsection{Defect energies and comparison with electronic models}\label{sec:4.2}

On a bond joining like atoms, the condition $e=S\sigma$ with $S>0$ is incompatible with opposite signs of the strain at the two ends. Bound~\eqref{eq:2.29} accounts for departures from both requirements and remains valid when the volumetric strain redistributes near a domain boundary.

For comparison consider the Kennedy--Lieb-type one-particle Hamiltonian~\citep{KennedyLieb1986} $h_{\rm KL}=\mathsf T+U\mathsf S$ on a finite simple bipartite graph with vertex set $\Lambda$ and equally sized sublattices, where $U\in\mathbb R\setminus\{0\}$, $\mathsf S=\operatorname{diag}\sigma$, $\sigma_x=\pm1$, and $\sum_x\sigma_x=0$. The Hermitian matrix $\mathsf T$ has $|\mathsf T_{xy}|=t_K$ on edges and vanishes elsewhere. Let $E_{\rm KL}(\sigma)$ be the sum of the lowest $|\Lambda|/2$ eigenvalues of $h_{\rm KL}$, counted with multiplicity, $\chi_{\rm KL}$ the alternating configuration, and $B_{\rm bad}^{\rm KL}$ the number of edges joining sites of equal sign. For electrons and ions at half filling, with $M_{\rm KL}=\lVert\mathsf T\rVert_{\rm op}+|U|$, we obtain
\begin{equation*}
E_{\rm KL}(\sigma)-E_{\rm KL}(\chi_{\rm KL})\ge\frac{U^2t_K^2}{2M_{\rm KL}^3}\,B_{\rm bad}^{\rm KL}(\sigma).
\tag{4.1}\label{eq:4.1}
\end{equation*}
Each undirected edge is counted once. Set $\mathsf A=\mathsf T^2+U^2I$ and $\mathsf V=U(\mathsf T\mathsf S+\mathsf S\mathsf T)$. The matrices $\mathsf A\pm \mathsf V$ are positive semidefinite, bounded above by $M_{\rm KL}^2I$, and related by conjugation with the operator that reverses the sign on one sublattice. The function $\varphi(x)=\sqrt{x}+x^2/(8M_{\rm KL}^3)$ is continuous at zero and concave on $[0,M_{\rm KL}^2]$, since $\varphi''(x)=(M_{\rm KL}^{-3}-x^{-3/2})/4\le0$ for $0<x\le M_{\rm KL}^2$. Applying the scalar Jensen inequality to the average of the two spectral measures associated with each eigenvector of $\mathsf A$ and summing over an orthonormal eigenbasis gives $\operatorname{Tr}\varphi(\mathsf A)\ge\frac12\sum_\pm\operatorname{Tr}\varphi(\mathsf A\pm \mathsf V)$. Hence
\[
\operatorname{Tr}\sqrt{\mathsf A}-\operatorname{Tr}|h_{\rm KL}|\ge\frac{\operatorname{Tr}\mathsf V^2}{8M_{\rm KL}^3}.
\]
The equiatomic constraint gives $\operatorname{Tr}h_{\rm KL}=0$. Since $\operatorname{Tr}(\mathsf T\mathsf S+\mathsf S\mathsf T)^2=8t_K^2B_{\rm bad}^{\rm KL}$ and the canonical energy is bounded below by $-\operatorname{Tr}|h_{\rm KL}|/2$, we obtain~\eqref{eq:4.1} once we identify the reference energy. For $\chi_{\rm KL}$, we have $h_{\rm KL}^2=\mathsf A$. Under the continuous replacement of $\mathsf T$ by $s\mathsf T$, $0\le s\le1$, the gap at zero remains open because $h_{\rm KL}(s)^2\succeq U^2I$. Exactly $|\Lambda|/2$ levels are negative, as at $s=0$. Thus $E_{\rm KL}(\chi_{\rm KL})=-\operatorname{Tr}\sqrt{\mathsf A}/2$. The distinctive feature of~\eqref{eq:2.29} is that it survives relaxation of the common displacement field in the presence of competing elastic anisotropy.

In the elastic lattice, each transverse cell contributes one crossing bond per $(100)$ interface. At $g/t_0=0.3$ for~\eqref{eq:3.1}, the limiting excess is $0.03842237745\,t_0/h^2$ per unit area (Appendix~\ref{sec:wall}). The chemical step is prescribed. Allowing chemical reconstruction would require further minimization.

\subsection{Small strains and limitations of the model}\label{sec:4.3}

The reference eigenstrain $\alpha=3/5$ is a mathematical example. Rescaling~\eqref{eq:3.25} gives distinct small-strain models by changing the electronic energy scale. A change of units alone would leave the strain unchanged.

The work of Behara et al.~\citep{Behara2024} motivates comparison with Si--Ge at the level of mechanical constraints. Quantitative predictions would require the actual crystal structure, elastic and electronic parameters and their composition dependences. The deformation-potential concept alone does not imply the particular bond coupling used here.

With uniform moduli, adding a homogeneous strain $\bar\varepsilon$ contributes $N\bar\varepsilon:C:\bar\varepsilon/2$ independently of the occupations. Periodicity and $\sum_x\sigma_x=0$ cancel the cross terms, and the dimers depend only on strain differences. A fixed uniform stress therefore shifts all minimized energies equally. Spatially varying moduli or other electronic couplings could change this conclusion.

Under the assumptions of Theorem~\ref{th:classes}, the periodic energy density has a limit along even cubes by Corollary~\ref{cor:local}. The argument leaves open the classification of all infinite-volume ground states. Positive temperature would require control of configurational, mechanical and electronic entropy. A defect energy alone gives no activation barrier or kinetic law.

\section*{Conclusions}

For an explicit range of elastic and electronic parameters, nonlinear relaxation stabilizes an intermediate chemical structure between alternating layers and checkerboard order. An arbitrarily small positive coupling first lifts the degeneracy of layer thicknesses. At the two subsequent transitions the derivative of the minimum energy per cell jumps on every even torus.

For a fixed analytic bond law satisfying the growth bound, the first nonlinear term determines local selection at small eigenstrain. When the quartic and sextic terms compete in the three-level model, the intermediate interval closes twice. At $\theta_0$ the two pure strains have equal amplitudes. At $\theta_*$ the energy advantage changes sign while these amplitudes remain distinct. For the dimer, the energy gain relative to a mixture of the pure structures at their shifted crossing sets the threshold for suppression by direct chemical interactions. For concave responses, the behavior at large arguments determines whether checkerboard order persists at strong coupling. These are zero-temperature results. The optimal defect bound for the reference material is attained by the intermediate structure and lies below the cost per crossing bond of the prescribed planar boundary.

\FloatBarrier

\appendix
\titleformat{\section}{\normalfont\large\bfseries}{Appendix~\thesection}{.8em}{}
\section{Discrete elastic operators and strain compatibility}\label{sec:A}

\subsection{Difference operators and admissible volumetric strain fields}\label{sec:A.1}

For real fields, summation by parts under periodic boundary conditions gives
\begin{align*}
\langle Gf,u\rangle
&=\sum_{x,i}(f_x-f_{x+\mathbf e_i})u_i(x+\mathbf e_i/2)\\
&=\sum_x f_x\sum_i
\bigl[u_i(x+\mathbf e_i/2)-u_i(x-\mathbf e_i/2)\bigr].
\tag{A.1}\label{eq:A.1}
\end{align*}
Thus \(G^*u=\sum_i\varepsilon_{ii}=e\).
Similarly,
\begin{equation*}
(D^*p)_x=\sum_i\bigl[p_{(x,i)}-p_{(x-\mathbf e_i,i)}\bigr],
\qquad
G^*G=D^*D=-\Delta.
\tag{A.2}\label{eq:A.2}
\end{equation*}
All three operators account for the original set of \(3N\) indexed bonds, including their multiplicities at \(L=2\).

The sum of \(G^*u\) over all cells vanishes. Conversely, the identity
\(\langle f,-\Delta f\rangle=\|Df\|^2\) and the connectedness of the torus imply that
\(\ker(-\Delta)=\operatorname{span}\{\mathbf1\}\).
Hence every volumetric strain field \(e\in\mathcal E_0\) can be realized by taking
\begin{equation*}
u=G(-\Delta)^+e\in\mathcal U_0,
\qquad
G^*u=e.
\tag{A.3}\label{eq:A.3}
\end{equation*}
Here $(-\Delta)^+$ is the pseudoinverse that coincides with the inverse on $\mathcal E_0$ and vanishes on constant fields. This construction prescribes the scalar trace of the strain tensor. The components of the full tensor still derive from a single displacement field and cannot be chosen independently.

\subsection{Fourier symbol of the stiffness operator and translational zero modes}\label{sec:A.2}

We use the unitary Fourier transforms of Sect.~\ref{sec:1.4}. For the shear strains, the phase is evaluated at the midpoint of the corresponding edge. Direct substitution of the difference formulas gives
\begin{equation*}
\widehat{Gf}=-\mathrm i q\widehat f,
\qquad
\widehat{G^*u}=\mathrm i q^*\widehat u,
\qquad
\widehat\varepsilon_{ii}=\mathrm i q_i\widehat u_i,
\qquad
\widehat\varepsilon_{ij}=\frac{\mathrm i}{2}
(q_j\widehat u_i+q_i\widehat u_j).
\tag{A.4}\label{eq:A.4}
\end{equation*}
In particular, the symbol of \(D^*D\) is \(\ell(k)\in[0,12]\).
Replacing $k$ by $k+2\pi m$, $m\in\mathbb Z^3$, multiplies both $q$ and $\widehat u$ by $J_m=\operatorname{diag}((-1)^{m_i})$ and transforms $K_\delta$ into $J_mK_\delta J_m$. Thus $\widehat e$ and $r_\delta$ are invariant. In particular, replacing $-\pi$ by $\pi$ in one component requires reversing the sign of the corresponding face-centered displacement amplitude.

Substitution into the quadratic energy gives
\begin{equation*}
 [K_\delta(k)]_{ii}=C_{11}q_i^2+\mu\sum_{j\ne i}q_j^2,\qquad
 [K_\delta(k)]_{ij}=(C_{12}+\mu)q_iq_j\quad(i\ne j).
 \tag{A.5}\label{eq:A.5}
\end{equation*}
Using~\eqref{eq:1.7}, we recover~\eqref{eq:1.11}. The coefficient of the shear term follows from
\(2\mu|\widehat\varepsilon_{ij}|^2
=\frac\mu2|q_j\widehat u_i+q_i\widehat u_j|^2\).

For \(B>0\), \(\mu>0\), and \(2\mu+\delta>0\), the normal block of the elasticity matrix has eigenvalues \(3B\) and \(2\mu+\delta\), the latter with multiplicity two. The quadratic energy can therefore vanish only if all strain components vanish.
For \(k\ne0\), choose \(j\) with \(q_j\ne0\).
Then \(q_j\widehat u_j=0\) implies \(\widehat u_j=0\), and \(q_j\widehat u_i+q_i\widehat u_j=0\) implies \(\widehat u_i=0\) for the remaining components. Thus \(K_\delta(k)\) is positive definite for all \(k\ne0\).
At \(k=0\) the symbol vanishes, and the kernel of the full operator consists precisely of the three uniform translations. The difference scheme also assigns zero strain to an infinitesimal rigid rotation
\(u_i(\xi)=\sum_j\mathsf W_{ij}\xi_j\), \(\mathsf W^*=-\mathsf W\).
Periodic boundary conditions exclude such nonconstant affine fields, so no additional zero modes arise.

The eigenstrain contributes the linear term
\(-(\alpha\sigma_x/3)(C_{11}+2C_{12})e_x=-a\sigma_xe_x\).
Its contribution independent of \(u\) is
\begin{equation*}
\alpha^2\sigma_x^2\left(\frac{C_{11}}6+\frac{C_{12}}3\right)
=\frac{B\alpha^2\sigma_x^2}{2}
=\frac{a^2\sigma_x^2}{2B}.
\tag{A.6}\label{eq:A.6}
\end{equation*}
At fixed \(B,\mu,\alpha\), varying the anisotropy changes only the deviatoric term~\eqref{eq:1.10}. The source and the eigenstrain self-energy remain unchanged. Since \(G\) annihilates constants and maps nonconstant fields to nonzero elements of \(\mathcal U_0\), we have
\begin{equation*}
\langle f,R_\delta f\rangle
=\langle Gf,K_\delta^+Gf\rangle>0
\quad(f\in\mathcal E_0\setminus\{0\}).
\tag{A.7}\label{eq:A.7}
\end{equation*}
Sections~\ref{sec:1.4} and~\ref{sec:1.6} discuss the isotropic limit and the minimum at fixed volumetric strain, respectively.

\section{Spectral bounds and auxiliary proofs}\label{sec:B}

\subsection{Bounds on the elastic response}\label{sec:B.1}

For \(k\ne0\), set \(n=q/\sqrt{\ell(k)}\). Then
\begin{equation*}
K_\delta(k)=\ell\Gamma_\delta(n),\qquad
\Gamma_\delta(n)=\mu I+(C_0-\mu)nn^*+\delta A(n),\qquad
A(n)=\operatorname{diag}(n_i^2)-\frac13nn^*,
\tag{B.1}\label{eq:B.1}
\end{equation*}
and \(r_\delta(k)=\mathcal R_\delta(n)\), where \(\mathcal R_\delta(n):=n^*\Gamma_\delta(n)^{-1}n\) is the directional response.
The matrices \(A=A(n)\) and \(H=I+nn^*-2\operatorname{diag}(n_i^2)\) are positive semidefinite, since for \(v\in\mathbb C^3\)
\begin{align*}
v^*Av&=\sum_i|n_iv_i|^2
-\frac13\left|\sum_i n_iv_i\right|^2\ge0,\\
v^*Hv&=\sum_{i<j}|n_iv_j+n_jv_i|^2\ge0.
\tag{B.2}\label{eq:B.2}
\end{align*}
Define \(\Gamma_{\mathrm{iso}}(\nu)=\nu I+(B+\nu/3)nn^*\) and \(\mu_t=\mu-\eta/2>0\). The identities
\begin{equation*}
\Gamma_{-\eta}
=\Gamma_{\mathrm{iso}}(\mu)-\eta A
=\Gamma_{\mathrm{iso}}(\mu_t)+\frac{\eta}{2}H
\tag{B.3}\label{eq:B.3}
\end{equation*}
imply \(\Gamma_{\mathrm{iso}}(\mu_t)\preceq\Gamma_{-\eta}\preceq\Gamma_{\mathrm{iso}}(\mu)\).
Inversion reverses the order of positive definite matrices. Since \(n\) is an eigenvector of the isotropic matrix with eigenvalue \(B+4\nu/3\), we obtain
\begin{equation*}
\frac1{C_0}\le r_{-\eta}(k)\le\frac1{C_1}\qquad(k\ne0),
\tag{B.4}\label{eq:B.4}
\end{equation*}
which yields the operator bounds~\eqref{eq:2.1}.

For an axial direction, \(An=(2/3)n\), so \(r_{-\eta}=C_1^{-1}\).
Conversely, if the upper bound is attained, then
\[
 \bigl(\Gamma_{\mathrm{iso}}(\mu_t)^{-1}-\Gamma_{-\eta}^{-1}\bigr)n=0,
\]
because the difference of the inverses is positive semidefinite.
Thus $\Gamma_{-\eta}^{-1}n=n/C_1$ and
$\Gamma_{-\eta}n=C_1n=\Gamma_{\mathrm{iso}}(\mu_t)n$.
For $\eta>0$, Eq.~\eqref{eq:B.3} gives $Hn=0$, or equivalently
$(Hn)_i=2n_i(1-n_i^2)=0$ for every $i$.
Since $\sum_i n_i^2=1$, exactly one component of $n$ is nonzero.
Similarly, the lower bound is attained if and only if $An=0$. The conditions $n_i(n_i^2-1/3)=0$ and $\sum_i n_i^2=1$ imply $n_i^2=1/3$ for all $i$. The checkerboard mode satisfies this condition.

\subsection{A bound in terms of the spectral deficit}\label{sec:B.2}

With respect to the orthogonal decomposition
\(\mathbb C^3=\operatorname{span}\{n\}\oplus n^\perp\),
write
\begin{equation*}
A=\begin{pmatrix}s&w^*\\w&A_T\end{pmatrix},
\qquad
s=n^*An=\sum_i n_i^4-\frac13,
\qquad
w=An-sn.
\tag{B.5}\label{eq:B.5}
\end{equation*}
For \(v\perp n\), the inequality \(v^*Hv\ge0\) implies
\(2\sum_i n_i^2|v_i|^2\le\|v\|^2\), so \(0\preceq A_T\preceq I/2\).
Positive semidefiniteness of \(A\) gives \(ww^*\preceq sA_T\).
For \(s>0\), this follows by minimizing the quadratic form evaluated at \(zn+v\) over \(z\in\mathbb C\).
For \(s=0\), positive semidefiniteness forces \(w=0\).
Consequently, \(\|w\|^2\le s/2\).

With \(\rho=1-\eta/(2\mu)>0\), the transverse block satisfies \(\mu I-\eta A_T\succeq\mu\rho I\).
The Schur complement gives the effective stiffness at prescribed volumetric strain,
\begin{align*}
C_{\mathrm{eff}}(k):=r_{-\eta}(k)^{-1}
&=C_0-\eta s-\eta^2w^*(\mu I-\eta A_T)^{-1}w,\\
0\le C_0-C_{\mathrm{eff}}(k)
&\le\eta s+\frac{\eta^2s}{2\mu\rho}
=\frac{\eta s}{\rho}.
\tag{B.6}\label{eq:B.6}
\end{align*}
For \(m=\max_i n_i^2\in[1/3,1]\), we have
\begin{equation*}
s\le m-\frac13\le1-\frac1{3m}\le1-\frac{\ell(k)}{12}.
\tag{B.7}\label{eq:B.7}
\end{equation*}
The first inequality follows from \(\sum_i n_i^4\le m\).
The second is equivalent to \((3m-1)(1-m)\ge0\), and the last uses \(m\ell(k)=\max_i q_i^2\le4\).
Substituting~\eqref{eq:B.7} into~\eqref{eq:B.6} gives~\eqref{eq:2.14}.
The bound is uniform in the size of the torus, with equality for the checkerboard mode.

\subsection{Elastic comparison for the elementary cube}\label{sec:angular}
We prove the last inequality of~\eqref{eq:comparison} for $0\le\eta\le3\mu/2$. By~\eqref{eq:B.1},
\[
\ceff=\min_{u\in\C^3,\ n^*u=1} u^*\Gamma_{-\eta}u,\qquad
u_{\min}=\Gamma_{-\eta}^{-1}n/(n^*\Gamma_{-\eta}^{-1}n).
\]
For each fixed direction $n$, $\ceff$ is concave in $\eta$ as a minimum of affine functions of $\eta$. The comparison stiffness $\E c_{J'}$ in Lemma~\ref{lem:cubes} is affine in $\eta$, and equality holds at zero. It suffices to check $\eta=3\mu/2$. 

Put $s_i=n_i^2$, $\mathfrak e_2=\sum_{i<j}s_i s_j$, $\mathfrak e_3=s_1s_2s_3$ and $\rho_e=\eta/\mu=2(1-\rho)$. Define
\[
 D_{\rm diag}=\prod_i(1-\rho_e s_i),\qquad
 D_\perp=\sum_i s_i\prod_{j\ne i}(1-\rho_e s_j)=1-2\rho_e \mathfrak e_2+3\rho_e^2\mathfrak e_3 .
\]
The second expression is the determinant of the compression of $\operatorname{diag}(1-\rho_e s_i)$ to $n^\perp$, by the cofactor formula. This compression is positive definite by~\eqref{eq:B.3}, since it agrees with the transverse block of $\Gamma_{-\eta}/\mu$. The Schur complement, valid also when the full diagonal matrix is singular, gives
\[
 \ceff=C_0-\mu+\eta/3+\mu D_{\rm diag}/D_\perp.
\]
With $p_i=\sin^2(k_i/2)$ and $P=\max_i p_i$, permute axes to write $(p_1,p_2,p_3)/P=(1,x,y)$, where $0\le x,y\le1$. Put $m=x+y$ and $b=xy$. Then $(s_1,s_2,s_3)=(1,x,y)/(1+m)$ and $\E(1/J')=f=1-m/2+b/3$. The desired inequality is equivalent to $D_{\rm diag}-(1-\rho_e f)D_\perp\ge0$.

At $\rho_e=3/2$ multiplication by $24(1+m)^3/\rho_e$ reduces the left side to
\[
 12m^2(1-m^2)+(8m^3+36m^2-33m+20)b+(30-24m)b^2 .
\]
For $0\le m\le2$ and $0\le b\le m^2/4$, the derivative in $b$ is bounded below by $36m^2-33m+20-4m^3\ge{28m^2-33m+20}>0$. The smallest feasible $b$ is $0$ for $m\le1$ and $m-1$ for $m\ge1$. In the first case the remaining value is $12m^2(1-m^2)\ge0$. In the second it is $(2-m)(m-1)(2m-1)(2m+5)\ge0$. This proves the claimed extension.

For $3/2<\rho_e<2$, take $p=(1,m,0)$ with small $m>0$. Here $P=1$ and $J'=J$. The scaled polynomial before setting $\rho_e=3/2$ is now $12m(1-m)(1+m)(3+m-2\rho_e)<0$ for $m<2\rho_e-3$. Such modes occur on sufficiently large even tori. This obstruction is specific to the stated cube comparison. It does not imply a change in the family of chemical minimizers at $\eta=3\mu/2$.
\section{Numerical methods and reproducibility}\label{sec:C}

\subsection{Discrete operators and numerical implementation}\label{sec:C.1}

The reference run used Python 3.12.16, NumPy 2.3.5, SciPy 1.17.0 and mpmath 1.3.0. For the random configuration in Table~\ref{tab:1}, use \texttt{default\_rng(20262005)} to permute 256 entries of $-1$ followed by 256 of $+1$, then reshape the result to $8\times8\times8$ in C order.

We form each list of wave numbers as \(2\pi\,\texttt{fftfreq}(L)\) and compute \(q_i=2\sin(k_i/2)\) and \(r_{-\eta}(k)\) for \(k\ne0\).
In the energy minimizations at $L>2$, no dense \(N\times N\) matrix is stored. We apply \(R_{-\eta}^{-1}\) by multiplying the Fourier coefficients by \(1/r_{-\eta}(k)\) and setting the zero mode to zero. Cyclic shifts of the array give the differences, preserving all \(3N\) indexed bonds even for \(L=2\). NumPy uses an unnormalized forward transform and a factor \(1/N\) in the inverse transform. When used in pairs, these transforms reproduce the unitary operator formula.

In the original calculations, the constant \(a^2N/(2B)-3Nt\) was subtracted from the energy during minimization. For a bond strain difference $r=(De)_b$ we can use the stable identity
\begin{equation*}
-\sqrt{t^2+g^2r^2}+t=-\frac{g^2r^2}{\sqrt{t^2+g^2r^2}+t}. \tag{C.1}\label{eq:C.1}
\end{equation*}
This reduces cancellation for small \(g|r|/t\). We project by \(P_\perp e=e-\langle e\rangle_L\mathbf1\), where \(\langle e\rangle_L=N^{-1}\sum_x e_x\). An auxiliary penalty on the squared mean vanishes on the admissible subspace. Equations~\eqref{eq:3.6} and~\eqref{eq:3.7} give the gradient and Hessian.

\subsection{Accuracy checks and scope of the numerical results}\label{sec:C.2}

For $L=2,4,6$ and $g/t_0=0.1,0.3,0.5$, central differences along zero-mean directions with step size $10^{-4}$ gave discrepancies below $3\cdot10^{-10}t_0$ for the directional derivative and $5\cdot10^{-10}t_0$ for the action of the Hessian.
In \texttt{code/fig5\_14.py} the Newton solver stops when $\|\nabla H_\sigma\|_\infty<10^{-14}a$. Over the 308 cases at $L=8$ in \texttt{data/tab1\_2\_fig7\_8.csv}, the maximum residual was $9.36\times10^{-15}t_0$ and the largest absolute mean strain was $2.78\times10^{-17}$ (rounded). For $\lambda_F>0$, Eq.~\eqref{eq:3.10} bounds the optimization error in exact arithmetic. In the nonconvex regime, stationarity and a positive minimum Hessian eigenvalue establish only local minimality.

To recover $u_i(x+\mathbf e_i/2)$ by an inverse fast Fourier transform on the array indexed by $x$, we multiply the Fourier amplitude by $\exp(\mathrm i k_i/2)$. We use $k_i=-\pi$ for the Nyquist frequency. After reconstruction, we check $G^*u=e$, the mean displacement components, and the agreement of the total energy~\eqref{eq:1.20} with the sum of the elastic energy~\eqref{eq:1.8} and the electronic contributions~\eqref{eq:1.16} over all $3N$ bonds. For the checkerboard configuration and the $6^3$ domain at $L=12$, we found $\|G^*u-e\|_\infty<7\cdot10^{-16}$ and a relative discrepancy below $2\cdot10^{-15}$ between the total energies.

For $L=2$, we checked the energies of all 70 configurations at the 56 values of $g$ used to produce Fig.~\ref{fig:8}. To verify~\eqref{eq:3.17} rigorously against the pure structures, we also used rational bounds on the functional and on the norm of the full gradient in~\eqref{eq:3.10}. For the other 54 competitors we use~\eqref{eq:3.22}.
For all 26 parameter sets in \texttt{data/tab3\_crossings.csv}, we enclose the 78 pairwise roots within $10^{-30}t_0$ of their tabulated values. At each endpoint, decimal iteration gives a trial point rounded to $10^{-35}$ in normalized amplitudes. We enclose each radical by~\eqref{eq:3.19} with grid scale $10^{55}$. In~\eqref{pure}--\eqref{mixed} the Hessian exceeds $0.844 I$. Thus subtracting the squared gradient norm from the trial value gives a lower bound. The gradient is affine in the reciprocal radicals, so its squared norm is bounded by the maximum over the corners of their interval box. Exact rational arithmetic gives opposite signs of each energy difference at the endpoints. Strict slope separation gives uniqueness. Evaluating $f_A-f_M$ at both ends of the bracket for $g_{AC}$ encloses $\Delta_M(g_{AC})$ in an interval of width below $10^{-30}t_0$ per cell.

For the pair perturbation, \texttt{code/thm6\_stability.py} brackets the shifted differences $f_A-f_M+J_2$, $f_A-f_C+4J_2$ and $f_M-f_C+3J_2$ in physical units. At $g/t_0=0.2042$ all three are negative and at $0.2054$ positive throughout $|J_2|/t_0\le10^{-5}$. The trial variables for $M$ are $2A_1,-2A_3$ in~\eqref{eq:3.16}. Their Hessian is bounded below by $(C_1-12g^2/t)I/4\succ t_0 I/2$ by~\eqref{eq:3.8}. Rational bisection and~\eqref{eq:3.10} enclose the reported widths and $K_{4,c}$. The program \texttt{code/prop2\_2\_law.py} checks the three-level expansion with rational coefficients. For $\omega=1/2$, $\theta=-1/2,0,1/2$ and $Q=10^{-4}$, the computed signed gains and crossing separations agree with their leading terms to within $0.051\%$ in relative value. These decimal tests illustrate the asymptotics. Independently, \texttt{code/cor2\_2\_series.py} solves the cubic, the four stationarity equations and $F_A=F_C$ in powers of $Q$ through order eight using exact rational arithmetic. For $\omega=1/15,1/2$ and $\tau=1/4,1/2,5/8,3/4$ this reproduces the leading signed gains in Corollary~\ref{cor:joint}.

\subsection{Code and data}\label{sec:C.3}

Run \texttt{python calculations.py} in Online Resource~1 (Table~\ref{tab:6}). It regenerates the data, checks Tables~1--5 and verifies the checksum of 4,301 energies rounded to eight decimal places. The bounds in Appendix~\ref{sec:C.2} resolve $\Delta_M(g_{AC})$.

\begin{table}[!htbp]
\caption{Contents of the verification archive (Online Resource~1)}\label{tab:6}
\centering\small
\begin{tabularx}{\linewidth}{@{}l>{\raggedright\arraybackslash}X@{}}
\toprule
File or directory & Scope of the checks\\
\midrule
\texttt{README.md}, \texttt{guide/reference\_run.log} & Instructions, file index and reference output\\
\texttt{calculations.pdf}, \texttt{data/} & Fig.~S1, Tables~S1--S2, numerical data and strain fields\\
\multicolumn{2}{@{}l}{\emph{Programs in \texttt{code/}}}\\
\texttt{sec1\_eq4\_1.py}, \texttt{thm1\_2\_bounds.py} & Elasticity, dimers, Eq.~(4.1) and sufficient bounds\\
\texttt{lem2\_4\_cubes.py}, \texttt{thm3\_region.py} & Cube comparison and the 26 parameter sets\\
\texttt{thm3\_crossings.py}, \texttt{thm3\_4\_bands.py} & Crossing brackets, energy gains and small-strain scaling\\
\texttt{prop2\_2\_law.py}, \texttt{cor2\_2\_series.py} & Three-level bond and the expansion for $\theta=\tau Q$\\
\texttt{thm5\_defects.py}, \texttt{propD\_1\_planar.py} & Optimal defect bound and planar interface\\
\texttt{thm6\_stability.py}, \texttt{thm6\_thresholds.py} & Pair interactions and four-site thresholds\\
\texttt{prop3\_1\_bounds.py}, \texttt{tab3\_crossings.py} & All 70 patterns at $L=2$ and the three crossings\\
\texttt{sec3\_5\_saddle.py}, \texttt{fig5\_14.py} & Local stability, strain relaxation and Figs.~5--14\\
\texttt{fig10\_check.py}, \texttt{figS1\_tab3.py} & Independent checks of Fig.~10, Fig.~S1 and Tables~3 and S1\\
\texttt{tab1\_2\_4\_5.py} & Printed energies, amplitudes, defect costs and rescaling\\
\bottomrule
\end{tabularx}
\end{table}
\FloatBarrier

\section{A prescribed planar antiphase boundary}\label{sec:wall}
Take the parameters in~\eqref{eq:3.1} and $g/t_0=0.3$. Let $h$ be the lattice spacing. Prescribe $\sigma_x=\chi_x s_j$ with $j=x_1$, $s_j=1$ for $0\le j<d$ and $s_j=-1$ for $d\le j<L$, extended periodically. Each transverse plane is equiatomic. Define the dimensionless excess $G_{L,d}=[E_{\min}(\sigma)-E_{\min}(\chi)]/(2L^2t_0)$, where the factor two counts both interfaces. Fix the chemical occupations and minimize only over the mechanical degrees of freedom.
\begin{proposition}[Limit of widely separated interfaces]\label{prop:step}
For $1\le d\le L-1$, there is a constant $\gamma_{100}$, independent of $L,d$, such that
\[
 \left|G_{L,d}-\gamma_{100}\right|
 \le 60\,2^{-\lfloor\min(d,L-d)/2\rfloor},
 \qquad 0.03842237744540106007<\gamma_{100}<0.03842237744540106008 .
\]
The limiting excess energy is $\gamma_{100}t_0/h^2$ per unit area of the imposed $(100)$ boundary. \end{proposition}

\begin{proof}
Set $t_0=1$, so $g=0.3$. The mechanical Hessian is bounded below by $(8/3-12g^2)I\succ0$. Translation by one transverse lattice step followed by sign reversal preserves the functional. Uniqueness forces $e_x=\chi_x v_j$ with a scalar layer amplitude $v_j$. This field has zero mean. For the longitudinal wave number $k$, put $z=\exp(\mathrm i k)$ and $p=\cos^2(k/2)$. In the original coordinates the wave vector is $(\pi+k,\pi,\pi)$ modulo $2\pi$, with squared direction cosines proportional to $(p,1,1)$. Inverting the diagonal matrix plus the rank-one term in Eq.~\eqref{eq:B.1} gives
\begin{align*}
 C_{\rm eff}(\pi+k,\pi,\pi)
 &=\frac{13}{6}+\left(\frac{p}{2+p/2}+\frac{2}{p+3/2}\right)^{-1}
 =3-\widehat K(k),\\
 \widehat K(k)&=\frac{(z+z^{-1}-2)^2}{3[90+14(z+z^{-1})+z^2+z^{-2}]} .
\end{align*}
In this appendix, $K$ denotes the corresponding convolution on $\mathbb Z$. Applying it to a periodic sequence gives precisely the finite-period operator. With $E(r)=\sqrt{1+0.09r^2}$, the energy per transverse site, up to a common constant, is the sum of
\[
 f_j(s,v)=\tfrac32 v_j^2-\tfrac12v_j(Kv)_j-s_jv_j-2E(2v_j)
 -\tfrac12\sum_{\pm} E(v_j+v_{j\pm1}).
\]
The two transverse directions give the term $-2E(2v_j)$. Stationarity amounts to $v=T_s v$ with
\[
 3(T_sv)_j=s_j+(Kv)_j+4E'(2v_j)+\sum_{\pm} E'(v_j+v_{j\pm1}).
\]

\emph{Locality of the relaxed profile.} In the weighted convolution norm $\sum_j|K_j|r^{|j|}$ the geometric series for the reciprocal denominator yields bounds $4/45$ for $r=1$ and $30/[3(90-56-8)]=5/13$ for $r=2$. Indeed the numerator has coefficients $(1,-4,6,-4,1)$, and the nonconstant part inside the square brackets has weighted norm $28r+2r^2$.

Since $0<E''\le0.09$, $T_s$ contracts in the supremum norm with factor at most $(4/45+12\cdot0.09)/3<0.39$. The bounded fixed point $v(s)$ is unique and satisfies $\|v(s)\|_\infty\le1/[3(1-0.39)]<1$. For periodic signs the fixed point is periodic. In the norm $\|w\|_i=\sup_j 2^{-|j-i|}|w_j|$ the Lipschitz factor is at most $(5/13+14\cdot0.09)/3<0.55$.

If two sign sequences $s,s'$ agree for $|j-i|<R$ with integer $R\ge1$, the fixed-point identity gives
\[
 \|v(s)-v(s')\|_i \le \frac{2\,2^{-R}}{3(1-0.55)} .
\]
For profiles bounded by one with $s_i=s_i^\prime$, the difference in $f_i$ is at most $(3+5/13+1+4g+3g)$ times the profile difference in this norm, since $|E'|\le g$. Thus, writing $F_i(s)=f_i(s,v(s))$,
\[
 |F_i(s)-F_i(s')|\le 10\,2^{-R}.
\]

\emph{The isolated step.} Take $s^\infty_j=1$ for $j\ge0$ and $-1$ otherwise, and let $f_{\rm bulk}$ be the common density for either constant sign. By reflection and sign reversal the two sides have identical densities at equal distances from the step. At site $r\ge0$ comparison with the constant sequence gives $|F_r(s^\infty)-f_{\rm bulk}|\le10\,2^{-(r+1)}$. Hence the following series converges absolutely.
\[
 \gamma_{100}=2\sum_{r=0}^\infty\big(F_r(s^\infty)-f_{\rm bulk}\big).
\]
For the periodic slab, divide each segment of length $n$ into two parts of lengths $\lfloor n/2\rfloor$ and $\lceil n/2\rceil$, adjacent to the two walls. Let $n'=L-n$. On a part of length $m$, number sites from its wall by $r=0,\ldots,m-1$. The periodic and single-step signs first disagree at distance $\min(n-r,n'+r+1)$. Summing the local comparison over this part gives an error bounded by $10(2^{-(n-m)}+2^{-n'})$. The omitted tail of the isolated step contributes at most $10\,2^{-m}$. Summing over the four parts and dividing by two proves the stated error bound, also for unequal slab widths.

\emph{Certification by integer arithmetic.} The program \texttt{code/propD\_1\_planar.py} (Online Resource~1) uses $L=320$, $d=160$ and the integer scale $\mathcal{N}=10^{40}$. Write $A$ for the stencil with symbol $14(z+z^{-1})+z^2+z^{-2}$ and $P$ for the numerator of $\widehat K$. For any trial $v$ on this grid with $\|v\|_\infty\le1$, compute $Kv$ by starting at zero and iterating $w\mapsto(Pv-3Aw)/270$ with downward rounding to the grid. After 72 steps the error is bounded by
\[
 (4/45)3^{-72}+\frac{3}{2\mathcal{N}}<10^{-34}.
\]
For grid arguments $|r|\le2$, the integer square root of $100\mathcal{N}^2+9(\mathcal{N}r)^2$ gives $10\mathcal{N}E(r)$ rounded down. Writing $m=\mathcal{N}r$ and $u=\lfloor10\mathcal{N}E(r)\rfloor$, the scaled slope $\lfloor9m\mathcal{N}/(10u)\rfloor/\mathcal{N}$ has error below $2/\mathcal{N}$. The error in evaluating $T_s$ is therefore below $10^{-33}$. Both the slab and the uniform trial have computed residuals below $10^{-27}$ in supremum norm. Contraction bounds the profile errors by $2\cdot10^{-27}$, so each computed density has error below $10^{-25}$, including the direct evaluation errors. The resulting bound on the error in the isolated energy is
\[
 320\cdot10^{-25}+60\cdot2^{-80}<8.2\cdot10^{-23}.
\]
For comparison, $G_{12,6}\simeq0.03842233964126$, consistent with the three-dimensional calculation. This limit concerns a fixed chemical step and allows full strain relaxation.

\end{proof}

\section*{Statements and Declarations}
\noindent\textbf{Funding}\quad This research received no specific grant from any funding agency in the public, commercial, or not-for-profit sectors.

\smallskip\noindent\textbf{Author contributions}\quad Aleksey N. Prots developed the model, derived the proofs, performed the calculations and wrote the manuscript. Nikolay M. Bogatov supervised the research, discussed the results and critically revised the manuscript.

\smallskip\noindent\textbf{AI Use Declaration}\quad ChatGPT with Codex (OpenAI) was used extensively in mathematical reasoning and manuscript preparation. It proposed and developed the overlapping-cube comparison, the ordering and small-eigenstrain arguments, the sharp defect estimate and the planar-interface analysis. It also derived the extensions to other bond laws and direct chemical interactions, constructed the three-level example, derived the joint asymptotics and the strong-coupling comparison, and implemented the corresponding checks. It helped check the original proofs, develop the eight-site and local stability tests, write and run verification programs, and check the plotted data. These checks identified a common reference-energy offset in seven differences at one coupling in Fig.~\ref{fig:7}b. The differences were recomputed and compared with separate minimizations. The tools assisted with the literature search, terminology, editing of the Russian text, English translation, and preparation of the \LaTeX{} source, figures and supplementary guide. Appendix~\ref{sec:C} describes the verification procedures.

\smallskip\noindent\textbf{Supplementary information}\quad Online Resource~1. Numerical results and reproducibility guide (Fig.~S1 and Tables~S1--S2), verification programs and supporting data (ZIP archive).

\smallskip\noindent\textbf{Conflict of interest}\quad The authors declare no competing financial or non-financial interests.

\smallskip\noindent\textbf{Data availability}\quad Online Resource~1 contains the input parameters, verification code, numerical data, a reference run log and instructions for reproducing the results. The plot coordinates are in the \LaTeX{} source. The original optimization logs for two exploratory sweeps are unavailable.

\begingroup
\fontsize{9.5}{11.4}\selectfont

\endgroup


\begin{thebibliography}{31}
\bibitem{Sanchez1984}
Sanchez, J.M., Ducastelle, F., Gratias, D.: Generalized cluster description of multicomponent systems.
Physica A \textbf{128}, 334--350 (1984). \url{https://doi.org/10.1016/0378-4371(84)90096-7}

\bibitem{ConnollyWilliams1983}
Connolly, J.W.D., Williams, A.R.: Density-functional theory applied to phase transformations in transition-metal alloys.
Phys. Rev. B \textbf{27}, 5169--5172 (1983). \url{https://doi.org/10.1103/PhysRevB.27.5169}

\bibitem{EkborgTanner2024}
Ekborg-Tanner, P., Rosander, P., Fransson, E., Erhart, P.: Construction and sampling of alloy cluster expansions---a tutorial.
PRX Energy \textbf{3}, 042001 (2024). \url{https://doi.org/10.1103/PRXEnergy.3.042001}

\bibitem{Stroth2025}
Stroth, A., Draxl, C., Rigamonti, S.: Cluster expansion toward nonlinear modeling and classification.
Phys. Rev. Res. \textbf{7}, 033091 (2025). \url{https://doi.org/10.1103/68lv-86k6}

\bibitem{Kanzaki1957}
Kanzaki, H.: Point defects in face-centred cubic lattice---{I}. Distortion around defects.
J. Phys. Chem. Solids \textbf{2}, 24--36 (1957). \url{https://doi.org/10.1016/0022-3697(57)90003-3}

\bibitem{Eshelby1957}
Eshelby, J.D.: The determination of the elastic field of an ellipsoidal inclusion, and related problems.
Proc. R. Soc. Lond. A \textbf{241}, 376--396 (1957). \url{https://doi.org/10.1098/rspa.1957.0133}

\bibitem{KhachaturyanShatalov1969}
Khachaturyan, A.G., Shatalov, G.A.: Theory of macroscopic periodicity for a phase transition in the solid state.
Sov. Phys. JETP \textbf{29}, 557--561 (1969). [Zh. Eksp. Teor. Fiz. \textbf{56}, 1037--1045 (1969)] \url{https://jetp.ras.ru/cgi-bin/dn/e_029_03_0557.pdf}

\bibitem{Cahn1962}
Cahn, J.W.: On spinodal decomposition in cubic crystals.
Acta Metall. \textbf{10}, 179--183 (1962). \url{https://doi.org/10.1016/0001-6160(62)90114-1}

\bibitem{Zhuravlev2014}
Zhuravlev, I.A., An, J.M., Belashchenko, K.D.: Microscopic first-principles model of strain-induced interaction in concentrated size-mismatched alloys.
Phys. Rev. B \textbf{90}, 214108 (2014). \url{https://doi.org/10.1103/PhysRevB.90.214108}

\bibitem{Behara2024}
Behara, S.S., Thomas, J.C., Puchala, B., Van~der Ven, A.: Chemomechanics in alloy phase stability.
Phys. Rev. Mater. \textbf{8}, 033801 (2024). \url{https://doi.org/10.1103/PhysRevMaterials.8.033801}

\bibitem{LarcheCahn1973}
Larch{\'e}, F., Cahn, J.W.: A linear theory of thermochemical equilibrium of solids under stress.
Acta Metall. \textbf{21}, 1051--1063 (1973). \url{https://doi.org/10.1016/0001-6160(73)90021-7}

\bibitem{BardeenShockley1950}
Bardeen, J., Shockley, W.: Deformation potentials and mobilities in non-polar crystals.
Phys. Rev. \textbf{80}, 72--80 (1950). \url{https://doi.org/10.1103/PhysRev.80.72}

\bibitem{Giustino2017}
Giustino, F.: Electron-phonon interactions from first principles.
Rev. Mod. Phys. \textbf{89}, 015003 (2017). \url{https://doi.org/10.1103/RevModPhys.89.015003}

\bibitem{Holstein1959}
Holstein, T.: Studies of polaron motion: Part {I}. The molecular-crystal model.
Ann. Phys. \textbf{8}, 325--342 (1959). \url{https://doi.org/10.1016/0003-4916(59)90002-8}

\bibitem{FalicovKimball1969}
Falicov, L.M., Kimball, J.C.: Simple model for semiconductor-metal transitions: {SmB$_6$} and transition-metal oxides.
Phys. Rev. Lett. \textbf{22}, 997--999 (1969). \url{https://doi.org/10.1103/PhysRevLett.22.997}

\bibitem{KennedyLieb1986}
Kennedy, T., Lieb, E.H.: An itinerant electron model with crystalline or magnetic long range order.
Physica A \textbf{138}, 320--358 (1986). \url{https://doi.org/10.1016/0378-4371(86)90188-3}

\bibitem{LebowitzMacris1994}
Lebowitz, J.L., Macris, N.: Low-temperature phases of itinerant fermions interacting with classical phonons: The static {Holstein} model.
J. Stat. Phys. \textbf{76}, 91--123 (1994). \url{https://doi.org/10.1007/BF02188657}

\bibitem{Strecka2009}
Stre{\v c}ka, J., Tanaka, A., {\v C}anov{\'a}, L., Verkholyak, T.: Spontaneous antiferromagnetic long-range order in the two-dimensional hybrid model of localized {Ising} spins and itinerant electrons.
Phys. Rev. B \textbf{80}, 174410 (2009). \url{https://doi.org/10.1103/PhysRevB.80.174410}

\bibitem{Strecka2010}
Stre{\v c}ka, J., Tanaka, A., Ja{\v s}{\v c}ur, M.: Phase transitions in exactly solvable decorated model of localized {Ising} spins and itinerant electrons.
J. Phys. Conf. Ser. \textbf{200}, 022059 (2010). \url{https://doi.org/10.1088/1742-6596/200/2/022059}

\bibitem{Khachaturyan1973}
Khachaturyan, A.G.: Atomic structure of ordered phases. Stability with respect to formation of antiphase domains.
Sov. Phys. JETP \textbf{36}, 753--760 (1973). [Zh. Eksp. Teor. Fiz. \textbf{63}, 1421--1435 (1972)] \url{https://jetp.ras.ru/cgi-bin/dn/e_036_04_0753.pdf}

\bibitem{VanDeWalleAsta2002}
van~de Walle, A., Asta, M.: First-principles investigation of perfect and diffuse antiphase boundaries in {HCP}-based {Ti--Al} alloys.
Metall. Mater. Trans. A \textbf{33}, 735--741 (2002). \url{https://doi.org/10.1007/s11661-002-0139-9}

\bibitem{LuttingerTisza1946}
Luttinger, J.M., Tisza, L.: Theory of dipole interaction in crystals.
Phys. Rev. \textbf{70}, 954--964 (1946). \url{https://doi.org/10.1103/PhysRev.70.954}

\bibitem{LyonsKaplan1960}
Lyons, D.H., Kaplan, T.A.: Method for determining ground-state spin configurations.
Phys. Rev. \textbf{120}, 1580--1585 (1960). \url{https://doi.org/10.1103/PhysRev.120.1580}

\bibitem{Litvin1974}
Litvin, D.B.: The {Luttinger--Tisza} method.
Physica \textbf{77}, 205--219 (1974). \url{https://doi.org/10.1016/0031-8914(74)90257-2}

\bibitem{SchmidtRichter2022}
Schmidt, H.-J., Richter, J.: Classical ground states of spin lattices.
J. Phys. A Math. Theor. \textbf{55}, 465005 (2022). \url{https://doi.org/10.1088/1751-8121/aca36d}

\bibitem{Cappi1992}
Cappi, A., Colangelo, P., Gonnella, G., Maritan, A.: Ensemble of interacting random surfaces on a lattice.
Nucl. Phys. B \textbf{370}, 659--694 (1992). \url{https://doi.org/10.1016/0550-3213(92)90427-D}

\bibitem{Johnston1996}
Johnston, D.A., Malmini, R.P.K.C.: Gonihedric 3D Ising actions.
Phys. Lett. B \textbf{378}, 87--96 (1996). \url{https://doi.org/10.1016/0370-2693(96)00391-7}

\bibitem{Huang2016}
Huang, W., Kitchaev, D.A., Dacek, S.T., Rong, Z., Urban, A., Cao, S., Luo, C., Ceder, G.: Finding and proving the exact ground state of a generalized Ising model by convex optimization and MAX-SAT.
Phys. Rev. B \textbf{94}, 134424 (2016). \url{https://doi.org/10.1103/PhysRevB.94.134424}

\bibitem{Frechette2019}
Frechette, L.B., Dellago, C., Geissler, P.L.: Consequences of lattice mismatch for phase equilibrium in heterostructured solids.
Phys. Rev. Lett. \textbf{123}, 135701 (2019). \url{https://doi.org/10.1103/PhysRevLett.123.135701}

\bibitem{Belmouri2024}
Belmouri, N.E.I., di Scala, N., Boukheddaden, K.: 3D self-organization of spin crossover multi-layers emerging from the alliance of elastic anisotropy and lattice frustration.
J. Phys. Chem. Solids \textbf{190}, 111985 (2024). \url{https://doi.org/10.1016/j.jpcs.2024.111985}

\bibitem{Derzhko2005}
Derzhko, V., J\k{e}drzejewski, J.: Formation of charge-stripe phases in a system of spinless fermions or hardcore bosons.
Physica A \textbf{349}, 511--534 (2005). \url{https://doi.org/10.1016/j.physa.2004.11.002}
\bibitem{Cruddas2020}
Cruddas, J., Powell, B.J.: Structure-property relationships and the mechanisms of multistep transitions in spin crossover materials and frameworks.
Inorg. Chem. Front. \textbf{7}, 4424--4437 (2020). \url{https://doi.org/10.1039/D0QI00799D}
\end{thebibliography}
\end{document}